\pdfoutput=1
\documentclass[aps,prx,twocolumn,superscriptaddress,longbibliography,nofootinbib,floatfix]{revtex4-2}
\usepackage{amsmath,amssymb,bm}
\usepackage{graphicx}
\usepackage[colorlinks=true,linkcolor=blue,citecolor=blue,urlcolor=blue]{hyperref}

\graphicspath{{figures/}}

\newcommand{\E}{\mathbb{E}}
\newcommand{\Lop}{\mathcal{L}}
\newcommand{\dt}{\Delta t}
\newcommand{\bx}{\mathbf{x}}
\newcommand{\by}{\mathbf{y}}
\newcommand{\bX}{\mathbf{X}}
\newcommand{\bY}{\mathbf{Y}}
\newcommand{\bF}{\mathbf{F}}
\newcommand{\bD}{\mathbf{D}}
\newcommand{\bR}{\mathbf{R}}
\newcommand{\bG}{\mathbf{G}}
\newcommand{\bTheta}{\bm{\Theta}}
\newcommand{\bvarphi}{\bm{\varphi}}
\newcommand{\bxi}{\bm{\xi}}
\newcommand{\T}{\mathsf{T}}
\newcommand{\dd}{\mathrm{d}}
\newcommand{\Proj}{\Pi}
\newcommand{\Dcorr}{\mathcal{D}_{\bR}}

\begin{document}

\title{Controlling spurious higher-order interactions in sampled time series via generator moment analysis}

\author{Amin Akhshi}
\email{amin.akhshi@ucalgary.ca} 
\affiliation{Hotchkiss Brain Institute, University of Calgary, Calgary, Alberta T2N 1N4, Canada}
\affiliation{Department of Cell Biology and Anatomy, University of Calgary, Calgary, Alberta T2N 1N4, Canada}
\affiliation{Alberta Children's Hospital Research Institute, University of Calgary, Calgary, Alberta T2N 1N4, Canada}
\author{J\"orn Davidsen}
\affiliation{Hotchkiss Brain Institute, University of Calgary, Calgary, Alberta T2N 1N4, Canada}
\affiliation{Department of Physics and Astronomy, University of Calgary, Calgary, Alberta T2N 1N4, Canada}
\author{Aaron J. Gruber} 
\email{aaron.gruber@ucalgary.ca} 
\affiliation{Hotchkiss Brain Institute, University of Calgary, Calgary, Alberta T2N 1N4, Canada} 
\affiliation{Department of Cell Biology and Anatomy, University of Calgary, Calgary, Alberta T2N 1N4, Canada} 
\affiliation{Alberta Children's Hospital Research Institute, University of Calgary, Calgary, Alberta T2N 1N4, Canada}

\date{\today}

\begin{abstract}
Determining whether the components of a complex system interact in pairs or larger groups requires distinguishing dynamical couplings from dependencies introduced by observation. Here, we show that finite sampling can alter both the interaction order and the collective dynamics recovered by common one-step estimators, even over arbitrarily long observation periods. This bias arises because evolution between successive observations combines existing couplings into apparent higher-order terms, while measurement noise introduces an opposing distortion. Consequently, as statistical uncertainty decreases with increasing data, these systematic effects lead to increasingly confident detection of interactions that are absent from the governing equations. To address this problem, we introduce Stochastic Inference using Generator Moment Analysis (SIGMA), which reconstructs continuous-time drift and diffusion from exact finite-lag identities for noise-corrected unconditional moments. We demonstrate that when the lag integrals are adequately resolved, SIGMA suppresses sampling bias and recovers both interaction structure and dynamical behavior across a variety of benchmark models, including excitable, bistable, and chaotic systems as well as oscillator networks of up to 200 units. Moreover, comparisons across lag windows provide an internal diagnostic of model consistency, including the presence of omitted interaction terms. We then reexamine resting-state electroencephalography (EEG) recordings of 109 subjects, for which a one-step sparse regression attributed approximately $60\%$ of the inferred dynamics to interactions among three and four brain areas. We show that this reported share is an artifact of the estimation and preprocessing pipeline, as the same method returns an indistinguishable share of approximately $60\%$ across phase-randomized surrogates and matched simulated controls containing no higher-order terms, and the share varies systematically with the cutoff of the preprocessing filter. In contrast, SIGMA reports no higher-order terms in the null controls, reliably recovers higher-order interactions planted at the reported strength, and detects none in the EEG recordings. Together, our results establish how temporal resolution shapes the apparent interaction structure of dynamical networks and provide a principled framework for recovering the underlying continuous-time dynamics.
\end{abstract}

\maketitle

\begingroup
\renewcommand\thefootnote{}%
\footnotetext{\textcopyright~2026 The Authors. Licensed under \href{https://creativecommons.org/licenses/by-nc-sa/4.0/}{CC BY-NC-SA 4.0}. Commercial reuse requires separate permission, except as permitted by law.}%
\endgroup

\section{Introduction}
\label{sec:intro}

Reconstructing the governing equations of complex dynamical systems directly from multivariate time series is a fundamental challenge in modern physics~\cite{bongard2007automated,schmidt2009distilling,brunton2016discovering,tabar2024revealing}. While classical network models typically describe interactions between pairs of dynamical variables, many physical, biological, and ecological systems involve higher-order interactions in which the evolution of one component depends jointly and nonlinearly on several others~\cite{battiston2020networks,battiston2021physics,bick2023what}. Such interactions can qualitatively reshape collective dynamics by altering synchronization transitions~\cite{tanaka2011multistable,skardal2019abrupt,skardal2020higher}, contagion processes~\cite{iacopini2019simplicial}, ecological coexistence~\cite{grilli2017higher,levine2017beyond}, and the relation between complexity and stability in large networks~\cite{wang2024networked}. However, correlations and collective fluctuations observed in multivariate trajectories, although shaped by these interactions, do not by themselves identify the dynamical mechanisms that generate them. Distinguishing genuine higher-order coupling from effective dependencies therefore requires an inverse description of the underlying continuous-time dynamics directly from recorded time series~\cite{casadiego2017model,malizia2024reconstructing,delabays2025hypergraph,su2026distinguishing}. Several approaches have been developed for this purpose, including sparse regression over libraries of candidate functions~\cite{brunton2016discovering,boninsegna2018sparse,callaham2021nonlinear,wang2022data}, weak integral formulations~\cite{messenger2021weak,reinbold2021robust}, stochastic force inference~\cite{frishman2020learning,bruckner2020inferring,gerardos2025principled}, and moment-based Kramers--Moyal reconstruction~\cite{tabar2024revealing,friedrich1997description,siegert1998analysis,friedrich2011approaching,rahimitabar2019analysis,nikakhtar2023data}. Despite their differences, the vast majority of these methods infer local dynamics by relating the state increment over a single sampling interval, or a finite-difference approximation of its derivative, to candidate functions evaluated near the beginning of that interval.

This local construction becomes problematic when the sampling interval is finite and the observations contain measurement noise. At finite lag, an observed increment reflects the dynamical evolution over the entire interval, whereas the instantaneous drift describes the rate of change at its initial state, causing one-step estimates to differ systematically from their infinitesimal-lag limits~\cite{ragwitz2001indispensable,friedrich2002comment,sura2002note,lade2009finite,gottschall2008definition}. Measurement noise further distorts both the observed increments and the nonlinear candidate functions evaluated from the data~\cite{bottcher2006reconstruction,lehle2011analysis,lehle2013stochastic,vestergaard2014optimal}. Shortening the sampling interval reduces finite-time propagation errors, but simultaneously amplifies the influence of independent measurement noise~\cite{aitsahalia2005how}. These competing effects have motivated short-time corrections~\cite{ragwitz2001indispensable,sura2002note}, higher-order expansions~\cite{anteneodo2009arbitrary,rydingorjao2021arbitrary,wanner2024higher}, adjoint Fokker--Planck formulations~\cite{callaham2021nonlinear,lade2009finite,kleinhans2005iterative,honisch2011estimation}, and likelihood-based latent-state inference~\cite{genkin2021learning,course2023state}. Beyond parameter accuracy, however, a structural question arises when the interaction functions themselves are unknown. Recent work has distinguished higher-order mechanisms from higher-order statistical dependencies~\cite{rosas2022disentangling} and identified temporal aggregation as a source of apparent higher-order structure~\cite{perezreche2026higher}. For dynamical inference, it is therefore necessary to establish how finite sampling alters the functional terms recovered by an estimator, and whether those alterations change the apparent interaction order and the qualitative dynamics of the reconstructed model.

Here, we show that one-step inference can manufacture interactions absent from the continuous-time equations, and that this distortion persists even for arbitrarily long observation periods. Importantly, a one-step estimator converges not to the instantaneous drift, but to a projection of the drift averaged along the stochastic flow over one sampling interval. In an interacting system, the evolution within this interval composes couplings that meet at shared dynamical variables. As a result, even a strictly pairwise oscillator network acquires apparent three-body interactions on converging wedges and two-step paths of its coupling graph, with coefficients that we derive analytically. Independent Gaussian measurement noise introduces a second distortion that contributes to the same interaction functions with amplitudes scaling inversely with the sampling interval. Because these biases arise from finite-time and observational statistics rather than finite-sample fluctuations, they do not disappear as the observation period grows. Instead, statistical uncertainty decreases with the observation period while the sampling-induced terms remain fixed, so interactions absent from the governing equations eventually appear with arbitrarily high statistical significance. We derive the characteristic observation period for this false discovery and show that it scales inversely with the square of the sampling interval, providing a structural network interpretation of the classical asymptotic condition for drift estimation from discretely observed diffusions~\cite{florenszmirou1989approximate,yoshida1992estimation,kessler1997estimation}. Moreover, this limit is not specific to one-step regression. We show that any linear estimator constructed from finitely many forward lagged moments converges to the drift acted upon by a transfer function of the generator, whose order determines the power of the sampling interval at which the same motifs acquire nonzero weight. Consequently, higher-order finite differences and extrapolations to zero lag shift the false-discovery boundary toward longer observation periods without removing it. The consequences extend well beyond individual interaction coefficients. Across the systems studied below, one-step inference can alter the stability class and firing statistics of an excitable system, collapse a chaotic attractor into stable equilibria, delay and broaden a synchronization transition, and inflate or reverse the sign of genuine three-body interactions. Near a fixed point, these qualitative changes follow a common spectral law that maps each eigenvalue of the continuous-time drift to its finite-interval average, explaining the stabilization of oscillatory modes and predicting the sampling interval at which an inferred attractor loses chaos.

To address these effects, we introduce Stochastic Inference using Generator Moment Analysis (SIGMA), which reconstructs continuous-time dynamics from integrated generator identities. Dynkin's formula relates the change of an observable between two finite lags to the time-integrated action of the generator. Applying this identity to unconditional lagged moments yields finite-lag equations that remain linear in the coefficients of a prescribed drift and diffusion basis. These identities are exact at the population level, while SIGMA evaluates the corresponding time integrals numerically over a set of resolved lags. Within the family of lag-moment estimators introduced above, SIGMA retains a remainder of fourth order in the sampling interval, and an accurate reconstruction requires that the sampled lags resolve the fastest timescale represented in the basis. Because this remainder can be evaluated with the fitted generator, each reconstruction also reports how far the analyzed time series lies from the false-discovery boundary of its own estimator. To account for measurement noise, we use a positive minimum lag to separate the projection state from measurement errors affecting future observations and correct polynomial and Fourier observables for independent Gaussian measurement noise. Because the same generator identities hold across different lag windows, comparing the resulting reconstructions also provides a statistical diagnostic of model consistency, including the presence of omitted interaction terms. We validate SIGMA across excitable, bistable, and chaotic stochastic dynamics, coupled oscillators, and sparse networks of up to 200 units, including systems with emergent and explicitly planted three-body interactions. Together, these examples illustrate that SIGMA recovers both the interaction structure and the qualitative dynamics of the underlying process across a broad range of sampling intervals, while the finite-sampling and lag-consistency diagnostics identify limitations arising from temporal resolution and model specification. Finally, we reexamine resting-state electroencephalography (EEG) recordings of 109 subjects~\cite{schalk2004bci,goldberger2000physiobank}, whose underlying dynamics are not known a priori and for which two recent studies using one-step sparse regression and a Bayesian variant thereof attributed a substantial fraction of the inferred dynamics to interactions among three and four brain areas~\cite{delabays2025hypergraph,tang2026bayesian}. To evaluate this result without ground truth, we construct control records that match the statistics of the recordings and have a known interaction structure, including phase-randomized surrogates, simulated null controls without higher-order terms, and a control in which the reported hypergraph is planted at its reported strength. We show that the one-step analysis returns nearly the same higher-order share of approximately $60\%$ across all controls regardless of whether higher-order terms are present or absent, and that this share is governed by the cutoff of the preprocessing filter. In contrast, SIGMA reports no higher-order terms in the null controls and reliably recovers the planted hypergraph at its reported strength, yet detects no higher-order terms in the recordings themselves, where including such terms fails to improve held-out prediction. These results show that the reported higher-order share reflects the analysis pipeline rather than genuine higher-order dynamics at this scale, and demonstrate how matched controls, held-out prediction, and sensitivity to preprocessing can be combined to audit inferred interaction order in experimental data.

\section{Finite-sampling bias in dynamical inference}
\label{sec:setting}

\subsection{Stochastic dynamics observed at finite intervals}
\label{sec:model}

We consider a system of $N$ interacting units whose continuous-time state $\bX_t\in\mathbb{R}^N$ (or phase vector on the $N$-torus) evolves according to the It\^o stochastic differential equation
\begin{equation}
\dd\bX_t=\bF(\bX_t)\,\dd t+\bG(\bX_t)\,\dd\mathbf{W}_t,\qquad \bD(\bx)=\bG(\bx)\bG(\bx)^\T ,
\label{eq:sde}
\end{equation}
where the drift $\bF(\bx)$ governs the deterministic rate of change, while the diffusion matrix $\bD(\bx)$ gives the covariance accumulated per unit time from intrinsic fluctuations driven by the standard Wiener process $\mathbf{W}_t$. Under this convention, the first and second Kramers--Moyal coefficients are $\bF(\bx)$ and $\bD(\bx)/2$, respectively~\cite{risken1989fokker,gardiner2009stochastic}. In practice, the latent trajectory is sampled at intervals $\dt$ and observed with additive measurement noise,
\begin{equation}
\bY_n=\bX_{n\dt}+\bxi_n,\qquad \bxi_n\sim\mathcal N(\mathbf{0},\bR),
\label{eq:obs}
\end{equation}
where the errors $\bxi_n$ are independent across sampling steps and independent of $\bX_t$, with diagonal covariance $\bR$ and entries $R_i$.

The corresponding infinitesimal generator $\Lop$, also known as the backward Kolmogorov or adjoint Fokker--Planck operator, acts on a smooth observable $\psi(\bx)$ as
\begin{equation}
(\Lop\psi)(\bx)=\bF(\bx)\cdot\nabla\psi(\bx)+\tfrac12\bD(\bx):\nabla\nabla\psi(\bx) ,
\label{eq:gen}
\end{equation}
so that applying it to coordinate functions and their products gives $\Lop x_i=F_i(\bx)$ and $\Lop(x_ix_j)=x_iF_j(\bx)+x_jF_i(\bx)+D_{ij}(\bx)$. Within this continuous-time description, the deterministic dynamics are strictly pairwise when each drift component can be written as $F_i(\bx)=g_i(x_i)+\sum_{j\neq i}g_{ij}(x_i,x_j)$. More generally, a functional term in $F_i(\bx)$ that depends jointly on variables indexed by a subset $S$ has interaction order $|\{i\}\cup S|$, with terms of order three or greater representing genuine higher-order interactions. To reconstruct the governing equations, we expand each drift component in a prescribed basis of candidate functions $\bTheta(\bx)=(\Theta_1(\bx),\dots,\Theta_m(\bx))^\T$,
\begin{equation}
F_i(\bx)=\sum_{\mu=1}^{m}f_{\mu i}\,\Theta_\mu(\bx),
\label{eq:dict}
\end{equation}
and similarly expand each independent entry of the diffusion matrix as $D_{ij}(\bx)=\sum_\gamma d_{\gamma,ij}\,\eta_\gamma(\bx)$ in a candidate basis $\boldsymbol{\eta}(\bx)$. We use polynomial bases on $\mathbb{R}^N$ and trigonometric bases on the torus.

\subsection{Asymptotic limit of one-step estimators}
\label{sec:onestep}

Standard one-step estimators infer the drift by regressing the observed difference quotient over one sampling interval onto the candidate basis evaluated at the start of that interval,
\begin{equation}
\bigl\langle\bTheta_n\bTheta_n^\T\bigr\rangle\,\mathbf{c}_i=\frac{1}{\dt}\bigl\langle\bTheta_n\,(Y_{i,n+1}-Y_{i,n})\bigr\rangle ,\qquad \bTheta_n=\bTheta(\bY_n).
\label{eq:onestep}
\end{equation}
The difference quotient in Eq.~\eqref{eq:onestep}, or a finite-difference estimate of the time derivative that reduces to it, is the common element of most current approaches to the inference of interaction structure from time series. It underlies Kramers--Moyal reconstruction, including moment-based formulations~\cite{siegert1998analysis,friedrich2011approaching,tabar2024revealing,nikakhtar2023data}, sparse regression for stochastic dynamics~\cite{boninsegna2018sparse,wang2022data}, stochastic force inference in its basic form~\cite{frishman2020learning,gerardos2025principled}, and recent methods for the reconstruction of hypergraphs and higher-order couplings~\cite{malizia2024reconstructing,delabays2025hypergraph,su2026distinguishing,tang2026bayesian}.

\begin{figure*}[tp]
\centering
\includegraphics[width=0.667\textwidth]{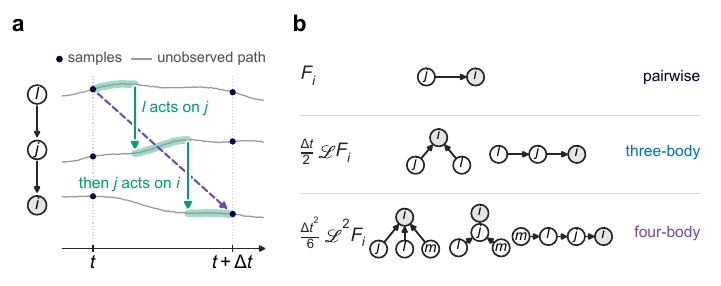}
\caption{\textbf{Finite sampling composes the couplings of a pairwise system into higher-order terms.}
\textbf{(a)} Origin of the spurious terms. Within one sampling interval, unit $l$ acts on unit $j$, which in turn acts on unit $i$. The increment of unit $i$ between two consecutive samples therefore depends on the state of unit $l$ at the first sample, and one-step regression assigns this dependence to the equation of unit $i$.
\textbf{(b)} Terms of the one-step limit in Eq.~\eqref{eq:limit}, ordered by their power of the sampling interval. Each additional power of $\dt$ can add one link of the coupling graph directed toward unit $i$, so that a term in which $k$ units enter jointly can first appear at order $\dt^{k-2}$ on the directed trees rooted at $i$.}
\label{fig:mechanism}
\end{figure*}

To determine the limit of this estimator when measurement noise is absent ($\bY_n=\bX_{n\dt}$), we use the transition semigroup of the process, $(e^{s\Lop}\psi)(\bx)=\langle\psi(\bX_{t+s})\mid\bX_t=\bx\rangle$, which satisfies $\partial_s\,e^{s\Lop}\psi=e^{s\Lop}\Lop\psi$. Applying this relation to $x_i$ and integrating over one sampling interval gives the conditional mean of the increment,
\begin{equation}
\langle X_{i,t+\dt}-X_{i,t}\mid\bX_t=\bx\rangle=\int_0^{\dt}(e^{s\Lop}F_i)(\bx)\,\dd s.
\label{eq:increment}
\end{equation}
Consequently, as the observation period $T$ grows at fixed $\dt$, the coefficient vector $\mathbf{c}_i$ converges to the basis expansion of the effective field
\begin{equation}
\begin{split}
F_i^{(1)}&=\Proj\Bigl[\frac{1}{\dt}\int_0^{\dt}e^{s\Lop}F_i\,\dd s\Bigr]\\
&=\Proj\Bigl[F_i+\frac{\dt}{2}\,\Lop F_i+\frac{\dt^{2}}{6}\,\Lop^{2}F_i\Bigr]+\mathcal{O}(\dt^{3}),
\end{split}
\label{eq:limit}
\end{equation}
where $\Proj$ denotes the least-squares projection onto the span of $\bTheta(\bx)$ under the stationary distribution. Thus, collecting more data does not remove the finite-lag bias. The estimator converges to a projection of the drift averaged along the stochastic flow over one sampling interval, rather than to the instantaneous drift $F_i$. The leading correction, $\Lop F_i=\bF\cdot\nabla F_i+\tfrac12\bD:\nabla\nabla F_i$, contains products between the drift of one unit and the sensitivity of another unit to it. In this sense, finite sampling composes the governing equations with themselves (Fig.~\ref{fig:mechanism}a). Although finite-time corrections to conditional moments are well known for scalar processes~\cite{ragwitz2001indispensable,sura2002note,lade2009finite,rydingorjao2021arbitrary}, Eq.~\eqref{eq:limit} has an additional consequence in coupled networks. It determines which candidate interaction functions receive nonzero weight and can therefore alter the apparent interaction order.

\subsection{Interaction order of the limit and its relation to phase reduction}
\label{sec:order}

The structure of these finite-sampling terms follows from the way $\Lop$ acts on a function of several units. Let the drift be pairwise on a directed coupling graph, $F_i=g_i(x_i)+\sum_{j}g_{ij}(x_i,x_j)$ with $g_{ij}\neq0$ only if unit $j$ drives unit $i$, and let each diffusion entry $D_{kl}$ depend only on $x_k$ and $x_l$. When a function depends on the units of a set $U$, the drift part $\sum_kF_k\partial_k$ of the generator adds, for each $k\in U$, at most one further unit that drives $k$, whereas the diffusion part adds none. By induction, every term of $\Lop^{n}F_i$ depends only on units that are joined by a directed tree of at most $n+1$ links of the coupling graph, all of which lead toward $i$.

Three properties of the one-step field in Eq.~\eqref{eq:limit}, before its projection onto the basis, follow from this structure. First, a term in which $k$ units enter jointly cannot appear below order $\dt^{k-2}$. Its coefficient at that order is $\dt^{k-2}/(k-1)!$ times the $k$-unit part of $\Lop^{k-2}F_i$, which is a sum of products of the coupling functions and their derivatives along the trees that span these units and does not involve the diffusion. Second, a unit from which no directed path leads to $i$ never enters the equation of unit $i$, whereas a unit at distance $d$ along the graph first enters at order $\dt^{d-1}$. Consequently, the apparent range of the interactions grows with the sampling interval together with their order. Third, these terms are generically nonzero for nonlinear couplings but vanish in special classes of systems. The simplest example is a linear network, which acquires additional links along its directed paths but no interactions of higher order. Therefore, an exactly pairwise system can be inferred with an interaction order that increases by one with each resolved power of $\dt$, on the tree-like motifs of its own coupling graph (Fig.~\ref{fig:mechanism}b; see also Appendix~\ref{app:tree}). The fitted coefficients inherit these properties whenever the candidate basis spans the composition terms. Otherwise, the projection $\Proj$ redistributes an unspanned term over the candidate functions at the same order in $\dt$.

The first level of this hierarchy can be evaluated explicitly for a network of phase oscillators with purely pairwise coupling~\cite{kuramoto1984chemical},
\begin{equation}
\dd\theta_i=\Bigl[\omega_i+\sum_{j}K_{ij}\sin(\theta_j-\theta_i)\Bigr]\dd t+\sqrt{D_i}\,\dd W_i ,
\label{eq:kuramoto}
\end{equation}
where $K_{ij}$ is the directed coupling strength from unit $j$ to unit $i$. Evaluating the generator on the drift gives (see Appendix~\ref{app:closed} for details)
\begin{equation}
\begin{split}
\Lop F_i={}&-\sum_{j<l}K_{ij}K_{il}\,\sin(\theta_j+\theta_l-2\theta_i)\\
&+\frac12\sum_{j}\sum_{l\neq i,j}K_{ij}K_{jl}\,\sin(\theta_i+\theta_l-2\theta_j)\\
&+\text{(terms depending on at most two phases)} .
\end{split}
\label{eq:LF}
\end{equation}
Consequently, to first order in $\dt$, the finite-lag correction contains explicit three-body interactions on the two directed trees with two links that lead toward unit $i$. A converging wedge $j\to i\leftarrow l$ contributes
\begin{equation}
-\frac{\dt}{2}\,K_{ij}K_{il}\,\sin(\theta_j+\theta_l-2\theta_i),
\label{eq:wedge}
\end{equation}
whereas a directed two-step path $l\to j\to i$ contributes
\begin{equation}
+\frac{\dt}{4}\,K_{ij}K_{jl}\,\sin(\theta_i+\theta_l-2\theta_j).
\label{eq:path}
\end{equation}
Physically, the wedge term arises because the phase of the receiving unit $i$ advances during the sampling interval under the joint influence of $j$ and $l$. The path term instead arises because the phase of the intermediary sender $j$ advances under the influence of $l$. The same two-step path also generates a spurious pairwise coupling $+\tfrac{\dt}{4}K_{ij}K_{jl}\sin(\theta_l-\theta_i)$ even when no direct link $K_{il}$ exists, while diffusion attenuates each true pairwise coupling $K_{ij}$ by the factor $1-\tfrac{\dt}{4}(D_i+D_j)$. No three-body cosine terms, terms in $\theta_j-\theta_l$, or four-body terms appear at first order in $\dt$. The coefficients in Eqs.~\eqref{eq:wedge} and \eqref{eq:path} are the leading one-step regression contributions whenever the candidate basis spans $\Lop F_i$ or the phases are uniformly distributed.

Notably, the same three-body motifs arise in a different physical setting. Second-order phase reduction of pairwise-coupled limit-cycle oscillators produces genuine emergent three-body phase interactions on wedges and two-step paths through finite amplitude relaxation~\cite{leon2019phase,bick2024higher,muolo2026physical}. A comparison of Eqs.~\eqref{eq:LF}--\eqref{eq:path} with the second-order phase reduction of Stuart--Landau oscillators with amplitude growth rate $a$ on arbitrary graphs~\cite{muolo2026physical} reveals a term-by-term correspondence. In particular, the substitution $\dt\leftrightarrow1/a$ maps the sampling-induced terms onto the emergent phase-reduction terms, with identical signs on wedges and two-step pairwise links but opposite signs on three-body paths. Consequently, in a system with these genuine emergent interactions, one-step inference inflates the wedge couplings while canceling, and at coarser sampling reversing the sign of, the path couplings (see Sec.~\ref{sec:threebody}).

\subsection{Measurement noise and the false-discovery boundary}
\label{sec:tstar}

Measurement noise introduces a second distortion. The state increment $Y_{i,n+1}-Y_{i,n}$ in Eq.~\eqref{eq:onestep} and the initial-state basis $\bTheta(\bY_n)$ both depend on the same observational error $\xi_{i,n}$, so their noise contributions remain correlated. Applying Stein's lemma~\cite{stein1981estimation} yields the asymptotic limit
\begin{equation}
\mathbf{c}_i\;\longrightarrow\;\mathbf{c}_i^{(1)}(\bR)-\frac{R_i}{\dt}\,\bigl\langle\bTheta_n\bTheta_n^\T\bigr\rangle^{-1}\bigl\langle\partial_i\bTheta(\bY_n)\bigr\rangle ,
\label{eq:noiseterm}
\end{equation}
where $\mathbf{c}_i^{(1)}(\bR)$ is the corresponding limit for the latent increment regressed on the noisy candidate functions $\bTheta_n$, which reduces to the noise-free one-step limit in Eq.~\eqref{eq:limit} for $\bR=0$. In contrast to the generator composition error, which grows as $\dt$, this measurement-noise bias diverges as $1/\dt$ when the sampling interval shrinks~\cite{bottcher2006reconstruction,lehle2011analysis,vestergaard2014optimal,gerardos2025principled}. Thus, a one-step estimator that neither corrects for observational noise nor uses a lagged instrumental variable has no sampling regime in which both biases vanish. In coupled networks, both biases project onto the candidate three-body basis functions.

Importantly, neither bias diminishes as the observation period $T$ increases, whereas the statistical standard error of each estimated coefficient decreases as $T^{-1/2}$. Consequently, a candidate interaction $\Theta_\mu$ that is absent from the true drift ($f_{\mu i}=0$), but acquires a nonzero one-step bias $b_\mu(\dt)$, will eventually exceed a significance threshold $z_*$ on its standardized $t$-statistic. The corresponding boundary in observation period is
\begin{equation}
T\gtrsim T^*_\mu=\frac{z_*^{2}\,s_\mu^{2}}{b_\mu(\dt)^{2}}\;\propto\;\dt^{-2},
\label{eq:Tstar}
\end{equation}
where $s_\mu^2/T$ is the asymptotic sampling variance of the estimated coefficient. The $\dt^{-2}$ scaling applies to a three-body term of the one-step limit when the leading composition bias dominates, so that $b_\mu(\dt)\propto\dt$. In this regime, it recovers the classical condition $T\dt^{2}\to0$ (or $M\dt^{3}\to0$ for $M$ discrete samples) required for the Euler contrast drift estimator to remain asymptotically normal around the true parameter value~\cite{florenszmirou1989approximate,yoshida1992estimation,kessler1997estimation}. More generally, a $k$-unit term of the one-step limit with $k\ge3$ has $b_\mu\propto\dt^{k-2}$ and therefore $T^*_\mu\propto\dt^{-2(k-2)}$. Consequently, the interaction order reported for an exactly pairwise system can increase with the observation period at a fixed sampling interval. For network inference, Eq.~\eqref{eq:Tstar} therefore has a direct structural meaning as a false-discovery boundary. It identifies the observation period beyond which additional data lead to statistically significant estimates of spurious higher-order interactions (see Appendix~\ref{app:boundary} for details).

\subsection{Generalization to lag-moment estimators}
\label{sec:lagfamily}

The one-step estimator is one member of a broader family of estimators. Consider any estimator that is linear in the drift coefficients and combines finitely many lagged moments, with the candidate functions evaluated at the earliest time of each moment. Such an estimator can be written as
\begin{equation}
\sum_{k\ge0}b_k\,\bigl\langle\bTheta_n\bTheta_{n+k}^\T\bigr\rangle\,\mathbf{c}_i=\frac{1}{\dt}\sum_{k\ge0}a_k\,\bigl\langle\bTheta_n\,Y_{i,n+k}\bigr\rangle ,
\label{eq:class}
\end{equation}
where the weights $a_k$ and $b_k$ do not depend on the system. One-step regression corresponds to $a_1=-a_0=1$ and $b_0=1$, whereas higher-order difference quotients, extrapolations, and quadrature rules over several lags, as used by SIGMA (see Sec.~\ref{sec:estimator}), correspond to other choices of the weights. For noise-free data, the lagged moments are $\langle\varphi(\bX_t)\,\psi(\bX_{t+k\dt})\rangle=\langle\varphi\,e^{k\dt\Lop}\psi\rangle$. We therefore introduce the generating polynomials $\rho(z)=\sum_ka_kz^k$ and $\sigma(z)=\sum_kb_kz^k$, which satisfy $\rho(1)=0$ and $\rho'(1)=\sigma(1)\neq0$ so that the estimator is consistent as $\dt\to0$. In the limit of a long record, Eq.~\eqref{eq:class} is then solved order by order in $\dt$ by
\begin{equation}
\widehat F_i=H(\dt\Lop)\,F_i,\quad H(\ell)=\frac{\rho(e^{\ell})}{\ell\,\sigma(e^{\ell})}=1+c_q\,\ell^{\,q}+\mathcal{O}(\ell^{\,q+1}) .
\label{eq:transfer}
\end{equation}
Thus, the estimator returns the drift filtered by a transfer function $H$ of the generator that is determined by the lag weights alone. For one-step regression, $H(\ell)=(e^{\ell}-1)/\ell$ with $q=1$ and $c_1=1/2$, which recovers Eq.~\eqref{eq:limit}. In contrast, a single trapezoidal interval gives $H(\ell)=\tanh(\ell/2)/(\ell/2)$ with $q=2$ and $c_2=-1/12$, and a three-point Simpson panel gives $H(\ell)=3\sinh\ell/[\ell(2+\cosh\ell)]=1-\ell^{4}/180+\mathcal{O}(\ell^{6})$ with $q=4$. A minimum time lag multiplies $\rho$ and $\sigma$ by the same power of $z$ and therefore leaves $H$ unchanged.

In a finite basis that contains the drift, the coefficients converge at leading order to the expansion of $\Proj[F_i+c_q(\dt\Lop)^{q}F_i]$, and for one-step regression the projection in Eq.~\eqref{eq:limit} holds at every $\dt$. Because $\ln z$ is not a rational function, no finite set of weights yields $H\equiv1$. Every estimator of this family therefore retains a finite-sampling term, which a more accurate rule moves to a higher power of $\dt$ (see Appendix~\ref{app:tree} for details). For an estimator of order $q$ in Eq.~\eqref{eq:transfer}, the same reasoning as in Sec.~\ref{sec:order} places $k$-unit terms no earlier than order $\dt^{\max(q,k-2)}$. Such a term has $b_\mu$ of order $\dt^{\max(q,k-2)}$ at most, and therefore $T^*_\mu$ grows at least as $\dt^{-2\max(q,k-2)}$. For a three-body term, the exponent is $-2$ for one-step regression and $-8$ for the Simpson panel used by SIGMA.

For deterministic dynamics, the rate that Eq.~\eqref{eq:transfer} assigns to a linear mode under multistep rules has been used to explain artifacts in dynamics learned with numerical integrators~\cite{lu2026artifacts}. Among the other members of the family, the trapezoidal interval and the three-point forward difference correspond to published corrections for coarse sampling~\cite{wanner2024higher,gerardos2025principled}, and a positive minimum time lag corresponds to the use of lagged candidate functions as instruments against measurement noise~\cite{wanner2024higher,ruzayqat2026waives}.

\section{Stochastic Inference using Generator Moment Analysis (SIGMA)}
\label{sec:estimator}

\subsection{The finite-lag generator identity}
\label{sec:identity}

Rather than approximating time derivatives by finite differences, we formulate inference directly from the integral action of the generator. For any observable $\psi$ in the domain of $\Lop$, It\^o's formula implies that $\psi(\bX_t)-\psi(\bX_0)-\int_0^t(\Lop\psi)(\bX_s)\,\dd s$ is a martingale. Taking its expectation yields Dynkin's formula~\cite{dynkin1965markov,oksendal2003stochastic}. We then multiply its increment between two future times $t+\tau_1$ and $t+\tau_2$ by a projection function $\varphi(\bX_t)$ of the current state and take the unconditional expectation. For any lag pair $0\le\tau_1<\tau_2$, this gives
\begin{equation}
\begin{split}
&\bigl\langle\varphi(\bX_t)\bigl[\psi(\bX_{t+\tau_2})-\psi(\bX_{t+\tau_1})\bigr]\bigr\rangle\\
&\qquad=\int_{\tau_1}^{\tau_2}\bigl\langle\varphi(\bX_t)\,(\Lop\psi)(\bX_{t+s})\bigr\rangle\,\dd s .
\end{split}
\label{eq:identity}
\end{equation}
Because no Taylor expansion in the sampling step is used, Eq.~\eqref{eq:identity} is exact at every finite lag pair (see Appendix~\ref{app:identity} for details). It also holds at each initial time $t$ without requiring stationarity or ergodicity. Both sides depend only on unconditional lagged moments of the form $\langle\varphi(\bX_t)\,\psi(\bX_{t+\tau})\rangle$. This formulation avoids estimating conditional Kramers--Moyal moments $\langle[\bX_{t+\tau}-\bX_t]^n\mid\bX_t=\bx\rangle$ through state-space binning and is therefore well suited to high-dimensional state spaces~\cite{friedrich2011approaching,rahimitabar2019analysis}. For stationary and ergodic trajectories, the unconditional expectations depend only on the lag separation and can be estimated consistently by time averages $\langle\cdot\rangle$. We reserve $\E[\cdot\mid\bX]$ for expectations over measurement noise at fixed latent state.

\begin{figure*}[tp]
\centering
\includegraphics[width=\textwidth]{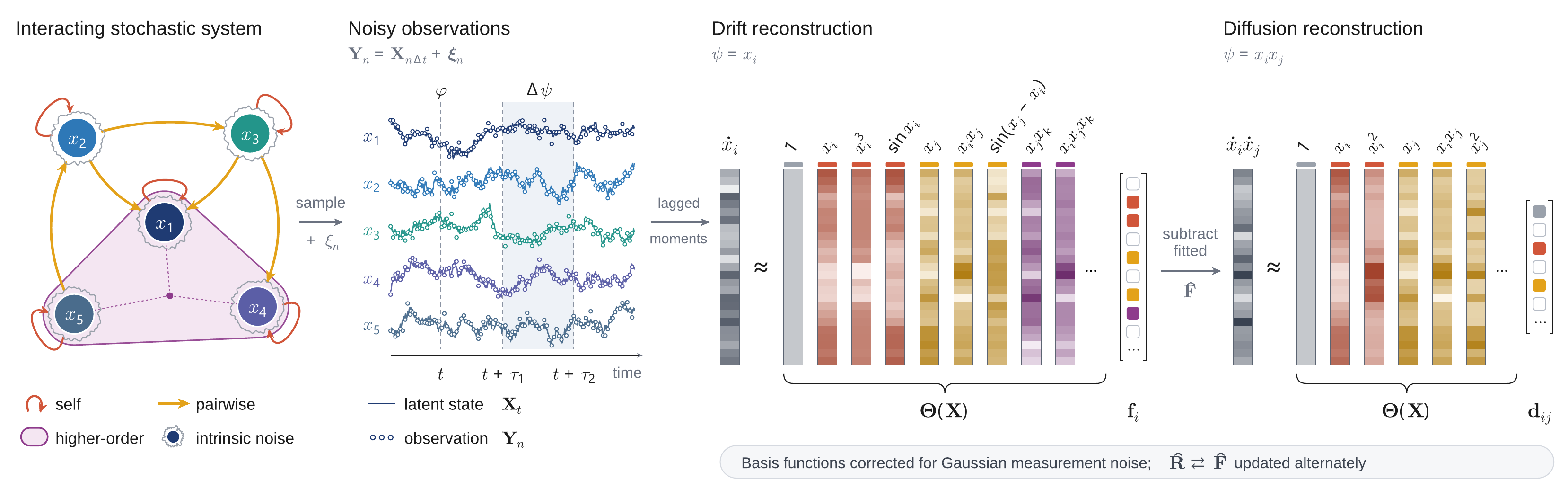}
\caption{\textbf{Reconstructing continuous-time drift and diffusion from noisy, discretely sampled trajectories using the finite-lag generator identity.} An interacting stochastic system with self, pairwise, and higher-order couplings and intrinsic dynamical noise (first panel) is sampled at intervals $\dt$ with additive Gaussian measurement noise $\bxi_n$, giving observations $\bY_n$ (Eq.~\eqref{eq:obs}, second panel). Multiplying a projection function $\varphi$ of the state at time $t$ by the increment $\Delta\psi$ of a target observable between two future times $t+\tau_1$ and $t+\tau_2$, and taking expectations, gives the exact finite-lag identity in Eq.~\eqref{eq:identity}. For $\tau_1>0$, the interval between $t$ and $t+\tau_1$ is the minimum time lag, which separates the projection state from the measurement noise of the later samples. For $\psi=x_i$, the lag-integrated moments of the candidate basis $\bTheta(\bX)$ form a linear system for the drift coefficients $\mathbf{f}_i$ (third panel). For $\psi=x_ix_j$, subtracting the contribution of the fitted drift $\widehat{\bF}$ gives a corresponding system for the diffusion coefficients $\mathbf{d}_{ij}$ (fourth panel). Candidate basis functions are corrected analytically for Gaussian measurement noise, whose covariance $\widehat{\bR}$ is estimated alternately with the drift from the same time series.}
\label{fig:schematic}
\end{figure*}

The left-hand side of Eq.~\eqref{eq:identity} is determined by lagged data moments, while the right-hand side is linear in the unknown drift and diffusion coefficients. Thus, the identity provides a linear system of moment equations for dynamical inference. This construction is closely related to generator and martingale moment methods for discretely sampled Markov processes~\cite{hansen1995back,conley1997short,duffie2004estimation,bibby1995martingale,kessler1999estimating} and to finite-time operator formulations for stochastic dynamics~\cite{lade2009finite,honisch2011estimation,crommelin2006reconstruction,klus2020data,thiede2019galerkin}. Retaining the lag integral explicitly allows us to evaluate these moment equations at prescribed lag pairs directly from a uniformly sampled time series. The construction is summarized in Fig.~\ref{fig:schematic}.

\subsection{Moment equations for drift and diffusion}
\label{sec:moments}

The distinction between SIGMA and one-step inference follows directly from Eq.~\eqref{eq:identity}. The one-step estimator sets $\tau_1=0$ and $\tau_2=\dt$ and approximates the lag integral by its left endpoint. SIGMA instead retains the integral identity across multiple sampled lags $\tau_k=k\dt$, avoiding this approximation. For $\psi(\bx)=x_i$, each projection function $\varphi_\nu$ and lag pair $k_1\le k<k'\le K$ gives a linear moment equation for the drift coefficients $f_{\mu i}$,
\begin{equation}
\begin{split}
&\bigl\langle\varphi_\nu(\bX_t)\bigl[X_{i,t+\tau_{k'}}-X_{i,t+\tau_{k}}\bigr]\bigr\rangle\\
&\qquad=\sum_\mu\Bigl[\int_{\tau_{k}}^{\tau_{k'}}\bigl\langle\varphi_\nu(\bX_t)\,\Theta_\mu(\bX_{t+s})\bigr\rangle\,\dd s\Bigr]f_{\mu i} .
\end{split}
\label{eq:driftsys}
\end{equation}
Similarly, setting $\psi(\bx)=x_ix_j$ and substituting the reconstructed drift $\widehat{\bF}$ gives a linear system for the diffusion coefficients $d_{\gamma,ij}$,
\begin{equation}
\begin{split}
&\bigl\langle\varphi_\nu(\bX_t)\bigl[X_iX_j\bigr]_{t+\tau_{k}}^{t+\tau_{k'}}\bigr\rangle\\
&\quad-\int_{\tau_{k}}^{\tau_{k'}}\bigl\langle\varphi_\nu(\bX_t)\,(x_i\widehat F_j+x_j\widehat F_i)(\bX_{t+s})\bigr\rangle\,\dd s\\
&\qquad=\sum_\gamma\Bigl[\int_{\tau_{k}}^{\tau_{k'}}\bigl\langle\varphi_\nu(\bX_t)\,\eta_\gamma(\bX_{t+s})\bigr\rangle\,\dd s\Bigr]d_{\gamma,ij} .
\end{split}
\label{eq:diffsys}
\end{equation}
All expectations in Eqs.~\eqref{eq:driftsys} and \eqref{eq:diffsys} are unconditional lagged cross-moments accumulated in a single pass over the time series. We evaluate each lag integral with a three-point Simpson panel over two sampling intervals, $\int_{\tau_k}^{\tau_{k+2}}C(s)\,\dd s\simeq\tfrac{\dt}{3}[C(\tau_k)+4C(\tau_{k+1})+C(\tau_{k+2})]$ for a lagged moment $C(s)$, and stack one such panel for every initial lag $k=k_1,\dots,K-2$. We then whiten the stacked equations using the empirical Gram matrix of the projection functions and solve the resulting linear systems by closed-form least squares. In terms of Eq.~\eqref{eq:transfer}, SIGMA is therefore the member of the family whose weights form a quadrature rule for the lag integral. Every row of the stack shares the transfer function of the Simpson panel, $H(\ell)=1-\ell^{4}/180+\mathcal{O}(\ell^{6})$. The limit of the fit therefore does not depend on the relative weights of the rows, its finite-sampling term enters at fourth order in $\dt$, and a marginal oscillation is inferred as marginal (see Appendices~\ref{app:identity} and \ref{app:tree} for details).

For the diffusion coefficients, we solve Eq.~\eqref{eq:diffsys} by least squares under the constraint that the fitted $\bD(\bx)$ is positive semidefinite at the observed states. This is a convex problem whose solution coincides with the unconstrained fit whenever that fit is admissible. When selecting from high-dimensional candidate libraries, the drift solve can also be combined with sequential thresholding.

\subsection{Measurement noise and the minimum time lag}
\label{sec:noisecorr}

To remove measurement-noise bias within the moment equations, we combine analytical score corrections with a positive minimum time lag. For independent Gaussian measurement noise $\bxi\sim\mathcal N(\mathbf{0},\bR)$, any polynomial or trigonometric observable $f(\bx)$ admits a noise-corrected counterpart $(\Dcorr f)(\mathbf{y})$ satisfying
$\E[(\Dcorr f)(\bX+\bxi)\mid\bX]=f(\bX)$.
We construct this correction using probabilists' Hermite polynomials for algebraic monomials and inverse attenuation factors for Fourier modes~\cite{stefanski1989unbiased,nakamura1990corrected,cheng1998polynomial} (see Appendix~\ref{app:noise} for details). Because measurement errors at distinct sampling steps are independent, products of corrected observables evaluated at different times factorize in expectation. Thus, for every strictly positive lag $s>0$,
\begin{equation}
\bigl\langle(\Dcorr f)(\bY_t)\,(\Dcorr g)(\bY_{t+s})\bigr\rangle=\bigl\langle f(\bX_t)\,g(\bX_{t+s})\bigr\rangle .
\label{eq:corrected}
\end{equation}
Choosing $k_1\ge1$ ensures that no same-time noise products between the projection state and the target increment enter Eqs.~\eqref{eq:driftsys} and \eqref{eq:diffsys}, while composite products evaluated at the same future step in Eq.~\eqref{eq:diffsys} are corrected jointly. Under these conditions, the population moment equations of SIGMA match those of the latent noise-free process at any sampling interval $\dt$ and noise covariance $\bR$.

Detecting an interaction, however, requires weaker assumptions than estimating its amplitude. With $k_1\ge1$, measurement noise that is independent of the process and independent across samples enters the moment equations only through the single-time expectation of each basis function, irrespective of its distribution. As a result, the fit obtained with a noise model is a fixed linear image of the fit obtained without it. For a trigonometric basis, this image is a rescaling of each harmonic, whereas for a polynomial basis it is a triangular map that leaves the coefficients of highest degree unchanged. The test statistic of a candidate harmonic therefore depends neither on the assumed noise variance nor, for a symmetric noise distribution, on its functional form, while a skewed distribution only mixes the sine and cosine of the same harmonic. In a trigonometric basis, the noise model thus determines the amplitudes of the inferred coefficients but not which interactions are detected.

The zero-minimum-lag identity also provides a way to estimate the unknown noise covariance. At $k_1=0$, the same-time noise covariance introduces an exact offset $-R_i$. We therefore estimate $\bR$ self-consistently from the same recording by alternating the drift solve with the $k_1=0$ identity and checking the agreement of the estimates across lags. In practice, $k_1=1$ suffices to decouple same-time measurement noise. We evaluate the lag integrals either over a fixed physical lag window or on the minimal three-node Simpson quadrature stencil, that is, a single panel with $K=k_1+2$ (reducing to $k_1=0$, $K=2$ when observational noise is absent).

\subsection{Uncertainty and internal checks of a fit}
\label{sec:checksmethod}

We estimate parameter uncertainties and $t$-statistics from the same single-pass cross-moment summaries using a delete-one-block jackknife over trajectories or contiguous time blocks, and control interaction discovery with the Benjamini--Hochberg false-discovery procedure~\cite{efron1982jackknife,benjamini1995controlling} (see Appendix~\ref{app:uq} for details). Because the limit of the estimator is known, each fit can additionally report its own leading finite-sampling term, $c_q\dt^{q}\,\Proj[\widehat{\Lop}^{q}\widehat F_i]$, evaluated with the fitted generator. We refer to the comparison of this term with the standard errors of the coefficients as the self-check of a fit, which also yields the factor by which the record could grow before the term would be declared significant. The same computation with $q=1$ predicts, from a SIGMA fit, the terms that a one-step analysis of the same record would report (see Appendix~\ref{app:tree} for details).

The second check concerns the candidate basis. Because the finite-lag identity of Eq.~\eqref{eq:identity} holds for every lag pair, SIGMA provides a direct statistical test of basis completeness that one-step estimators cannot support. Specifically, when the candidate basis contains the drift, SIGMA fits computed over two distinct lag windows estimate the same coefficients, whereas a missing term is projected onto the remaining basis functions differently as the lag window changes. We formalize this lag-consistency test by comparing the fits over two lag windows using a jackknife Hotelling statistic $F$ for each equation. This statistic is close to one when the two windows agree, and we test it at the $5\%$ level with the Bonferroni rule across the equations of a system.

Finally, we compare all reconstructions with the one-step moment estimator in Eq.~\eqref{eq:onestep} and the corresponding one-step second-moment diffusion estimator~\cite{friedrich2011approaching,rahimitabar2019analysis,tabar2024revealing}, applied to the same observed trajectories and candidate basis functions (see Appendices~\ref{app:identity} and \ref{app:protocol} for details).

\section{Results}
\label{sec:results}

The theory of Sec.~\ref{sec:setting} makes quantitative predictions for the inferred interaction structure, the observation period at which spurious terms become statistically significant, and the qualitative dynamics of the reconstructed model. We test these predictions in turn by comparing SIGMA and one-step regression on identical time series and candidate bases (see Appendix~\ref{app:protocol} for details). We first examine strictly pairwise oscillator networks, then systems with genuine three-body interactions under measurement noise, and next the consequences for fixed-point stability and chaotic attractors. We then place SIGMA within the broader family of lag-moment estimators to characterize its operating range and internal checks, before applying the framework to resting-state EEG recordings. For oscillator networks, sampling intervals and observation periods are expressed in units of the fastest coupling timescale $\tau$ of each network, whereas for all other systems they are given in the native time units of the governing equations.

\subsection{Spurious higher-order interactions in pairwise networks}
\label{sec:networks}

\begin{figure*}[tp]
\centering
\includegraphics[width=\textwidth]{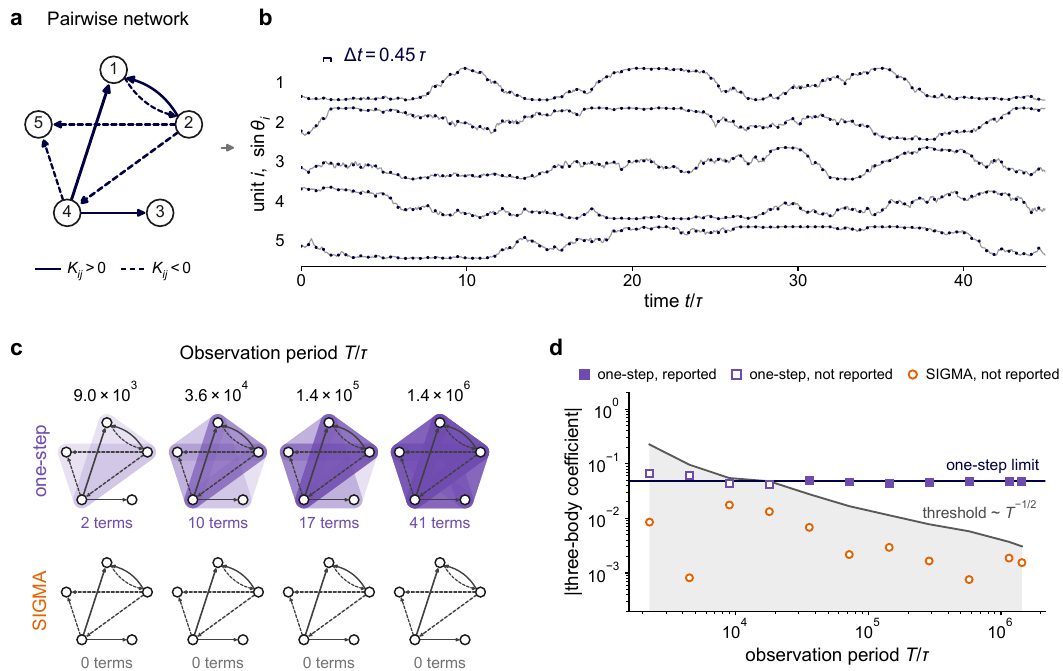}
\caption{\textbf{Finite sampling causes a strictly pairwise network to be reported as higher-order once the observation period is sufficiently long.}
\textbf{(a)} Directed pairwise network of five phase oscillators, Eq.~\eqref{eq:kuramoto}, with solid and dashed arrows denoting positive and negative couplings.
\textbf{(b)} Representative sampled trajectory showing $\sin\theta_i$ at $\dt=0.45\,\tau$, where $\tau=1/\max_i\sum_j|K_{ij}|$ is the fastest coupling timescale.
\textbf{(c)} Spurious three-body terms reported at four observation periods $T/\tau$ by one-step regression (top) and SIGMA (bottom); each shaded triangle marks a term declared significant (Benjamini--Hochberg level $0.05$ across 180 null candidates) and is drawn over the true pairwise links.
\textbf{(d)} Magnitude of the three-body coefficient on the wedge $2\to1\leftarrow4$ versus $T/\tau$ for one-step regression (squares, filled where significant) and SIGMA (circles), compared with the parameter-free one-step limit (horizontal line) and the $T^{-1/2}$ detection threshold (gray line).
The record contains no measurement noise.}
\label{fig:example}
\end{figure*}

To test the motif and scaling predictions of Secs.~\ref{sec:order} and \ref{sec:tstar}, we generated an ensemble of 20 directed networks of $N=5$ phase oscillators governed by the strictly pairwise dynamics of Eq.~\eqref{eq:kuramoto}, with signed couplings of magnitude $0.5$ to $1.2$ on $40\%$ of the ordered pairs, natural frequencies in $[-2,2]$, intrinsic diffusion $D_i=0.3$, and no measurement noise (Fig.~\ref{fig:example}a). Time is measured in units of the fastest coupling timescale $\tau=1/\max_i\sum_j|K_{ij}|$ (median $0.445$ in native units). Trajectories were sampled at seven intervals from $\dt/\tau=0.056$ to $3.6$ and over observation periods from $T/\tau=2.2\times10^{3}$ to $1.4\times10^{6}$, in trials of $225\,\tau$ (Fig.~\ref{fig:example}b). Each oscillator was fitted in a basis containing all pairwise first harmonics together with the sines and cosines of the three-body combinations $\theta_j+\theta_l-2\theta_i$ and $2\theta_j-\theta_l-\theta_i$, which gives 180 three-body candidates per network whose true value is zero. Candidate terms were tested via jackknife $t$-statistics with the Benjamini--Hochberg procedure at false-discovery level $0.05$, and a network is classified as higher-order if at least one three-body term is declared significant.

A representative network illustrates the effect (Fig.~\ref{fig:example}c). At $\dt/\tau=0.45$, one-step regression reports $2$ spurious three-body terms at $T/\tau=9.0\times10^{3}$ and $41$ at $T/\tau=1.4\times10^{6}$, whereas SIGMA reports none at any of the four observation periods. Importantly, these false discoveries are not finite-sample fluctuations that vanish with more data. On the converging wedge $2\to1\leftarrow4$, the one-step coefficient remains at the magnitude $0.048$ predicted by Eq.~\eqref{eq:limit} while the detection threshold falls as $T^{-1/2}$, so that the term is reported from $T/\tau=3.6\times10^{4}$ onward. In contrast, the SIGMA estimate decays toward zero and stays below the threshold throughout (Fig.~\ref{fig:example}d).

\begin{figure*}[tp]
\centering
\includegraphics[width=\textwidth]{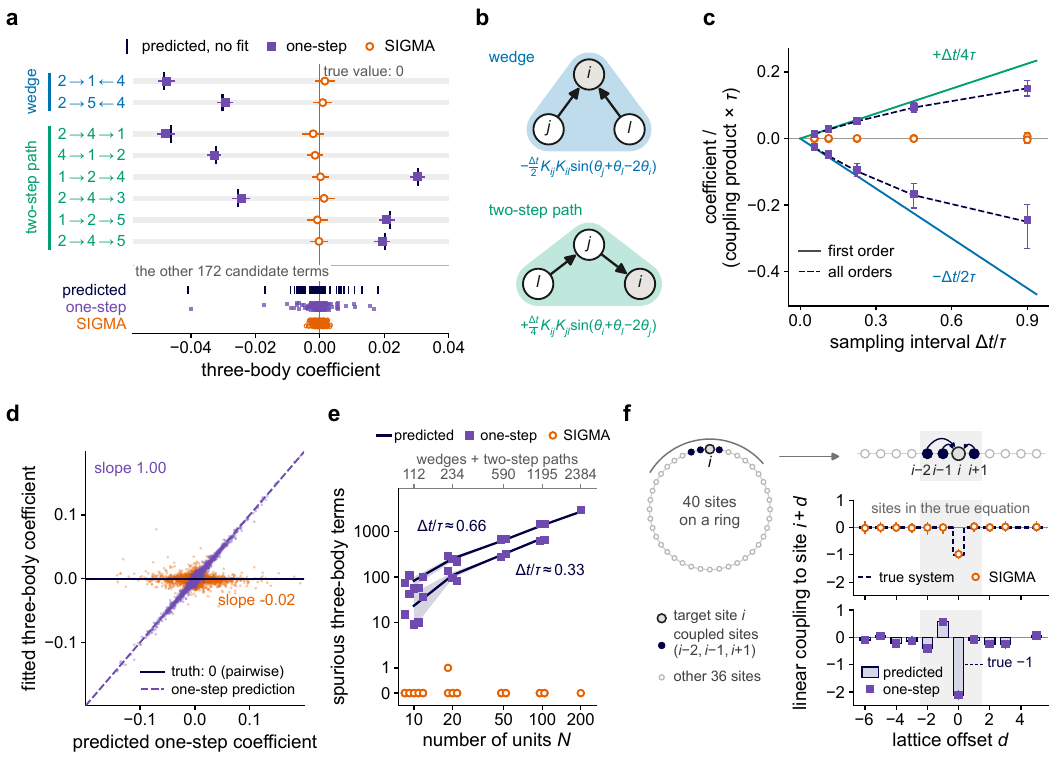}
\caption{\textbf{Spurious three-body terms reside on the wedges and two-step paths of the coupling graph and carry the coefficients of the one-step limit.}
\textbf{(a)} All 180 three-body coefficients fitted to the longest record ($T/\tau=1.4\times10^{6}$, $\dt/\tau=0.45$) of the network in Fig.~\ref{fig:example}a, comparing the parameter-free one-step limit (bars) with one-step estimates (squares) and SIGMA estimates (circles); error bars denote two standard errors. Upper rows show the two wedges and six paths; lower strips show the remaining 172 candidates. The true value of every coefficient is zero.
\textbf{(b)} Converging wedge and directed two-step path motifs with their leading-order coefficients from Eqs.~\eqref{eq:wedge} and \eqref{eq:path}.
\textbf{(c)} Normalized median motif coefficients (divided by the product of the two constituent couplings and by $\tau$) across the 83 wedges and 179 paths of all 20 networks versus $\dt/\tau$ for one-step regression (squares) and SIGMA (circles), compared with the first-order lines $-\dt/2\tau$ and $+\dt/4\tau$ (solid) and the all-orders limit (dashed); error bars denote quartiles.
\textbf{(d)} All 18{,}000 fitted three-body coefficients at $\dt/\tau\le0.9$ and $T/\tau=1.4\times10^{6}$ plotted against the predicted one-step limit.
\textbf{(e)} Spurious three-body terms reported in sparse pairwise networks of $N=10$ to $200$ units at $\dt/\tau\approx0.33$ and $0.66$, compared with the parameter-free prediction (lines and bands show means and ranges); the upper axis gives the total number of wedges and two-step paths.
\textbf{(f)} Schematic of the 40-site Lorenz-96 lattice marking site $i$ and the three sites entering its governing equation (left), and the inferred linear coupling of site $i$ to site $i+d$ (right) for SIGMA versus the true system (upper, dashed line) and for one-step regression versus its analytical limit (lower, bars); markers denote means over the 40 sites and the shaded band marks the true support.}
\label{fig:structure}
\end{figure*}

Across the 180 candidates of this network, the dominant spurious terms reside on the converging wedges ($j\to i\leftarrow l$) and directed two-step paths ($l\to j\to i$) predicted by Eqs.~\eqref{eq:wedge} and \eqref{eq:path} (Fig.~\ref{fig:structure}a\&b). Each of the two wedges and six paths of the network matches its parameter-free one-step prediction in both sign and magnitude (for example, $-0.0475\pm0.0011$ compared with $-0.0483$ on $2\to1\leftarrow4$), and the remaining 172 candidates receive smaller contributions from the higher orders of the expansion, which the one-step coefficients also follow. In contrast, SIGMA reports none of the 180 terms. Across the full ensemble of 20 networks, the normalized motif coefficients are close to the first-order values $-\dt/2$ and $+\dt/4$ at fine sampling ($\dt/\tau=0.056$), whereas at $\dt/\tau=0.9$ the higher powers of $\Lop$ attenuate them to roughly half the linear extrapolation, in quantitative agreement with the projected semigroup limit evaluated to all orders (Fig.~\ref{fig:structure}c; see also Appendix~\ref{app:closed}). Pooling all 18{,}000 three-body estimates of the 20 networks for $\dt/\tau\le0.9$ at the longest record yields a regression slope of $0.997\pm0.001$ against the theoretical prediction for one-step regression, compared with $-0.016\pm0.002$ for SIGMA (Fig.~\ref{fig:structure}d).

\begin{figure*}[tp]
\centering
\includegraphics[width=\textwidth]{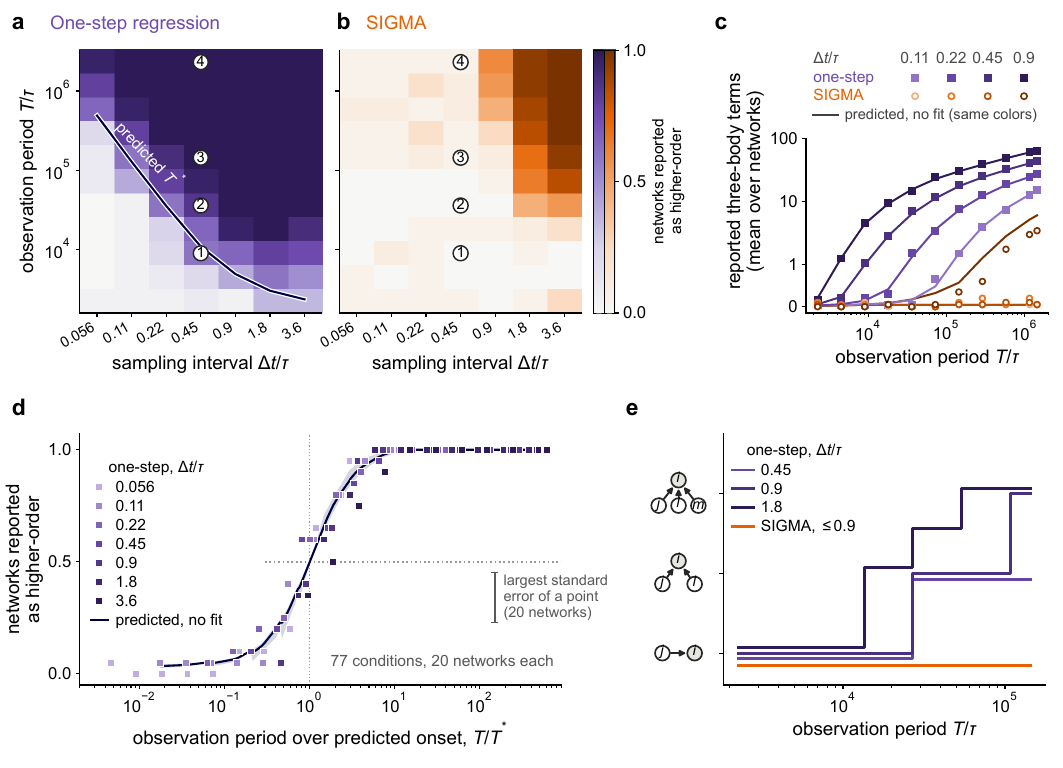}
\caption{\textbf{Spurious higher-order terms emerge beyond a parameter-free false-discovery boundary.}
\textbf{(a),(b)} Fraction of the 20 pairwise networks in which at least one three-body term is declared significant across the $(\dt/\tau, T/\tau)$ plane for one-step regression, with the predicted onset $T^*$ of Eq.~\eqref{eq:Tstar} overlaid (line), and for SIGMA. Numbered markers indicate the four records of Fig.~\ref{fig:example}c.
\textbf{(c)} Mean number of reported three-body terms per network versus $T/\tau$ at four sampling intervals for one-step regression and SIGMA (markers), compared with the parameter-free prediction (lines of the same color).
\textbf{(d)} Collapse of the misclassified network fraction across all seven sampling intervals onto a single predicted curve when $T$ is scaled by $T^*$; the vertical bar shows the largest standard error.
\textbf{(e)} Median interaction order reported in a basis that includes four-body candidates, alongside the corresponding in-trees.
All panels use the networks, statistical test, and units of Fig.~\ref{fig:example}.}
\label{fig:record}
\end{figure*}

In the plane of sampling interval and observation period, one-step regression eventually reports the pairwise ensemble as higher-order at every sampling interval, whereas SIGMA remains at the nominal level for $\dt/\tau\le0.45$ (Fig.~\ref{fig:record}a\&b). The fraction of networks misclassified by one-step regression rises to $95\%$ at $\dt/\tau=0.056$ and to $100\%$ at all coarser intervals by $T/\tau=1.4\times10^{6}$. The mean number of spurious terms per network grows with $T$ in quantitative agreement with the parameter-free theory (within $0.95$ to $1.18$ times the prediction across all 30 conditions in which both exceed one), reaching $64$ of the $180$ candidates at $\dt/\tau=0.9$ and the longest record (Fig.~\ref{fig:record}c). The critical observation period $T^*$ at which half of the networks are misclassified tracks the prediction of Eq.~\eqref{eq:Tstar} across the entire plane and scales as $T^*\propto\dt^{-1.86}$ ($95\%$ bootstrap interval $[1.72,2.02]$) for $\dt/\tau\le0.45$, consistent with the exponent $-2$ of the leading composition term. Moreover, rescaling $T$ by $T^*$ collapses all 77 combinations of sampling interval and observation period onto the single predicted curve over five decades (Fig.~\ref{fig:record}d; see also Appendix~\ref{app:boundary}). Extending the basis to include four-body candidates confirms the next step of the in-tree hierarchy. At $\dt/\tau=0.9$, the median interaction order reported by one-step regression rises from two to three at $T/\tau=3.6\times10^{4}$ and to four at $1.4\times10^{5}$, whereas SIGMA remains strictly pairwise for $\dt/\tau\le0.9$ (Fig.~\ref{fig:record}e). Because one-step regression requires $T\approx450\,\tau$ to detect all true pairwise links for $\dt<\tau$, the window in which it recovers the correct graph narrows from $3.0$ decades at $\dt/\tau=0.056$ to $1.2$ decades at $\dt/\tau=0.45$, and closes entirely by $\dt/\tau=3.6$.

Standard one-step cross-validation does not eliminate these spurious terms. Because the composition terms of Eq.~\eqref{eq:limit} are genuine features of the conditional mean increment over $\dt$, retaining them lowers the held-out one-step prediction error in all 20 networks at $\dt/\tau=0.45$ and $0.9$ (by $1.3\%$ of the predictable increment variance at $\dt/\tau=0.9$). When the models are instead evaluated by integrating their continuous-time equations over $\dt$, the purely pairwise SIGMA model outperforms the one-step model containing all its three-body terms in every network (excess risk $0.037\%$ compared with $0.39\%$ at $\dt/\tau=0.9$) and reproduces the stationary phase-difference distributions within sampling error. With a single Simpson panel starting at zero lag ($k_1=0$, $K=2$, for noise-free data), SIGMA maintains the nominal false-discovery level throughout its resolved range $\dt/\tau\le0.45$ ($4.8\%$ across $880$ combinations of network, sampling interval, and observation period; Fig.~\ref{fig:record}b). It also recovers the true pairwise couplings with a median root-mean-square error between $0.009$ and $0.013$ up to $\dt/\tau=0.9$ at $T/\tau=1.4\times10^{5}$, whereas the one-step error increases from $0.011$ to $0.10$ over the same intervals. Only at $\dt/\tau=0.9$ and the longest records does the fourth-order quadrature remainder become detectable, where SIGMA reports $12$ of the $20$ networks as higher-order with an average of $3.5$ terms, a resolution limit analyzed in Sec.~\ref{sec:family}.

Finally, the number of spurious terms grows with the size of the system. In sparse pairwise networks of $N=10$ to $200$ oscillators with three incoming links per unit and unknown topology (see Appendix~\ref{app:networks} for details), the number of spurious three-body terms reported by one-step regression at $\dt/\tau\approx0.66$ rises from $80$ at $N=10$ to $2962$ at $N=200$, in proportion to the total number of wedges and two-step paths ($r=0.9995$ across 13 networks) and in agreement with the parameter-free prediction ($2760$ at $N=200$). SIGMA reports at most one spurious term per network, and none among the $30{,}012$ candidates at $N=200$, while the error of its pairwise couplings ($0.8$ to $1.0\%$) is independent of the network size (Figs.~\ref{fig:structure}e and \ref{fig:snetworks}c). The apparent range of the interactions, in turn, grows with the sampling interval (Sec.~\ref{sec:order}), which can be observed directly on a lattice. On the 40-site Lorenz-96 system analyzed in Sec.~\ref{sec:dynamics}, where the equation of site $i$ contains only the sites $i-2$, $i-1$, and $i+1$, one-step regression at $\dt=0.08$ assigns spurious linear couplings to sites up to six lattice spacings away (the largest being $+0.55$ on $x_{i-1}$, compared with a predicted $+0.57$), whereas no such coupling in the SIGMA fit exceeds $0.04$ in magnitude (Fig.~\ref{fig:structure}f).

\subsection{Genuine three-body terms and measurement noise}
\label{sec:threebody}

\begin{figure*}[tp]
\centering
\includegraphics[width=\textwidth]{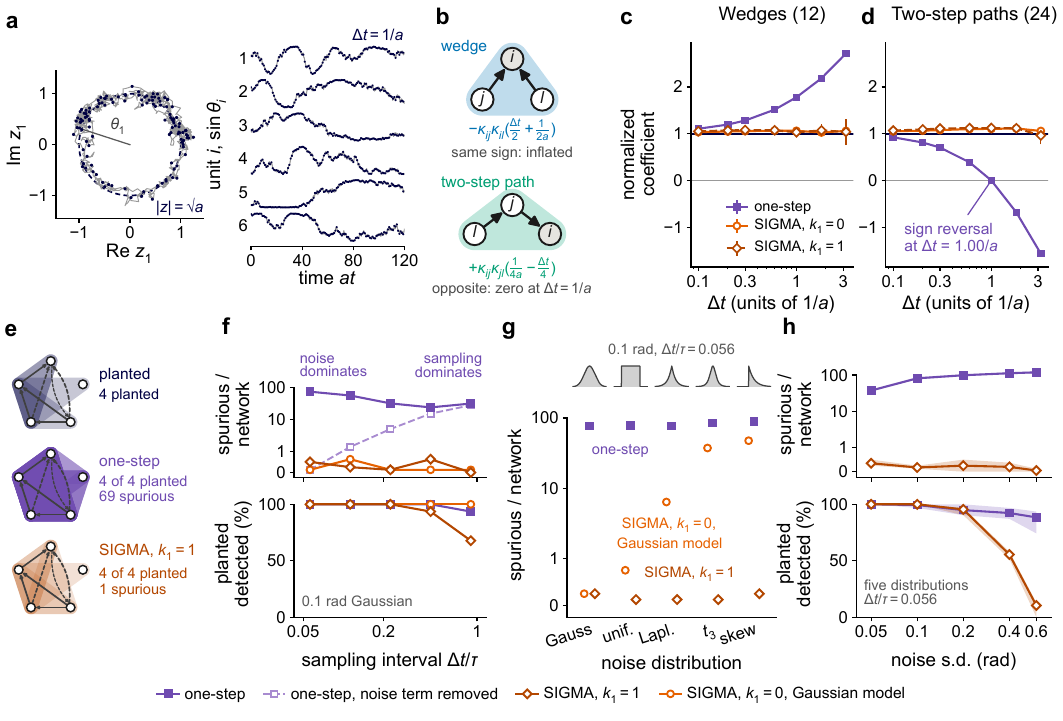}
\caption{\textbf{Distortion of genuine three-body terms by finite sampling and measurement noise in one-step regression and their recovery by SIGMA.}
\textbf{(a)} Network of six coupled Stuart--Landau oscillators, Eq.~\eqref{eq:sl}, observed through its phases, showing one oscillator in the complex plane and $\sin\theta_i$ for the six units with samples taken at intervals $\dt=1/a$.
\textbf{(b)} Two origins of a three-body term in the sampled phase dynamics, namely the amplitude relaxation over the time $1/a$ and the sampling interval $\dt$.
\textbf{(c),(d)} Three-body coefficients on the 12 wedges and the 24 two-step paths, normalized by their sampling-free reference, as functions of the sampling interval for one-step regression (squares) and for SIGMA with minimum time lag $k_1=0$ (circles) and $k_1=1$ (diamonds); error bars denote two standard errors, and the one-step path coefficient changes sign at $\dt=1.00/a$.
\textbf{(e)} Pairwise network with four planted three-body terms (top) and the three-body terms reported at $\dt/\tau=0.056$ under Gaussian phase noise of $0.1$~rad by one-step regression and by SIGMA with $k_1=1$; each shaded triangle marks one reported coefficient.
\textbf{(f)} Mean number of spurious three-body terms per network (top) and percentage of the 31 planted terms that are detected (bottom) as functions of the sampling interval under the same noise for one-step regression, one-step regression with the noise term of Eq.~\eqref{eq:noiseterm} removed, and the two lag designs of SIGMA, with $k_1=1$ and with $k_1=0$ and the equal-time products corrected for Gaussian noise.
\textbf{(g)} Mean number of spurious terms per network at $\dt/\tau=0.056$ for five noise distributions of equal variance ($0.1$~rad), whose densities are sketched above the panel.
\textbf{(h)} Spurious terms and detected planted terms at $\dt/\tau=0.056$ as functions of the noise amplitude for one-step regression and SIGMA with $k_1=1$; markers denote means over the five distributions and bands their range.
Panels (e)--(h) use eight networks from the ensemble of Fig.~\ref{fig:example} with four planted terms of weight $\pm0.2$ each and records of length $T/\tau=1.4\times10^{5}$.}
\label{fig:genuine}
\end{figure*}

Validating higher-order network inference requires demonstrating not only that spurious terms are suppressed in pairwise systems, but also that genuine three-body interactions are recovered when present. Moreover, a system with genuine three-body couplings provides a direct test of the correspondence $\dt\leftrightarrow1/a$ with second-order phase reduction derived in Sec.~\ref{sec:order}. Such interactions emerge naturally when limit-cycle oscillators with linear pairwise coupling are observed solely through their phases. We simulated a directed network of six Stuart--Landau oscillators~\cite{muolo2026physical},
\begin{equation}
\dd z_i=\Bigl[(a+\mathrm{i}\omega_i)z_i-|z_i|^{2}z_i+\sum_jK_{ij}z_j\Bigr]\dd t+\sigma\,\dd W_i^{\mathbb{C}} ,
\label{eq:sl}
\end{equation}
with amplitude growth rate $a=1$, weak coupling, and phase diffusion $D=0.03$ (Fig.~\ref{fig:genuine}a). Eliminating the amplitudes by second-order phase reduction yields an effective equation for the phases $\theta_i=\arg z_i$ with pairwise couplings $\kappa_{ij}\in[0.08,0.14]$ and emergent three-body terms on the 12 wedges and 24 two-step paths of the graph. In a sampled record, each three-body term therefore combines amplitude relaxation with finite-sampling composition (Fig.~\ref{fig:genuine}b). As a sampling-free reference for the emergent coefficients, we regressed the instantaneous phase velocity along the trajectories onto the 81-function trigonometric basis.

Comparing the reconstructions against this reference confirms the correspondence of Table~\ref{tab:correspondence}. On wedges, the sampling-induced and emergent terms share the same sign, $-\kappa_{ij}\kappa_{il}[\dt/2+1/(2a)]$, so one-step regression progressively inflates them, reaching $1.10$, $1.78$, and $2.71$ times the reference at $\dt=0.1/a$, $1/a$, and $3.2/a$ (Fig.~\ref{fig:genuine}c). On two-step paths, the two contributions have opposite signs, $\kappa_{ij}\kappa_{jl}[1/(4a)-\dt/4]$. One-step path coefficients therefore fall from $0.92$ of the reference at $\dt=0.1/a$, cross zero at $\dt=1.00/a$, and invert to $-1.57$ at $\dt=3.2/a$ (Fig.~\ref{fig:genuine}d). At $\dt=1/a$, $46\%$ of the path couplings (11 of 24) carry the wrong sign and detection drops from 38 to 13 of the 72 motif coefficients, and for $\dt\ge1.8/a$ every path coupling is inverted. In contrast, SIGMA recovers ratios of $1.03$ to $1.07$ on wedges and $1.05$ to $1.11$ on paths up to $\dt=3.2/a$ with no sign errors, detecting 36 to 37 emergent terms for $\dt\le1/a$ (circles in Fig.~\ref{fig:genuine}c\&d). The small offset of $3$ to $11\%$ reflects finite amplitude memory over lags shorter than $1/(2a)$, which shifts the effective phase coupling at relative order $D/a$ (see Appendix~\ref{app:closed} for details). With $k_1=1$, SIGMA maintains ratios of $1.03$ to $1.12$ up to $\dt=1.8/a$, with standard errors rising from $2\%$ to $14\%$ of the reference at the coarsest interval (diamonds in Fig.~\ref{fig:genuine}c\&d).

To test detection power for three-body interactions not tied to the pairwise graph, we planted four three-body terms of weight $\pm0.2$ in each of eight networks from Sec.~\ref{sec:networks}, both on and off pairwise motifs (31 planted terms in total). Without measurement noise, SIGMA recovers the planted weights within approximately $4\%$ across $\dt/\tau=0.056$ to $0.9$ (mean ratio $0.958$ to $1.039$) regardless of motif location, while reporting at most $0.25$ spurious terms per network at $T/\tau=1.4\times10^{5}$. One-step regression attenuates the planted weights to $0.54$ on motifs and $0.60$ elsewhere at $\dt/\tau=0.9$ and reports $31$ spurious terms per network. A network in which pairwise and three-body couplings act simultaneously, and in which the inferred model is used to predict a synchronization transition outside the observed regime, is analyzed in Appendix~\ref{app:ks} (Fig.~\ref{fig:sks}).

Adding independent Gaussian phase noise of $0.1$~rad introduces the $1/\dt$ bias of Eq.~\eqref{eq:noiseterm} precisely where the composition bias shrinks. At the finest interval ($\dt/\tau=0.056$), one-step regression reports the four planted terms of the network in Fig.~\ref{fig:genuine}e alongside $69$ spurious ones, whereas SIGMA with $k_1=1$ reports the four planted terms and a single spurious term. Across all eight networks, the one-step false discoveries follow a U-shaped curve, with $75$ per network at $\dt/\tau=0.056$, $24$ at $\dt/\tau=0.45$, and $32$ at $\dt/\tau=0.9$. No sampling interval is therefore free of false discoveries, and the one-step estimates of the planted weights vary from $1.63$ to $0.56$ times their true values (Fig.~\ref{fig:genuine}f). Subtracting the noise term of Eq.~\eqref{eq:noiseterm} with the true noise variance removes the spurious terms at fine sampling ($0.1$ per network at $\dt/\tau=0.056$) but leaves the composition terms intact, with $28$ spurious terms per network at $\dt/\tau=0.9$. Both lag designs of SIGMA, which estimate the noise variance from the same record (within $1.5\%$ of the true value for $\dt/\tau\le0.22$), report at most $0.63$ spurious terms per network and recover the planted weights within $2\%$ across all intervals. They differ in statistical power. Omitting the first lag ($k_1=1$) increases the standard errors by a factor of $3.2$ at $\dt/\tau=0.9$, lowering detection from $100\%$ for $\dt/\tau\le0.22$ to $94\%$ at $\dt/\tau=0.45$ and $68\%$ at $\dt/\tau=0.9$, whereas the zero-lag design with Gaussian correction ($k_1=0$) detects all planted terms at every interval (Fig.~\ref{fig:genuine}f).

The higher power of the $k_1=0$ design comes at the cost of sensitivity to the noise distribution. Under non-Gaussian phase noise of equal variance ($0.1$~rad), drawn from a uniform, a Laplace, a Student $t$ distribution with three degrees of freedom (infinite fourth moment), and a skewed centered exponential distribution, this design reports $0.75$, $6.4$, $37$, and $48$ spurious terms per network at $\dt/\tau=0.056$, respectively. In contrast, SIGMA with $k_1=1$ reports at most $0.25$ spurious terms under every distribution (compared with $77$ to $89$ for one-step regression) while detecting all $31$ planted terms (Fig.~\ref{fig:genuine}g). As derived in Sec.~\ref{sec:noisecorr}, because $k_1\ge1$ eliminates equal-time noise products, the $t$-statistics are invariant to the noise model. They agree to within $2\times10^{-9}$ in relative terms whether the basis is corrected with the true variance, with four times the true variance, or left uncorrected (Fig.~\ref{fig:snoise}a). The noise model affects only the recovered amplitudes, which stay within $1\%$ under the true variance across all five distributions, compared with $3$ to $4\%$ too large without correction and $8$ to $9\%$ too small under the fourfold variance (Fig.~\ref{fig:snoise}b). Statements about which interactions are present therefore require neither the Gaussian assumption nor an estimate of the noise variance.

Finally, SIGMA with $k_1=1$ remains conservative even under strong noise (Fig.~\ref{fig:genuine}h). As the noise amplitude increases from $0.05$ to $0.6$~rad at $\dt/\tau=0.056$, the one-step false discoveries rise from $37$ to $119$ per network (averaged over the five distributions), whereas SIGMA with $k_1=1$ never exceeds $0.5$ spurious terms under any amplitude or distribution. Instead, its power decreases smoothly from $100\%$ at $0.05$ and $0.1$~rad to $95\%$, $56\%$, and $10\%$ at $0.2$, $0.4$, and $0.6$~rad. Under severe noise or coarse sampling, SIGMA with $k_1=1$ may therefore miss weak couplings, but it does not report absent ones.

\subsection{Consequences for the inferred dynamics}
\label{sec:dynamics}

\begin{figure*}[tp]
\centering
\includegraphics[width=\textwidth]{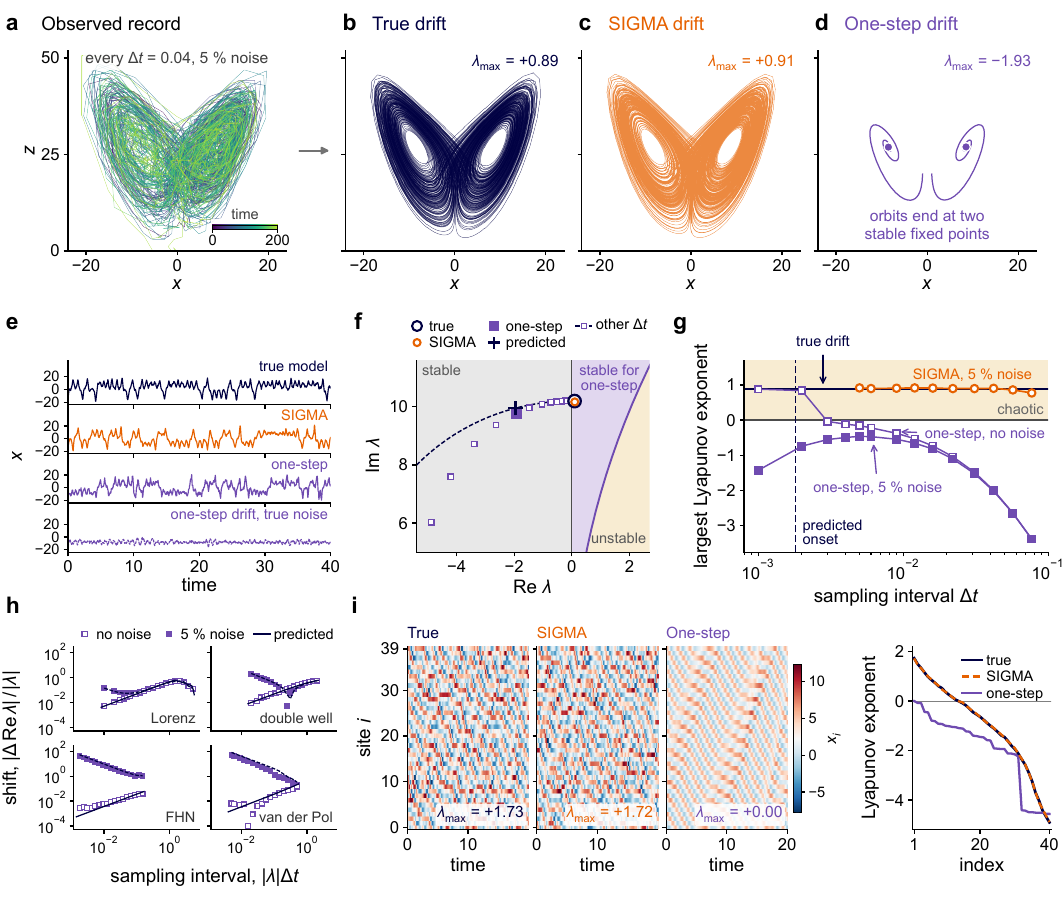}
\caption{\textbf{The one-step limit alters the stability of fixed points and can eliminate a chaotic attractor.}
\textbf{(a)} Observed record of one trajectory of the stochastic Lorenz system, Eq.~\eqref{eq:lorenz}, in the $(x,z)$ plane, sampled at $\dt=0.04$ with $5\%$ measurement noise and colored by time.
\textbf{(b)--(d)} Deterministic (i.e., noise-free) orbits of the true drift and of the drifts inferred by SIGMA and by one-step regression from 50 such trajectories, where $\lambda_{\max}$ indicates the largest Lyapunov exponent.
\textbf{(e)} Trajectories $x(t)$ of the true model, of the two fitted models simulated with their fitted diffusion, and of the one-step drift driven by the true noise.
\textbf{(f)} Jacobian eigenvalues at the wing fixed point $C_+$ in the upper half of the complex plane, showing the true pair, the SIGMA and one-step estimates from the record in (a), the image $(e^{\lambda\dt}-1)/\dt$ of the true pair at $\dt=0.04$ (cross) and as a function of the sampling interval (dashed line), and the one-step estimates from noise-free records at other intervals (open squares). Unstable eigenvalues in the purple band are mapped to stable ones at $\dt=0.04$.
\textbf{(g)} Largest Lyapunov exponent of the inferred drift as a function of the sampling interval for one-step regression without and with $5\%$ measurement noise and for SIGMA with noise; the horizontal line indicates the true drift and the vertical dashed line marks the predicted onset $\dt_c=0.0018$.
\textbf{(h)} Shift of the real part of the leading eigenvalue of the one-step drift relative to $|\lambda|$ as a function of $|\lambda|\dt$ for four systems (FHN denotes FitzHugh--Nagumo) without (open symbols) and with (filled symbols) $5\%$ measurement noise, compared with the predictions of Eqs.~\eqref{eq:transfer} and \eqref{eq:noiseterm} (solid and dashed lines).
\textbf{(i)} Deterministic orbits of the true, SIGMA, and one-step drifts of the 40-site Lorenz-96 lattice ($\dt=0.08$, $5\%$ measurement noise) from the same initial state, together with their Lyapunov spectra.}
\label{fig:dynamics}
\end{figure*}

The finite-sampling limit of Sec.~\ref{sec:onestep} alters more than the list of interaction terms. Because filtering the drift by $H(\dt\Lop)$ shifts the fixed-point spectra, it can qualitatively change the attractor of the reconstructed model. We first test this in the stochastic Lorenz system,
\begin{equation}
\begin{aligned}
\dd x&=\sigma_{\!L}(y-x)\,\dd t+g\,\dd W_1,\\
\dd y&=[x(\rho-z)-y]\,\dd t+g\,\dd W_2,\\
\dd z&=(xy-\beta z)\,\dd t+g\,\dd W_3,
\end{aligned}
\label{eq:lorenz}
\end{equation}
with $\sigma_{\!L}=10$, $\rho=28$, $\beta=8/3$, and intrinsic noise $g=6$. We analyzed 50 trajectories of 200 time units sampled at $\dt=0.04$ with $5\%$ Gaussian measurement noise (Fig.~\ref{fig:dynamics}a) using a complete cubic polynomial basis (20 functions per component). Relative to the fastest local contraction rate ($13.9$ at the wing equilibria $C_\pm$), this interval is coarse ($\dt\times13.9=0.55$).

Integrating the inferred drifts deterministically exposes a sharp qualitative divergence. Whereas the true drift generates a strange attractor with largest Lyapunov exponent $\lambda_{\max}=0.893$ (Fig.~\ref{fig:dynamics}b), and the SIGMA drift preserves it with $\lambda_{\max}=0.909$ (Fig.~\ref{fig:dynamics}c), all orbits of the one-step drift spiral into a pair of stable fixed points with $\lambda_{\max}=-1.93$ (Fig.~\ref{fig:dynamics}d). Consequently, the SIGMA orbit reproduces the cusp-shaped Lorenz return map of successive $z$-maxima, whereas the one-step orbit produces no maxima at all (Fig.~\ref{fig:slorenz}a).

Simulating the full stochastic models with their fitted diffusion masks this failure at first glance (Fig.~\ref{fig:dynamics}e). Over 50 trajectories of 1000 time units, the SIGMA and one-step models switch between wings at $0.92$ and $1.04$ times the reference rate, respectively. However, the one-step switching is an artifact of severely overestimated noise. SIGMA recovers the true noise intensity $\mathrm{tr}\,\bD/3=36$ in the median, whereas the one-step estimate is nearly four times larger ($133$). When driven by the true noise ($g=6$), the SIGMA drift switches at $1.00$ times the reference rate, while the one-step drift switches at just $0.02$ times that rate because trajectories remain trapped near the artificially stabilized wing equilibria. Consistent with this, the stochastic return map of SIGMA retains the Lorenz cusp, whereas that of the one-step model flattens into diffusion-driven fluctuations. Along the attractor, SIGMA achieves a median pointwise drift error of $0.8\%$ of the root-mean-square drift compared with $11\%$ for one-step regression, and its constrained diffusion fit has a negative eigenvalue at only $0.5\%$ of the visited states compared with $78\%$ for one-step regression (Fig.~\ref{fig:slorenz}c--g).

The collapse of chaos under one-step regression is explained quantitatively by the linearized transfer function of Eq.~\eqref{eq:transfer}. All three drifts locate $C_+$ within $0.1$ of $(8.49,8.49,27.0)$, where the true Jacobian has a weakly unstable complex-conjugate pair $+0.094\pm10.19\,\mathrm{i}$. SIGMA recovers $+0.100\pm10.17\,\mathrm{i}$, whereas one-step regression shifts the pair to $-1.93\pm9.76\,\mathrm{i}$, stabilizing $C_\pm$ (Fig.~\ref{fig:dynamics}f). Near any fixed point with eigenvalue $\lambda$, a noise-free lag-moment estimator maps $\lambda\mapsto\lambda H(\lambda\dt)$, which for one-step regression gives $(e^{\lambda\dt}-1)/\dt$. This map coincides with the pole map of a sampled linear system~\cite{middleton1990digital} and with the rate that a learned Euler step assigns to linear dynamics~\cite{lu2026artifacts}. Because the average of a rotating vector field over one step points inward, a complex pair $\mu\pm\mathrm{i}\omega$ loses roughly $\omega^{2}\dt/2$ from its real part. At $\dt=0.04$, the map gives $-1.96\pm9.95\,\mathrm{i}$ (a real-part shift of $-2.06$ compared with the observed $-2.02$; cross in Fig.~\ref{fig:dynamics}f). More generally, any unstable pair satisfying $\mu<-\ln\cos(\omega\dt)/\dt$ ($2.14$ at the wing frequency) is inferred as stable (shaded band in Fig.~\ref{fig:dynamics}f).

Balancing the true growth rate against this inward shift predicts a critical sampling interval $\dt_c\approx2\mu/\omega^{2}=0.0018$ above which noise-free one-step inference stabilizes $C_\pm$. Indeed, noise-free one-step fits remain chaotic at $\dt=0.001$ and $0.002$ ($\lambda_{\max}=0.88$ and $0.84$) but lose chaos by $\dt=0.003$ ($\lambda_{\max}=-0.04$). With $5\%$ measurement noise, one-step regression fails to recover chaos at any interval down to $\dt=0.001$, where the $1/\dt$ noise bias of Eq.~\eqref{eq:noiseterm} takes over (Fig.~\ref{fig:dynamics}g). Conversely, SIGMA fitted to the noisy records maintains $\lambda_{\max}\in[0.89,0.91]$ from $\dt=0.005$ to $0.042$, decreasing to $0.86$ and $0.77$ at $\dt=0.057$ and $0.077$ as $\dt$ approaches the fastest attractor timescale (Sec.~\ref{sec:family}).

Three general spectral distortions follow from this map. Oscillatory modes acquire a negative shift of their real part, so that unstable spirals inside the stabilization band are inferred as stable. Real negative eigenvalues are compressed below the ceiling $1/\dt$, which obscures relaxation times shorter than the sampling step. Finally, measurement noise adds the $1/\dt$ shift of Eq.~\eqref{eq:noiseterm}, which converts weakly damped foci into overdamped nodes. We verified all three in four systems, namely the Lorenz system, a bistable double well, the FitzHugh--Nagumo model, and a van der Pol oscillator with state-dependent noise, each tested at 16 to 20 sampling intervals with and without $5\%$ measurement noise (see Appendices~\ref{app:systems} and \ref{app:checks} for details). In every system, the one-step eigenvalue shift tracks the analytical prediction along both the noise-free ($\propto\dt$) and noisy ($\propto1/\dt$) branches (Fig.~\ref{fig:dynamics}h). The noise-free median ratios of observed to predicted shift are $0.99$ (Lorenz), $1.09$ (double well), and $1.12$ (FitzHugh--Nagumo). For the van der Pol oscillator, the ratio is $0.54$, because its unstable fixed point lies in the unvisited interior of the limit cycle at a distance of $1.2$ from it, so that its Jacobian is an extrapolation of the fitted polynomial. In addition, the leading-order noise term of Eq.~\eqref{eq:noiseterm} accounts for $60$ to $89\%$ of the additional shift under noise. Whether the attractor survives depends on the position of the eigenvalue relative to the stabilization band. Unlike the Lorenz wings, the van der Pol focus ($0.400\pm0.917\,\mathrm{i}$) remains outside the band up to $\dt=0.5$, so that one-step inference preserves the limit cycle and the double-well bistability while distorting their timescales, broadening the van der Pol period distribution sevenfold and inflating the double-well switching rate by $30\%$ (Figs.~\ref{fig:sdw} and \ref{fig:svdp}).

The same stabilization mechanism operates in high dimensions. On the 40-site Lorenz-96 lattice of Fig.~\ref{fig:structure}f (50 trajectories of 100 time units, $\dt=0.08$, $5\%$ measurement noise, fitted in a quadratic basis of 861 functions per site without assuming translation invariance), the true drift has $\lambda_{\max}=1.73$ and Kaplan--Yorke dimension $27.1$. SIGMA recovers $\lambda_{\max}=1.72$, dimension $27.2$, and the full spectrum of 40 exponents. In contrast, the one-step drift, which contains the spurious long-range couplings of Fig.~\ref{fig:structure}f and an inflated linear damping ($-2.10$ instead of $-1$), has no positive Lyapunov exponent and collapses onto a periodic traveling wave (Fig.~\ref{fig:dynamics}i). The coefficients of both fits and the statistics of the simulated models are reported in Fig.~\ref{fig:sl96}.

\subsection{A family of lag-moment estimators and the operating range of SIGMA}
\label{sec:family}

The preceding sections compared two estimators that Sec.~\ref{sec:lagfamily} places at opposite ends of a single family. This raises three questions, namely how the results vary across the family, where the operating range of SIGMA ends, and whether a fit can indicate that it lies outside this range or lacks a required basis function.

\begin{figure*}[tp]
\centering
\includegraphics[width=\textwidth]{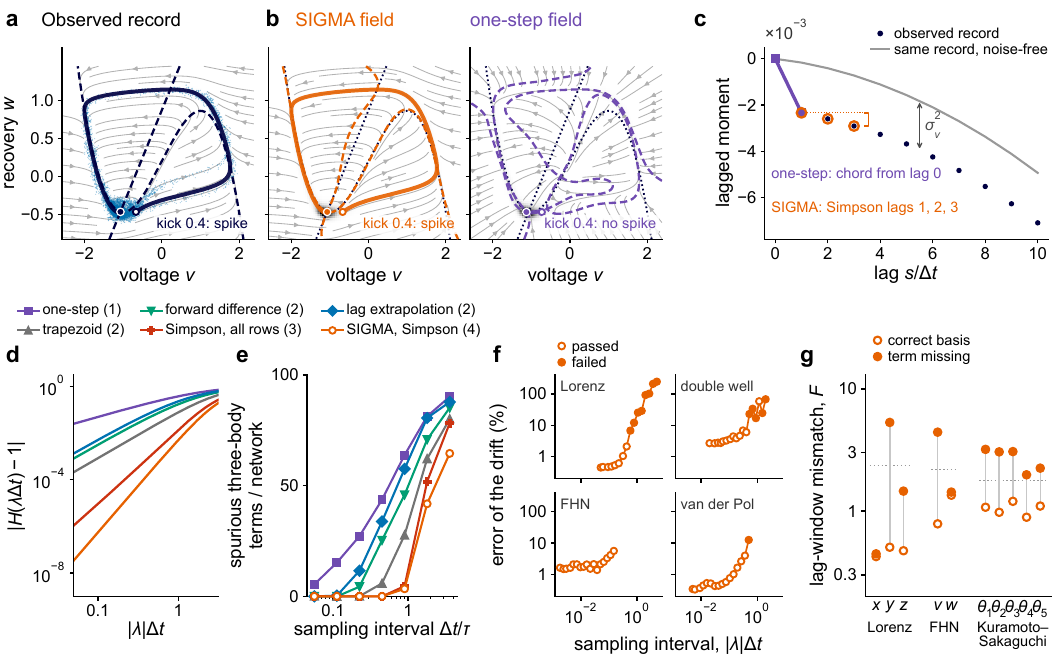}
\caption{\textbf{SIGMA as the most accurate member of a family of lag-moment estimators, its operating range, and two internal checks of a fit.}
\textbf{(a)} Phase plane of the stochastic FitzHugh--Nagumo (FHN) model showing the observed record of one trajectory ($\dt=0.04$, $5\%$ measurement noise; dots), the nullclines (dashed), and the response to a voltage kick of $0.4$ from rest (solid).
\textbf{(b)} Drift fields inferred by SIGMA and by one-step regression from 50 such records, showing their nullclines (dashed), the true nullclines (dotted), and the response to the same kick.
\textbf{(c)} Lagged moment of the voltage with its later increment for the record in (a) and for the same record without measurement noise, which differ at every positive lag by the variance of the measurement noise in $v$ (labeled $\sigma_v^{2}$ in the panel). One-step regression uses the chord from lag zero, whereas SIGMA uses the Simpson panel on lags one to three.
\textbf{(d)} Deviation of the transfer function $H(\lambda\dt)$ of Eq.~\eqref{eq:transfer} from one for a stable real mode for six lag designs; the order $q$ of each design is given in the legend.
\textbf{(e)} Mean number of spurious three-body terms per network at the longest record, $T/\tau=1.4\times10^{6}$, as a function of the sampling interval for the six designs of (d) on the pairwise networks of Fig.~\ref{fig:example}.
\textbf{(f)} Relative error of the SIGMA drift field as a function of the sampling interval in units of the leading eigenvalue for four systems with $5\%$ measurement noise; filled markers indicate fits that fail the self-check, i.e., whose leading finite-sampling term exceeds the standard error of a coefficient.
\textbf{(g)} Hotelling statistic $F$ of the difference between SIGMA fits over two lag windows for each equation of three systems with the correct basis (open symbols) and with a term removed (filled symbols); dotted lines mark the $5\%$ level with the Bonferroni rule across the equations of a system.}
\label{fig:estimator}
\end{figure*}

We first illustrate the contrast between the two ends of the family on an excitable system, the stochastic FitzHugh--Nagumo model in the regime of a single stable resting focus [Eq.~\eqref{eq:fhn} in Appendix~\ref{app:checks}]. From 50 trajectories of 300 time units sampled at $\dt=0.04$ with $5\%$ Gaussian measurement noise and fitted in a fifth-degree polynomial basis (Fig.~\ref{fig:estimator}a), SIGMA reproduces the true nullclines, the resting focus ($-0.105\pm0.282\,\mathrm{i}$ compared with $-0.104\pm0.280\,\mathrm{i}$), and the excitation threshold (a minimum voltage kick of $0.32$ in both). In contrast, the one-step nullclines fold back on themselves, the resting state becomes an overdamped node (eigenvalues $-1.98$ and $-6.09$), and the excitation threshold rises to $0.56$, so that a kick of $0.4$ no longer elicits a spike (Fig.~\ref{fig:estimator}b). Overall, SIGMA achieves relative drift and diffusion errors of $1.7\%$ and $4.1\%$ compared with $155\%$ and $1740\%$ for one-step regression, whose simulated model fires $38\%$ too often (Fig.~\ref{fig:sfhn}). The lagged moments show where the two estimators differ (Fig.~\ref{fig:estimator}c). For this record, the sampling step is small relative to the resting dynamics ($\dt\,|\mathrm{Re}\,\lambda|=0.004$), so the composition bias is negligible. However, the variance of the measurement noise ($2.11\times10^{-3}$) displaces the moment at every positive lag, which makes the chord from zero lag used by one-step regression $14$ times its noise-free value. Using lags one to three ($k_1=1$) cancels this offset, and the observed increment ($-0.57\times10^{-3}$) is close to the noise-free value ($-0.56\times10^{-3}$). The failure of the one-step model is therefore driven almost entirely by the noise term of Eq.~\eqref{eq:noiseterm}.

To evaluate the generator composition term across the family of Eq.~\eqref{eq:class}, we compared six lag designs built from the same lagged moments. These are one-step regression ($q=1$), the three-point forward difference, the extrapolation of one-step fits over the first three lags to zero lag, and the trapezoidal rule over two intervals (all $q=2$), a Simpson stack that integrates from zero lag to both upper lags ($q=3$), and the Simpson panel of SIGMA ($q=4$). For a stable real mode with $|\lambda|\dt=0.1$, the deviation $|H-1|$ of the transfer function drops by nearly five orders of magnitude along this list, from $0.048$ for one-step regression to between $8\times10^{-4}$ and $5\times10^{-3}$ for the second-order rules, $9\times10^{-6}$ for the Simpson stack, and $6\times10^{-7}$ for the Simpson panel. At $|\lambda|\dt=1$, it falls from $0.37$ to $0.005$ between the two ends of the family (Fig.~\ref{fig:estimator}d).

Applying all six designs to the pairwise network ensemble of Sec.~\ref{sec:networks}, with the same basis and the same statistical test, confirms that increasing $q$ shifts the false-discovery boundary toward coarser sampling and longer records without eliminating it (Fig.~\ref{fig:estimator}e). At $\dt/\tau=0.45$ and the longest record ($T/\tau=1.4\times10^{6}$), the four rules of first and second order report $44$, $25$, $34$, and $5.9$ spurious three-body terms per network, whereas the two Simpson designs report at most $0.05$. At $\dt/\tau=0.9$, the numbers are $64$, $46$, $58$, $28$, $4.7$, and $3.5$ in the order listed above, and at $\dt/\tau=3.6$ all six designs report between $65$ and $90$ of the 180 candidates. The onset $T^*$ moves to longer observation periods with increasing $q$ (Fig.~\ref{fig:sfamily}). For one-step regression it scales as $\dt^{-1.95}$ for $\dt/\tau\le0.45$, for the forward difference it approaches the predicted $\dt^{-4}$ scaling between $\dt/\tau=0.22$ and $0.45$, and the two Simpson designs reach it only at $\dt/\tau=0.9$, at $T^*/\tau=4.8\times10^{5}$ for the stack and $8.1\times10^{5}$ for SIGMA, where the leading term of the panel predicts $4.3\times10^{5}\,\tau$.

The operating range of SIGMA is therefore finite, and the self-check of Sec.~\ref{sec:checksmethod} identifies its boundary directly from the fit. Across the 67 fits of the four systems of Sec.~\ref{sec:dynamics} with $5\%$ measurement noise, the SIGMA drift error stays near its statistical level over one to two decades of $\dt$ and rises once $|\lambda|\dt$, the interval in units of the leading eigenvalue at the fixed point, approaches one half (Fig.~\ref{fig:estimator}f). The self-check ratio, the largest ratio of the leading finite-sampling term to the standard error of the corresponding coefficient, first exceeds one at this transition, at $|\lambda|\dt=0.58$ for the Lorenz system (where the error rises from $2.1\%$ to $6.8\%$), $0.53$ for the double well ($6.0\%$ to $23\%$), and $0.50$ for the van der Pol oscillator ($4.0\%$ to $13\%$). It never exceeds one for the FitzHugh--Nagumo model, whose error is $5.7\%$ at the coarsest interval ($|\lambda|\dt=0.15$). All 14 failing fits have drift errors between $6.8\%$ and $245\%$, whereas 52 of the 53 passing fits remain below $7\%$, the exception lying beyond the first failing interval of the double well. For noise-free Lorenz records at $\dt=0.04$, the ratio is $0.6$, indicating that the record could be $26$ times longer before the finite-sampling term of SIGMA reaches three standard errors. Evaluated with $q=1$, the same expression predicts the coefficient differences between one-step regression and SIGMA from the SIGMA fit alone, with correlations of $0.96$ for the Lorenz system at $\dt=0.01$ and $0.97$ to $0.99$ for the double well at $\dt=0.02$ to $0.08$ (Fig.~\ref{fig:sselfcheck}a).

Within this range, the accuracy of SIGMA is limited by the observation period rather than by the sampling interval. When $\dt$ multiplied by the fastest local rate at the fixed point is below one, SIGMA recovers the leading eigenvalue within $10\%$ in $40$ of $53$ combinations of system and interval, compared with $3$ of $61$ for one-step regression (Fig.~\ref{fig:sselfcheck}c). For the FitzHugh--Nagumo model, the drift error of SIGMA stays below $10\%$ in $113$ of $170$ combinations of sampling interval and noise level and its diffusion error in $85$, compared with $23$ and none for one-step regression. With increasing observation period, the two errors decrease as $T^{-0.57}$ and $T^{-0.53}$ to $0.7\%$ and $1.3\%$, whereas the one-step errors remain at $630\%$ and $6800\%$ (Fig.~\ref{fig:sfhnrange}). Moreover, constraining $\widehat{\bD}(\bx)$ to be positive semidefinite at the observed states (Sec.~\ref{sec:moments}) reduces the share of attractor states with an indefinite diffusion matrix from $18\%$ to $0.6\%$ for the Lorenz record and lowers the diffusion error from $54\%$ to $30\%$, and for the van der Pol oscillator it removes the marginal indefiniteness found at $57\%$ of the states (Fig.~\ref{fig:sselfcheck}d).

Finally, the lag-consistency test of Sec.~\ref{sec:checksmethod} detects omitted basis terms. Comparing SIGMA fits over windows of 5 and 13 quadrature intervals, both with $k_1=1$, yields Hotelling statistics $F$ between $0.42$ and $1.35$ for the ten equations of the Lorenz, FitzHugh--Nagumo, and Kuramoto--Sakaguchi systems with complete bases ($p=1.0$, $0.45$, and $0.80$; Fig.~\ref{fig:estimator}g). Removing the bilinear terms $xz$ and $xy$ from the Lorenz basis raises the statistic of the $y$ equation to $5.3$ (critical level $2.4$, $p=6\times10^{-5}$), and removing the cubic term from the FitzHugh--Nagumo basis raises the statistic of the voltage equation to $4.4$ (critical level $2.2$, $p=3\times10^{-4}$). When the oscillators with three-body coupling are fitted with a purely pairwise basis, all five equations exceed the critical level, with $F$ between $2.0$ and $3.2$ ($p=2\times10^{-6}$), and the basis is already rejected with 10 of the 50 trajectories ($p=0.013$). In contrast, the closest one-step analog, which compares one-step fits at $\dt$ and $2\dt$, rejects every correctly specified model ($F$ between $27$ and $6300$), because the one-step coefficients depend explicitly on the sampling interval through Eq.~\eqref{eq:limit}. Across the 20 pairwise networks of Sec.~\ref{sec:networks}, the $p$-values of the SIGMA test are compatible with a uniform distribution (Kolmogorov--Smirnov $p=0.09$), with rejection rates of $4$ to $8\%$ compared with approximately $90\%$ for the one-step comparison (Fig.~\ref{fig:sbasis}).

\subsection{Higher-order interactions in resting-state electroencephalography}
\label{sec:eeg}

For experimental recordings, no ground-truth governing equations are available. We therefore examine whether a higher-order contribution inferred from resting-state electroencephalography (EEG) can be distinguished from that obtained for controls without higher-order interactions. In Ref.~\cite{delabays2025hypergraph}, THIS, a sparse regression of one-step finite differences on state monomials, was applied to recordings from 109 subjects with eyes open and with eyes closed, sampled at $160$~Hz and averaged over seven scalp zones~\cite{schalk2004bci,goldberger2000physiobank}, and attributed approximately $60\%$ of the inferred dynamics to interactions among three and four zones. A Bayesian variant with the same preprocessing reported an even larger share of approximately $80\%$ across pruning levels~\cite{tang2026bayesian}. To evaluate this finding without ground truth, we constructed matched control records with the same number and duration as the recordings (see Appendix~\ref{app:eeg} for details). Three null controls contain no higher-order terms, namely phase-randomized surrogates that preserve the auto- and cross-spectra of each recording~\cite{prichard1994generating}, a linear stochastic model fitted to the covariance of the data (linear control), and the same model with cubic self-interactions (self-interaction control). Two planted-term controls contain eight terms involving three and four zones, with true higher-order shares of approximately $0.2$ and $0.4$ (weak and strong). Finally, in the planted-hypergraph control, the hypergraph inferred by THIS is planted at its reported strength. This control represents the recordings as they would be if the inferred hypergraph were correct, and it therefore does not depend on whether a surrogate preserves the relevant structure.

\begin{figure*}[tp]
\centering
\includegraphics[width=\textwidth]{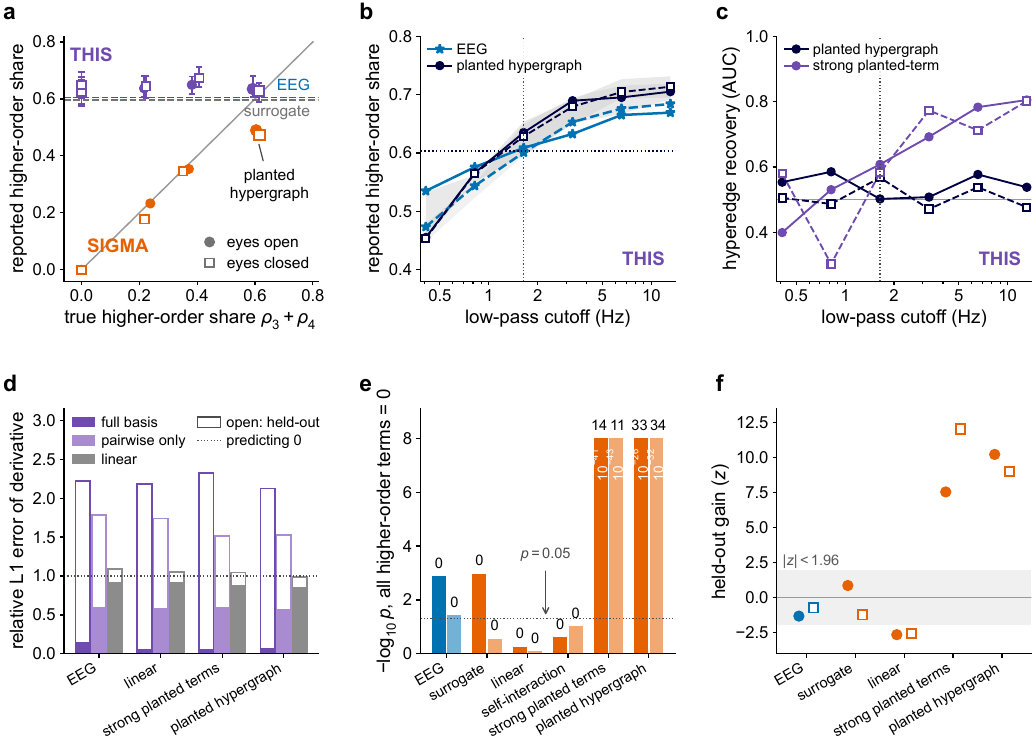}
\caption{\textbf{Assessing an inferred higher-order structure in resting-state EEG with matched controls, a joint test, and held-out prediction.}
\textbf{(a)} Higher-order share reported by THIS and by SIGMA as a function of the true share for the simulated controls (filled circles, eyes open; open squares, eyes closed); horizontal dashed lines mark the THIS shares for the EEG recordings (blue) and the phase-randomized surrogate (gray), while SIGMA reports zero for both. The diagonal marks equality, and the label indicates the planted-hypergraph control.
\textbf{(b)} Median higher-order share reported by THIS as a function of the cutoff of its low-pass filter for the recordings and for the planted-hypergraph control (solid, eyes open; dashed, eyes closed); the gray band shows the range of the three null controls, the horizontal dotted line the true share of the planted-hypergraph control, and the vertical dotted line the default cutoff.
\textbf{(c)} Area under the receiver operating characteristic curve with which THIS separates planted from absent hyperedges as a function of the same cutoff, for the three-body terms of the strong planted-term control and for the planted-hypergraph control (solid, eyes open; dashed, eyes closed); the horizontal line marks chance and the vertical dotted line the default cutoff.
\textbf{(d)} Relative error of the derivative predicted by THIS on the samples used for the fit (filled bars) and on the second half of the record (open bars) for the full basis, for the terms that involve at most one other zone, and for the linear terms; the dotted line is the error of a prediction of zero.
\textbf{(e)} Joint test by SIGMA that all higher-order coefficients vanish, shown as $-\log_{10}p$ for eyes open (dark bars) and eyes closed (light bars); bars are truncated at eight, with the value of $p$ printed inside, and the numbers above the bars give the higher-order terms declared significant individually.
\textbf{(f)} Gain in the description of the second half of each record from the higher-order terms of a SIGMA model fitted to the first half, in units of its jackknife standard error; the band marks $|z|<1.96$.
The null controls are the surrogate, the linear control, and the self-interaction control, and the default settings of THIS are those of Ref.~\cite{delabays2025hypergraph}. Data are from Refs.~\cite{schalk2004bci,goldberger2000physiobank}; the controls and the analyses are described in Appendix~\ref{app:eeg}.}
\label{fig:eeg}
\end{figure*}

We first compared the higher-order share that each method reports with its true value in the controls (Fig.~\ref{fig:eeg}a). THIS was run with the code and parameters of Ref.~\cite{delabays2025hypergraph}, referred to as its default settings. For the recordings, it yields a median higher-order share of $0.61$ with eyes open and $0.60$ with eyes closed, which reproduces the reported value. However, it also returns a share between $0.60$ and $0.67$ on every control, whose true share ranges from zero for the null controls to $0.59$ and $0.61$ in the two states for the planted-hypergraph control. SIGMA was applied to the same records with a cubic polynomial basis, $k_1=1$, a lag window of $0.1$~s, and the subjects as jackknife blocks, and each of the 245 higher-order coefficients was tested individually. It reports no higher-order term on the three null controls. On the planted-term controls, whose eight planted terms correspond to $14$ nonzero higher-order coefficients in the centered coordinates of the fit, it reports $6$ to $14$ terms, of which three are false in one condition and all others are true, and on the planted-hypergraph control it reports $33$ and $34$ terms, all of which are true. The share computed from the detected terms follows the true share on the planted-term controls. For the planted-hypergraph control it amounts to $0.49$ and $0.47$, below the true values of $0.60$ and $0.62$ in the standardized and centered coordinates of the SIGMA fits, because most of its approximately $170$ terms are individually too small to be detected. In the recordings, SIGMA reports no higher-order term in either state.

The share reported by THIS is governed instead by the low-pass filter that precedes the regression (Fig.~\ref{fig:eeg}b). As the cutoff is raised from $0.4$ to $13$~Hz (default $1.6$~Hz), the share of the recordings increases from $0.54$ to $0.67$ with eyes open and from $0.47$ to $0.68$ with eyes closed, and at every cutoff it lies within $0.05$ of the range spanned by the three null controls. The share of the planted-hypergraph control increases in the same manner, from $0.45$ to $0.70$ with eyes open and to $0.71$ with eyes closed, and it crosses the true share of this control between half the default cutoff and the default cutoff. Moreover, THIS does not identify the planted hyperedges (Fig.~\ref{fig:eeg}c). At the default cutoff, the area under the receiver operating characteristic curve for the three-body terms of the strong planted-term control is $0.61$ and $0.58$ in the two states and reaches $0.80$ only at the largest cutoff, and for the planted-hypergraph control it remains between $0.47$ and $0.59$ at all cutoffs, close to the chance value of $0.5$. The hypergraph inferred from the recordings is therefore not recovered by the same analysis when it is the true interaction structure. Consistent with this, the fitted models do not generalize within a record (Fig.~\ref{fig:eeg}d). The relative error of the predicted derivative is $0.19$ and $0.11$ on the samples used for the fit and exceeds $2$ on the second half of the same record, compared with an error of one for a prediction of zero, for the recordings and for every control. Two properties of the analysis contribute to this behavior, namely that approximately $2000$ coefficients are determined from $1000$ samples of each record, and that the finite difference of a low-pass filtered signal is governed by the filter as much as by the dynamics. The filter and the finite difference are shared by the Bayesian variant~\cite{tang2026bayesian}, which we did not apply to the controls and whose authors note that the stability of its share does not constitute a test for higher-order interactions.

Because individually weak terms can escape detection, as in the planted-hypergraph control, we also tested all higher-order coefficients of the SIGMA fits jointly (Fig.~\ref{fig:eeg}e). This joint test rejects their absence with $p<10^{-13}$ on the planted-term and planted-hypergraph controls and does not reject it on the linear and self-interaction controls, for which $p\geq0.095$. For the recordings, it gives $p=1.3\times10^{-3}$ with eyes open and $p=0.037$ with eyes closed. However, the surrogate, in which the phase randomization removes any nonlinear dependence, gives $p=1.0\times10^{-3}$ and $p=0.27$, so that the departure with eyes open cannot be attributed to higher-order interactions. Likewise, fitting SIGMA to the first half of each record and evaluating the lagged moments of the second half (Fig.~\ref{fig:eeg}f) shows that the higher-order terms improve the held-out description by $7.6$ to $12.1$ standard errors on the strong planted-term and planted-hypergraph controls, whereas no improvement is found on the surrogate and the linear control. For the recordings, the gain is $-1.3$ and $-0.7$ standard errors.

SIGMA thus detects higher-order interactions of the reported strength in records of this length and sampling rate, yet finds none in the recordings. The recordings are therefore not consistent with the inferred hypergraph at its reported strength, and the higher-order share obtained from the one-step regression reflects the analysis settings rather than the interaction structure. This conclusion does not exclude weaker higher-order couplings or interactions between finer spatial units than the seven zones. The origin of the excess also differs in part from that of the model systems above. On the strong planted-term control resampled at intervals from $1.6$ to $50$~ms, one-step regression on the basis used by SIGMA reports up to $24$ spurious higher-order terms where SIGMA reports at most four, in line with Secs.~\ref{sec:networks} and \ref{sec:threebody}, whereas the share reported by THIS is dominated by the filter and by the number of fitted coefficients.

\section{Discussion}
\label{sec:discussion}

The interaction order inferred from an empirical time series is a joint property of the underlying dynamical system and the manner in which it is observed.
A one-step estimator asks how the state after one sampling interval depends on the state at the start of that interval, and it answers that discrete-time question accurately.
Indeed, the three-body terms reported on the wedges and two-step paths of a strictly pairwise network are genuine features of the finite-time transition map.
However, they are incorrect as statements about the continuous-time generator, which defines the instantaneous physical mechanism governing the system.
Because reconstructed models are interpreted mechanistically and integrated to locate fixed points, assess stability, and predict collective transitions, conflating the discrete-time map with the continuous-time generator has qualitative consequences.
Across the systems studied here, it alters the stability class of an excitable resting state, collapses chaotic attractors into stable equilibria or periodic waves, delays and smears a synchronization transition, and reverses the sign of genuine three-body couplings.
Near fixed points, these distortions follow the eigenvalue map implied by Eq.~\eqref{eq:transfer}, so that systems at risk can be identified directly from their linearization.
In particular, any weakly unstable oscillatory mode with growth rate $\mu$ and frequency $\omega$ is artificially stabilized by one-step inference once $\dt\gtrsim2\mu/\omega^{2}$ ($\dt_c = 0.0018$ for the Lorenz attractor).

Three structural properties explain why this bias has largely escaped notice in data-driven applications.
First, it becomes statistically more certain as more data are collected.
Because the composition and measurement-noise biases remain fixed at a given $\dt$ while the estimation variance shrinks as $T^{-1}$, longer recordings inevitably push absent interactions across any significance threshold.
Equation~\eqref{eq:Tstar} places this false-discovery boundary at $T^*\propto\dt^{-2}$, which gives the classical asymptotic conditions for discretely sampled diffusions~\cite{florenszmirou1989approximate,yoshida1992estimation,kessler1997estimation} a direct meaning for network reconstruction.
Importantly, this boundary is shared by every estimator of the family of Eq.~\eqref{eq:class}.
Higher-order differences, lag extrapolations, and quadrature rules shift it toward coarser sampling and longer records according to their order $q$ without removing it.
Second, standard model-selection safeguards do not protect against these terms.
Because the sampling-induced terms belong to the true conditional mean increment over $\dt$, retaining them lowers the one-step-ahead prediction error, so that cross-validation and information criteria evaluated on one-step residuals select them.
Moreover, these terms concentrate on specific motifs with reproducible signs, as a genuine higher-order structure would.
Third, the biases from finite-time composition ($\propto\dt$) and measurement noise ($\propto R/\dt$) pull in opposite directions, leaving no bias-free sampling interval for uncorrected one-step estimators.
Synthetic benchmarks evaluated at the native integration step without measurement noise miss both effects, which explains why methods validated under idealized conditions can fail on experimental recordings.

The correspondence with second-order phase reduction sharpens the physical interpretation of inferred higher-order couplings.
Finite amplitude relaxation in limit-cycle oscillators and one-step sampling of pairwise phase oscillators generate three-body terms of identical functional form on the same wedge and path motifs~\cite{muolo2026physical,donmez2026reconstructing,bick2024higher}, under the substitution $\dt\leftrightarrow1/a$, where $1/a$ is the amplitude relaxation time.
Because emergent interactions are independent of $\dt$ whereas sampling-induced ones scale linearly with $\dt$, a single-resolution one-step fit cannot separate them.
Moreover, their opposite signs on two-step paths cause one-step inference to erase or invert genuine path couplings as $\dt$ approaches $1/a$.
At leading order, the sender component of the composition bias also matches a coupling transmission delay of $-\dt/2$~\cite{fujii2026emergence}.
Finite sampling, transmission delay, and amplitude relaxation thus form a unified class of mechanisms that project pairwise couplings onto higher-order motifs.
A related case arises in community ecology, where discrete seasonal models acquire apparent higher-order species interactions from continuous-time pairwise competition within the growing season~\cite{letten2019mechanistic,kleinhesselink2022detecting}.

SIGMA addresses these biases by reconstructing the continuous-time generator directly from exact finite-lag integral identities.
Combining multi-lag Simpson quadrature, analytical corrections for Gaussian measurement noise, and a positive minimum time lag yields closed-form linear equations for nonlinear drift, state-dependent diffusion, and couplings of arbitrary order in a single pass over the data.
Within the family of Eq.~\eqref{eq:class}, SIGMA has fourth-order accuracy ($q=4$) and resolves the generator whenever $\dt$ stays below roughly half the fastest timescale in the basis, $\dt/\tau\lesssim0.5$.
Moreover, the data themselves indicate whether a fit lies in this regime, through the finite-sampling self-check and the lag-consistency test.
The treatment of measurement noise likewise separates what is guaranteed from what is assumed.
With $k_1\ge1$, the detection of an interaction depends neither on the assumed variance nor on the form of a symmetric noise distribution, whereas the estimated amplitudes rely on the Gaussian correction.
The positive minimum time lag trades an increase in finite-sample variance for moment equations that remain unbiased under measurement noise, and the closed-form solution avoids the prohibitive scaling of likelihood-based path integration in large networks.

Placing SIGMA alongside related lag-based estimators clarifies these trade-offs.
Trapezoidal intervals, three-point forward differences, and zero-lag extrapolations correspond to published coarse-sampling corrections~\cite{ragwitz2001indispensable,wanner2024higher,gerardos2025principled} and improve on one-step regression in the order of their transfer functions.
Lagged instruments~\cite{wanner2024higher} and time-domain weak-form estimators~\cite{ruzayqat2026waives} share the positive minimum time lag, and the latter also share the corrected observables and the lag-based estimation of the noise covariance, all of which draw on classical errors-in-variables theory~\cite{stefanski1989unbiased,nakamura1990corrected,cheng1998polynomial}.
The key difference is the underlying identity.
A time-domain weak form requires many samples within a window shorter than the process memory, whereas the generator identity requires three lags within that memory.
Conversely, weak-form estimators build on a mature asymptotic theory of generalized-method-of-moments estimators~\cite{hansen1982large}, whereas the finite-sample coverage of the block-jackknife confidence intervals of SIGMA merits further study.
Combining the moment equations of SIGMA with model selection criteria developed for one-step likelihoods~\cite{gerardos2025principled} also remains an open direction.

In practice, our results establish a concrete validation protocol for empirical data without ground truth, as illustrated by the resting-state EEG analysis.
First, any inferred interaction structure should be compared with matched controls of known structure, including a control in which the inferred structure itself is planted, to verify that the analysis can distinguish its own result from its absence.
Second, inferred couplings and timescales should remain invariant under subsampling, added synthetic noise, and preprocessing choices that leave the dynamics unchanged, such as the cutoff of a smoothing filter.
Third, terms that belong to the generator should improve the description of held-out data when the continuous-time model is integrated forward or its lagged moments are evaluated, rather than only lowering in-sample or one-step residuals.
Finally, given a reconstructed pairwise model, Eq.~\eqref{eq:limit} predicts which spurious three-body motifs a one-step analysis of the same dataset would report and beyond what observation period $T^*$, so that existing one-step results can be checked without collecting new data.
In the EEG recordings, the higher-order share obtained from one-step regression did not differ between the recordings and the controls and varied with the filter cutoff, and the fitted models did not describe held-out data.
In contrast, SIGMA detected the planted hypergraph and found no higher-order term in the recordings.
This outcome bounds the strength of higher-order interactions among the seven scalp zones without excluding weaker couplings or interactions between finer spatial units.

The generator moment framework opens several natural extensions.
Adaptive selection of the lag window and an efficient weighting of the lag rows can improve statistical efficiency in multiscale systems, while combining finite-lag moment equations with local likelihoods could approach the Cram\'er--Rao bound in low dimensions.
Because the detection of interactions with $k_1\ge1$ does not rely on the Gaussian form of the noise, generalizing the recovery of amplitudes beyond Gaussian noise requires only replacing the deconvolution operator, which exists for broader exponential families.
In addition, extending $k_1$ beyond the noise correlation time handles temporally correlated measurement errors.
Although non-Markovian memory and latent variables require expanding the state space or adopting generalized Langevin models, within the broad class of discretely observed, noisy Markov diffusions the infinitesimal generator is the fundamental physical object that is invariant to the observation process.
SIGMA estimates it directly from the lags at which the system is sampled, with a remainder whose order and operating range follow from the same theory that governs one-step inference.

\begin{acknowledgments}
This research was funded by Natural Sciences and Engineering Research Council of Canada (NSERC) Discovery Grants awarded to A.J.G. (RGPIN-2020-05347) and J.D. (RGPIN-2026-04380), and by the Alberta Children's Hospital Research Institute (ACHRI), the Azrieli Accelerator, and the Hotchkiss Brain Institute (HBI). A.A. received fellowship support from ACHRI and HBI.
\end{acknowledgments}

\section*{Competing interests}

A.J.G. and A.A. are co-founders of Stocast Dynamics Corp., a company established to develop and commercialize the computational methods described in this manuscript. Both authors hold equity in the company and may benefit financially from the commercialization of these methods. The remaining author declares no competing interests.

\section*{Author contributions}
A.A. developed the method, conducted the research, and analyzed the data. A.A., A.J.G., and J.D. contributed to the writing of the manuscript. All authors read and revised the manuscript.

\section*{Data availability}
All model simulations are reproducible from the code and initial conditions, which will be made publicly available upon publication. The EEG data used in this manuscript are publicly available~\cite{schalk2004bci,goldberger2000physiobank}, as is the code from Ref.~\cite{delabays2025hypergraph}.

\section*{Software availability and licensing}

The SIGMA software implementation will be made publicly available upon publication for non-commercial research and educational purposes under a separate software licence. Commercial use of the software requires a separate commercial licence from Stocast Dynamics Corp. The Creative Commons licence governing this manuscript does not extend to the associated software or confer any patent rights. Inquiries regarding commercial licensing should be directed to A.A.
\appendix

\section{Limit of lag-moment estimators and the structure of its terms}
\label{app:tree}

\subsection{Transfer function of a lag design}

For noise-free data and a stationary record, the lagged moments in Eq.~\eqref{eq:class} are $\langle\bTheta(\bX_t)\,\psi(\bX_{t+k\dt})\rangle=\langle\bTheta\,P^{k}\psi\rangle$, where $P=e^{\dt\Lop}$ is the one-interval propagator. Equation~\eqref{eq:class} therefore reads $\langle\bTheta\,\sigma(P)\widehat F_i\rangle=\dt^{-1}\langle\bTheta\,\rho(P)\,x_i\rangle$ for the fitted field $\widehat F_i=\mathbf{c}_i^{\T}\bTheta$. Because $\rho(1)=0$, the function $\rho(e^{\ell})/\ell$ is entire, so that $\dt^{-1}\rho(P)\,x_i=[\rho(e^{\dt\Lop})/(\dt\Lop)]\,\Lop x_i$ with $\Lop x_i=F_i$. Moreover, since $\sigma(1)\neq0$, the operator $\sigma(P)$ is invertible as a power series in $\dt$, and the moment equations are solved order by order by $\widehat F_i=H(\dt\Lop)F_i$ with the transfer function of Eq.~\eqref{eq:transfer}. When $F_i$ lies in the span of the basis, writing $\widehat F_i=F_i+\delta_i$ and retaining the leading order gives $\langle\bTheta\,\delta_i\rangle=c_q\,\dt^{q}\langle\bTheta\,\Lop^{q}F_i\rangle$, that is, $\delta_i=\Proj[c_q(\dt\Lop)^{q}F_i]$. For one-step regression, $\sigma=1$ and $\widehat F_i=\Proj[H(\dt\Lop)F_i]$ holds without expansion, which recovers Eq.~\eqref{eq:limit}. Note that this construction requires the candidate functions to be evaluated at the earliest time of every moment; estimators that use backward lags or windows centered on the candidate functions involve the time-reversed propagator and therefore do not belong to this family.

\begin{table*}[tb]
\caption{Generating polynomials, transfer function, order $q$, and leading coefficient $c_q$ of Eq.~\eqref{eq:transfer} for four lag designs.}
\label{tab:designs}
\begin{ruledtabular}
\begin{tabular}{lllll}
Design & $\rho(z)$ & $\sigma(z)$ & $H(\ell)$ & $q,\ c_q$\\
\hline
One-step difference & $z-1$ & $1$ & $(e^{\ell}-1)/\ell$ & $1,\ \tfrac12$\\
Three-point forward difference & $(-3+4z-z^{2})/2$ & $1$ & $(-3+4e^{\ell}-e^{2\ell})/(2\ell)$ & $2,\ -\tfrac13$\\
Trapezoidal interval & $z-1$ & $(1+z)/2$ & $\tanh(\ell/2)/(\ell/2)$ & $2,\ -\tfrac1{12}$\\
Simpson panel & $z^{2}-1$ & $(1+4z+z^{2})/3$ & $3\sinh\ell/[\ell(2+\cosh\ell)]$ & $4,\ -\tfrac1{180}$\\
\end{tabular}
\end{ruledtabular}
\end{table*}

Table~\ref{tab:designs} lists four members of the family. A design with $H\equiv1$ would require $\rho(z)/\sigma(z)=\ln z$ on a set of propagator eigenvalues with an accumulation point, which no pair of polynomials satisfies. Every design therefore has a finite order $q$, and its consequence for the interaction order is determined by the structure of $\Lop^{q}F_i$ derived below. For a linear mode with $\Lop\psi=\lambda\psi$, Eq.~\eqref{eq:transfer} gives the inferred rate $\widehat\lambda$ through $\widehat\lambda\,\dt=\rho(e^{\lambda\dt})/\sigma(e^{\lambda\dt})$, which for one-step regression is the map $\lambda\mapsto(e^{\lambda\dt}-1)/\dt$ used in Sec.~\ref{sec:dynamics}. A design assigns the correct sign to $\mathrm{Re}\,\widehat\lambda$ for every mode only if $\mathrm{Re}[\rho(z)/\sigma(z)]$ has the sign of $|z|-1$ throughout the complex plane. This requirement is the condition of $A$-stability for the pair $(\rho,\sigma)$ regarded as a linear multistep method. By Dahlquist's second barrier, the order of such a pair cannot exceed two~\cite{dahlquist1963special}, a bound that the trapezoidal rule attains. A design of higher order therefore misassigns the stability of some modes once $|\lambda|\dt$ is sufficiently large, so that accuracy at small $|\lambda|\dt$ and a correct sign at every $|\lambda|\dt$ cannot be achieved simultaneously. For example, one-step regression infers weakly unstable oscillations as stable (Sec.~\ref{sec:dynamics}), whereas the Simpson panel, whose transfer function is real on the imaginary axis, leaves a marginal oscillation marginal.

All fits in this work stack one Simpson panel for every initial lag. Every row therefore has the panel transfer function of Table~\ref{tab:designs}, and the limit does not depend on the weights given to the rows. In contrast, a stack that takes the composite Simpson integral from the minimum time lag to every upper lag contains rows that span an odd number of intervals and involve a different three-point rule. Its rows do not share a single transfer function, and its leading term is of third order, $H(\ell)-1\simeq c(n)\,\ell^{3}$ with $c(n)=n/[16(n+1)(2n+1)]$ for an even number $n$ of intervals ($1/120$ for $n=2$ and $1/180$ for $n=4$), independently of the minimum time lag.

\subsection{Finite-sampling term of a fitted model}

Because the limit in Eq.~\eqref{eq:transfer} is explicit, the leading finite-sampling term of an estimator can be evaluated from a fitted model. For a polynomial drift and diffusion, $\widehat{\Lop}^{q}\widehat F_i$ is again a polynomial, obtained by applying the fitted generator $q$ times. Its least-squares projection onto the basis under the density of the observed states gives $\mathbf{b}_i=c_q\dt^{q}\,\Proj[\widehat{\Lop}^{q}\widehat F_i]$ with the constants $q$ and $c_q$ of the lag design. We report three quantities for each fit: the dimensionless sampling step $\dt\,\langle|\widehat{\Lop}\widehat\bF|^{2}\rangle^{1/2}/\langle|\widehat\bF|^{2}\rangle^{1/2}$; the largest ratio $r$ of $|b_{\mu i}|$ to the standard error of the corresponding coefficient; and the factor $(z_*/r)^{2}$ by which the record could grow at the same sampling interval before the largest term reaches $z_*$ standard errors (the false-discovery time of Eq.~\eqref{eq:Tstar} for the estimator itself in units of the present observation period). Because this term is of leading order and is evaluated at the fitted model, it is informative only when the sampling step is below one. Evaluated with $q=1$ and $c_1=1/2$ for a SIGMA fit, the same expression predicts the difference between a one-step regression of the record and the SIGMA fit.

\subsection{Tree structure of the composition terms}

Consider the pairwise drift $F_i=g_i(x_i)+\sum_jg_{ij}(x_i,x_j)$ on a directed graph in which a link $j\to i$ is present when $g_{ij}\neq0$, together with a diffusion matrix whose entries $D_{kl}$ depend only on $x_k$ and $x_l$. This class includes state-dependent noise acting on single units and constant correlated noise. We call a subgraph an in-tree rooted at $i$ if it is a directed tree in which all edges point toward $i$. The generator acts on a function $h$ that depends on the units of a set $U$ as $\Lop h=\sum_{k\in U}F_k\,\partial_kh+\tfrac12\sum_{k,l\in U}D_{kl}\,\partial_k\partial_lh$. Each term $g_{kj}\,\partial_kh$ with $k\in U$ depends on the units of $U$ and on the single further unit $j$, which drives $k$, whereas the terms with $g_k$ and with $D_{kl}$ add no unit. Starting from $F_i$, whose terms depend on $i$ and on one unit that drives it, induction on $n$ shows that every term of $\Lop^{n}F_i$ depends only on units contained in the vertex set of an in-tree rooted at $i$ with at most $n+1$ links. Because a unit may drop out of a term in which the dependence on it is linear, the vertex set bounds the support of the term but need not equal it.

Three statements follow for the series in Eq.~\eqref{eq:limit}. First, a term that depends jointly on a set $S$ of $k$ units, in the sense that its mixed derivative with respect to all of them does not vanish, requires an in-tree that spans $S$ and therefore $k-1$ links. Such a term first appears in $\Lop^{k-2}F_i$, at order $\dt^{k-2}$ with the prefactor $1/(k-1)!$. Second, the terms of $\Lop^{k-2}F_i$ that reach $k$ units use every application of the generator to add a unit, which only the drift part can do. The leading coefficient is therefore a sum, over the in-trees that span $S$, of products of the coupling functions and their derivatives, and it does not contain the diffusion. Third, a unit that is not an ancestor of $i$ in the graph belongs to no in-tree rooted at $i$ and is absent at every order, whereas a unit at distance $d$ requires $d$ links and first appears at order $\dt^{d-1}$. The existence of a spanning in-tree is necessary for a $k$-unit term at order $\dt^{k-2}$ and sufficient for generic nonlinear couplings, though exceptions exist: in a linear network every term of $\Lop^{n}F_i$ is linear and only links along directed paths are generated; similarly, a wedge whose couplings do not depend on the state of an affine receiver is not multiplied at any order, and nonlinear dynamics at sender-only units do not create multi-unit terms downstream of linear couplings. Finally, if a diffusion entry depends on a third unit, the diffusion part of the generator adds units as well, and the corresponding links must be included in the graph, with coefficients that then involve the diffusion.

In the presence of diffusion, the series in powers of $\dt$ is in general asymptotic. Nevertheless, each of its orders is controlled, because Taylor's formula for the semigroup and its contraction in $L^{2}$ of the stationary density give $\dt^{-1}\int_0^{\dt}e^{s\Lop}F_i\,\dd s=\sum_{n<m}\dt^{n}\Lop^{n}F_i/(n+1)!+R_m$ with $\|R_m\|\le\dt^{m}\|\Lop^{m}F_i\|/(m+1)!$. These statements hold for the conditional mean increment of the latent process and thus for one-step regression on noise-free data. With measurement noise, the additional term of Eq.~\eqref{eq:noiseterm} follows the statistical dependence structure of the stationary density rather than ancestry in the coupling graph. Likewise, unobserved units invalidate the ancestor rule for the observed ones.

\subsection{Projection onto a finite basis}

The estimator reports the coefficients of $\Proj[H(\dt\Lop)F_i]$ rather than the limiting field itself. If the basis spans $F_i,\Lop F_i,\dots,\Lop^{m-1}F_i$, the coefficients up to order $\dt^{m-1}$ are those of the series and inherit its zeros. The same holds for a basis that contains, with every product of functions of several units, the products of every subset of its factors, provided that the units are independent under the sampling density. Otherwise, a composition term of order $\dt^{n}$ that the basis does not span is distributed by the least-squares projection over the candidate functions correlated with it under the sampling density at the same order $\dt^{n}$, which can include functions of units not joined by an in-tree. In the oscillator networks of Sec.~\ref{sec:networks}, the candidate basis contains the three-body harmonics of $\Lop F_i$ but not its second pair harmonics; the theoretical curves therefore use the projected limit evaluated to all orders (see Appendix~\ref{app:closed}).

\section{Closed forms of the sampling-induced terms and their relation to phase reduction}
\label{app:closed}

\subsection{First-order generator composition}

For the pairwise Kuramoto network of Eq.~\eqref{eq:kuramoto} with drift $F_i=\omega_i+\sum_jK_{ij}\sin(\theta_j-\theta_i)$ and generator $\Lop=\sum_kF_k\partial_k+\tfrac12\sum_kD_k\partial_k^{2}$, direct evaluation of $(\Lop F_i)(\bm{\theta})$ yields
\begin{equation}
\begin{split}
\Lop F_i={}&\sum_jK_{ij}(\omega_j-\omega_i)\cos(\theta_j-\theta_i)\\
&-\frac12\sum_j(D_i+D_j)K_{ij}\sin(\theta_j-\theta_i)\\
&+\frac12\sum_j\sum_{l\neq i,j}K_{ij}K_{jl}\bigl[\sin(\theta_l-\theta_i)\\
&\qquad\qquad\qquad+\sin(\theta_i+\theta_l-2\theta_j)\bigr]\\
&-\sum_{j<l}K_{ij}K_{il}\sin(\theta_j+\theta_l-2\theta_i)\\
&-\frac12\sum_jK_{ij}(K_{ij}+K_{ji})\sin2(\theta_j-\theta_i) .
\end{split}
\label{eq:app_LF}
\end{equation}
Multiplying $\Lop F_i$ by $\dt/2$ according to Eq.~\eqref{eq:limit} yields the complete set of order-$\dt$ terms in the asymptotic one-step drift of unit $i$, summarized in Table~\ref{tab:firstorder}. Because the advective derivative $(\bF\cdot\nabla)F_i=\sum_jK_{ij}\cos(\theta_j-\theta_i)(F_j-F_i)$ splits into the phase velocity $F_j$ of the sending node and $-F_i$ of the receiving node, the two-step path terms ($l\to j\to i$) originate from the evolution of the sender $j$ during $\dt$, whereas the wedge terms ($j\to i\leftarrow l$) originate from the evolution of the receiver $i$. The diffusive component $\tfrac12\sum_kD_k\partial_k^2F_i$ generates no higher-order motifs at order $\dt$, acting only to attenuate each true pairwise coupling by $1-\tfrac{\dt}{4}(D_i+D_j)$. We verified Eq.~\eqref{eq:app_LF} symbolically and numerically against exact conditional mean increments in small networks, confirming that the remainder after including the $\mathcal{O}(\dt^2)$ generator power scales as $\dt^3$.

\begin{table}[b]
\caption{Leading-order ($\mathcal{O}(\dt)$) terms in the asymptotic one-step limit of the strictly pairwise Kuramoto network of Eq.~\eqref{eq:kuramoto} in the equation of unit $i$.}
\label{tab:firstorder}
\begin{ruledtabular}
\begin{tabular}{lll}
Motif & Functional term & Coefficient\\
\hline
Wedge $j\to i\leftarrow l$ & $\sin(\theta_j+\theta_l-2\theta_i)$ & $-\tfrac{\dt}{2}K_{ij}K_{il}$\\
Path $l\to j\to i$ & $\sin(\theta_i+\theta_l-2\theta_j)$ & $+\tfrac{\dt}{4}K_{ij}K_{jl}$\\
Path $l\to j\to i$ & $\sin(\theta_l-\theta_i)$ & $+\tfrac{\dt}{4}K_{ij}K_{jl}$\\
Link $j\to i$ & $\sin2(\theta_j-\theta_i)$ & $-\tfrac{\dt}{4}K_{ij}(K_{ij}+K_{ji})$\\
Link $j\to i$ & $\cos(\theta_j-\theta_i)$ & $+\tfrac{\dt}{2}K_{ij}(\omega_j-\omega_i)$\\
Link $j\to i$ & $\sin(\theta_j-\theta_i)$ & $K_{ij}\bigl[1-\tfrac{\dt}{4}(D_i+D_j)\bigr]$\\
\end{tabular}
\end{ruledtabular}
\end{table}

When the pairwise coupling includes a phase frustration lag $\sin(\theta_j-\theta_i-\alpha)$, the spurious wedge interaction becomes $-\tfrac{\dt}{2}K_{ij}K_{il}\sin(\theta_j+\theta_l-2\theta_i-2\alpha)$ and the two-step pairwise link acquires a lag of $2\alpha$, whereas the three-body path interaction remains unshifted. More generally, for an arbitrary $2\pi$-periodic pairwise coupling function $h(\theta_j-\theta_i)$, the wedge contribution to $\Lop F_i$ takes the form $-K_{ij}K_{il}[h'(x_j)h(x_l)+h(x_j)h'(x_l)]$ and the path contribution takes the form $K_{ij}K_{jl}\,h'(x_j)\,h(\theta_l-\theta_j)$ with $x_j=\theta_j-\theta_i$. Consequently, the clean separation of wedges onto the harmonic $(1,1,-2)$ and paths onto $(2,-1,-1)$ is specific to first-harmonic coupling, whereas general anharmonic couplings populate both harmonics on both motifs. Conversely, strictly linear couplings $F_i=\sum_j A_{ij}x_j$ satisfy $\Lop F_i = \sum_{j,l}A_{ij}A_{jl}x_l$, generating spurious pairwise links along two-step paths without manufacturing higher-order polynomial terms.

\subsection{All-orders semigroup summation and basis projection}

To second order in the coupling strengths $K_{ij}$, the full series in $\dt$ in Eq.~\eqref{eq:limit} can be summed analytically. Because each Fourier mode $e^{\mathrm{i}\mathbf{m}\cdot\bm{\theta}}$ is an eigenfunction of the uncoupled generator with eigenvalue $\lambda_{\mathbf{m}}=\mathrm{i}\,\mathbf{m}\cdot\bm{\omega}-\tfrac12\sum_kD_km_k^{2}$, the exact finite-time weight with which a pairwise Fourier character $p$ is mapped into a three-body product character $q$ over the interval $\dt$ is
\begin{equation}
\bigl[\Lop F_i\bigr]_{p\to q}\,\frac{1}{\dt(\lambda_q-\lambda_p)}\Bigl[\frac{e^{\lambda_q\dt}-1}{\lambda_q}-\frac{e^{\lambda_p\dt}-1}{\lambda_p}\Bigr],
\label{eq:app_allorders}
\end{equation}
whose Taylor expansion begins with $[\Lop F_i]_{p\to q}\,[\tfrac{\dt}{2}+\tfrac{\dt^{2}}{6}(\lambda_q+\lambda_p)+\cdots]$. For uniform phase diffusion $D_k=D$, a three-body harmonic with $\mathbf{m}=(1,1,-2)$ relaxes at rate $3D$, multiplying both first-order motif coefficients by $1-\tfrac43D\dt$ at next order. Validity of the linear formulas in Eqs.~\eqref{eq:wedge} and \eqref{eq:path} therefore requires both $\dt/\tau\ll1$ and $3D\dt\ll1$, explaining why the first-order lines overestimate the empirical motif amplitudes by roughly a factor of two at $\dt/\tau=0.9$ while the all-orders semigroup evaluation matches them exactly (Fig.~\ref{fig:structure}c).

Furthermore, when the candidate basis omits the second-harmonic pairwise terms $\sin 2(\theta_j-\theta_i)$ present in the last line of Eq.~\eqref{eq:app_LF} and the stationary phase distribution is nonuniform, the projection operator $\Proj$ in Eq.~\eqref{eq:limit} projects those omitted second harmonics weakly onto the three-body candidates (shifting the median wedge coefficient at the finest interval to $0.90$ of the unprojected closed form and the path coefficient to $0.99$). All theoretical curves in Figs.~\ref{fig:structure} and \ref{fig:record} therefore evaluate the exact projected semigroup limit $\Proj[\dt^{-1}\int_0^{\dt}e^{s\Lop}F_i\,\dd s]$ in the Krylov subspace generated by applying $\Lop$ under the empirical stationary measure, without any fitted parameters.

\subsection{Duality with second-order phase reduction}

For the network of pairwise-coupled Stuart--Landau oscillators in Eq.~\eqref{eq:sl}, writing $z_i=R_ie^{y_i+\mathrm{i}\theta_i}$ with limit-cycle radius $R_i=\sqrt{a}$ and effective coupling $\kappa_{ij}=K_{ij}R_j/R_i$, the radial amplitude deviation $y_i$ relaxes at rate $2a$. Adiabatically eliminating $y_i$ to second order in $\kappa_{ij}/a$ for identical amplitude growth rates yields the closed-form phase reduction
\begin{equation}
\begin{split}
\dot\theta_i={}&\omega_i+\sum_j\kappa_{ij}\sin(\theta_j-\theta_i)\\
&-\frac{1}{2a}\sum_{j<l}\kappa_{ij}\kappa_{il}\sin(\theta_j+\theta_l-2\theta_i)\\
&+\frac{1}{4a}\sum_j\sum_{l\neq i,j}\kappa_{ij}\kappa_{jl}\bigl[\sin(2\theta_j-\theta_l-\theta_i)\\
&\qquad\qquad\qquad+\sin(\theta_l-\theta_i)\bigr]\\
&-\frac{1}{4a}\sum_j\kappa_{ij}(\kappa_{ij}-\kappa_{ji})\sin2(\theta_j-\theta_i),
\end{split}
\label{eq:app_reduction}
\end{equation}
generalizing the three-oscillator reduction of Muolo, Nakao, and Bick~\cite{muolo2026physical} to arbitrary directed graphs (see also Refs.~\cite{leon2019phase,donmez2026reconstructing,bick2024higher}).

Comparing Eq.~\eqref{eq:app_reduction} with Table~\ref{tab:firstorder} reveals the structural duality summarized in Table~\ref{tab:correspondence}. Defining $H_i=\sum_l\kappa_{il}h(\theta_l-\theta_i)$ and $H_i'=\sum_l\kappa_{il}h'(\theta_l-\theta_i)$, the sampling-induced correction $S_i=\frac{\dt}{2}\Lop F_i$ and the emergent phase-reduction correction $E_i$ take the symmetric forms
\begin{align}
S_i&=\frac{\dt}{2}\sum_j\kappa_{ij}\,h'(\theta_j-\theta_i)\,[H_j-H_i],\\
E_i&=\frac{1}{2a}\sum_j\kappa_{ij}\,h(\theta_j-\theta_i)\,[H_j'-H_i'] ,
\end{align}
which map into one another under the exchange $h\leftrightarrow h'$ and $\dt\leftrightarrow1/a$. Applying trigonometric product-to-sum identities shows that the sum harmonics (the wedge term $\theta_j+\theta_l-2\theta_i$ and the two-step pairwise link $\theta_l-\theta_i$) carry the same algebraic sign under both mechanisms, whereas the difference harmonic (the three-body path term $2\theta_j-\theta_l-\theta_i$) carries the opposite sign. Consequently, a one-step phase fit of a Stuart--Landau network converges at leading order to the effective wedge coefficient $-\kappa_{ij}\kappa_{il}[1/2a+\dt/2]$ and the effective path coefficient $\kappa_{ij}\kappa_{jl}[1/4a-\dt/4]$, explaining why the one-step path coupling vanishes identically at $\dt=1/a$ and reverses sign for $\dt>1/a$ (Fig.~\ref{fig:genuine}d). Furthermore, the sender part of the one-step bias matches at first order the phase reduction of oscillators coupled with a time delay of $-\dt/2$~\cite{fujii2026emergence}.

In the stochastic Stuart--Landau simulations of Fig.~\ref{fig:genuine} with complex amplitude noise $\sigma^2$, the phase diffusion is $D=\sigma^2/a=0.03$. Because the radial amplitude fluctuations relax on the finite timescale $1/2a$, the marginal phase process is non-Markovian over lags shorter than $1/2a$, causing the effective emergent coefficient to shift from proportional to $1/(2a+D)$ at zero lag to $1/(2a-2D)$ at lags exceeding $1/2a$ (a relative span of $3D/2a\approx 4.5\%$, which accounts for the slight $3$ to $11\%$ offset between the finite-lag SIGMA fit and the instantaneous $s=0$ velocity regression in Fig.~\ref{fig:genuine}).

\begin{table*}[tb]
\caption{Structural duality between sampling-induced terms in a one-step estimate ($\mathcal{O}(\dt)$) and genuine emergent terms from second-order phase reduction ($\mathcal{O}(1/a)$) in the phase equation of unit $i$ for first-order couplings $\kappa_{ij}$.}
\label{tab:correspondence}
\begin{ruledtabular}
\begin{tabular}{llll}
Motif and harmonic & Sampling-induced ($\Lop F_i$) & Emergent (phase reduction) & Relative sign\\
\hline
Wedge, $\sin(\theta_j+\theta_l-2\theta_i)$ & $-\tfrac{\dt}{2}\kappa_{ij}\kappa_{il}$ & $-\tfrac{1}{2a}\kappa_{ij}\kappa_{il}$ & Same\\
Path, $\sin(2\theta_j-\theta_l-\theta_i)$ & $-\tfrac{\dt}{4}\kappa_{ij}\kappa_{jl}$ & $+\tfrac{1}{4a}\kappa_{ij}\kappa_{jl}$ & Opposite\\
Path, $\sin(\theta_l-\theta_i)$ & $+\tfrac{\dt}{4}\kappa_{ij}\kappa_{jl}$ & $+\tfrac{1}{4a}\kappa_{ij}\kappa_{jl}$ & Same\\
Link harmonic, $\sin2(\theta_j-\theta_i)$ & $-\tfrac{\dt}{4}\kappa_{ij}^{2}$ & $-\tfrac{1}{4a}\kappa_{ij}^{2}$ & Same\\
Reciprocal link, $\sin2(\theta_j-\theta_i)$ & $-\tfrac{\dt}{4}\kappa_{ij}\kappa_{ji}$ & $+\tfrac{1}{4a}\kappa_{ij}\kappa_{ji}$ & Opposite\\
\end{tabular}
\end{ruledtabular}
\end{table*}

\subsection{Post-hoc audit of one-step reconstructions}

Given a pairwise model $(\widehat{\bF},\widehat{\bD})$ reconstructed by SIGMA, evaluating the truncated composition series $\tfrac{\dt}{2}\widehat{\Lop}\widehat{\bF}+\tfrac{\dt^{2}}{6}\widehat{\Lop}^{2}\widehat{\bF}$ analytically predicts the spurious bias present in a one-step analysis of the same recording. In the Stuart--Landau benchmark of Sec.~\ref{sec:threebody}, subtracting this pairwise-predicted sampling bias from the raw one-step coefficients restores the emergent three-body weights to $1.01$, $1.00$, and $0.98$ of the continuous-time reference on wedges and $1.04$, $1.05$, and $1.06$ on paths at $\dt=0.1/a$, $0.2/a$, and $0.3/a$, respectively, confirming that existing one-step reconstructions can be audited and corrected for moderate sampling intervals up to roughly one quarter of the fastest coupling timescale.

\section{The false-discovery boundary}
\label{app:boundary}

\subsection{Analytical derivation and parameter-free prediction}

Let $b_\mu(\dt)$ denote the asymptotic population value of a one-step coefficient that is absent from the true drift ($f_{\mu i}=0$), as determined by Eq.~\eqref{eq:limit}, and let $s_\mu^{2}/T$ denote its asymptotic estimation variance. For constant diffusion $D_i$ and long recordings, the one-step residual variance is dominated by the diffusive increment $D_i\dt$, yielding $s_\mu^{2}=D_i\,(\langle\bTheta\bTheta^\T\rangle^{-1})_{\mu\mu}$. Consequently, the standardized test statistic $t_\mu=\widehat c_{\mu i}/(s_\mu/\sqrt{T})$ is asymptotically normal with unit variance and noncentrality mean $b_\mu(\dt)\sqrt{T}/s_\mu$, crossing a two-sided significance threshold $z_*$ with probability $1/2$ precisely at the critical observation period $T^*_\mu$ of Eq.~\eqref{eq:Tstar}. At the full network level, the probability that at least one of the 180 null three-body candidates passes the Benjamini--Hochberg procedure at false-discovery level $0.05$ follows directly from the joint Gaussian distribution of the standardized statistics, evaluated numerically from $b_\mu(\dt)$ (computed to all orders in $\dt$ via the Krylov semigroup projection of Appendix~\ref{app:closed}) and the stationary Gram matrix $\langle\bTheta\bTheta^\T\rangle$ without any fitted parameters.

Table~\ref{tab:tstar} compares the predicted critical observation period $T^*$ (at which $50\%$ of the 20 pairwise networks are misclassified as higher-order) against the empirical observations across all seven sampling intervals. Across the entire $(\dt/\tau, T)$ grid of Fig.~\ref{fig:record}a, the root-mean-square error between the predicted and observed fraction of misclassified networks is $0.06$ to $0.07$, with the analytical prediction lying inside the $95\%$ empirical bootstrap interval at six of the seven sampling resolutions.

\begin{table}[b]
\caption{Critical observation period $T^*$ (in units of the fastest coupling timescale $\tau$) at which half of the strictly pairwise networks of Sec.~\ref{sec:networks} are misclassified as higher-order by one-step inference, comparing the parameter-free theoretical prediction against empirical observations and their $95\%$ bootstrap confidence intervals.}
\label{tab:tstar}
\begin{ruledtabular}
\begin{tabular}{llll}
$\dt/\tau$ & Predicted $T^*/\tau$ & Observed $T^*/\tau$ & $95\%$ bootstrap CI\\
\hline
$0.056$ & $4.9\times10^{5}$ & $4.6\times10^{5}$ & $3.8\times10^{5}$--$6.6\times10^{5}$\\
$0.11$ & $1.3\times10^{5}$ & $1.0\times10^{5}$ & $6.2\times10^{4}$--$1.9\times10^{5}$\\
$0.22$ & $3.6\times10^{4}$ & $3.0\times10^{4}$ & $2.1\times10^{4}$--$4.5\times10^{4}$\\
$0.45$ & $1.1\times10^{4}$ & $7.6\times10^{3}$ & $5.9\times10^{3}$--$2.0\times10^{4}$\\
$0.90$ & $4.9\times10^{3}$ & $5.9\times10^{3}$ & $3.9\times10^{3}$--$9.7\times10^{3}$\\
$1.8$ & $3.0\times10^{3}$ & $3.4\times10^{3}$ & $2.5\times10^{3}$--$6.1\times10^{3}$\\
$3.6$ & $2.4\times10^{3}$ & $4.5\times10^{3}$ & $2.7\times10^{3}$--$7.6\times10^{3}$\\
\end{tabular}
\end{ruledtabular}
\end{table}

\subsection{Scaling exponent, admissible observation window, and higher-order schemes}

Fitting a logistic transition boundary across $\dt/\tau\le0.45$ yields the empirical scaling $T^*\propto\dt^{-1.86}$ ($95\%$ bootstrap interval $[1.72,2.02]$), approaching the asymptotic $\dt^{-2}$ law from below due to the sublinear attenuation of $b_\mu(\dt)$ at larger $\dt$ (Fig.~\ref{fig:structure}c). At the same time, the observation period required for the one-step estimator to detect all true pairwise links in half of the networks remains nearly constant at $450\,\tau$ to $517\,\tau$ across $0.056\le\dt/\tau\le0.45$, because statistical information about the continuous-time couplings accumulates with physical duration $T$ rather than raw sample count $M=T/\dt$. Expressed in terms of sample count $M$, a one-step estimator can recover the true pairwise graph without manufacturing spurious three-body interactions only within the finite window $\dt^{-1}\lesssim M\lesssim\dt^{-3}$.

This scaling connects directly to classical asymptotic theory for discretely sampled diffusions, where the Euler contrast drift estimator converges at rate $T^{1/2}$ around the true parameter only under the condition $M\dt^{3}=T\dt^2\to0$~\cite{florenszmirou1989approximate,yoshida1992estimation}, while higher-order contrast expansions with local remainder $\mathcal{O}(\dt^q)$ require $T\dt^{2q}\to0$~\cite{kessler1997estimation}. The comparison of lag-extrapolated, higher-order finite-difference, trapezoidal, and Simpson designs on the same network ensemble in Sec.~\ref{sec:family} confirms that increasing the numerical order $q$ shifts the false-discovery boundary, asymptotically $T^*\propto\dt^{-2q}$, to substantially coarser intervals and longer records.

\section{Derivation of the identity and the moment equations}
\label{app:identity}

\subsection{The finite-lag identity}

Let $\bX_t$ satisfy the It\^o stochastic differential equation of Eq.~\eqref{eq:sde} with infinitesimal generator $\Lop$ defined in Eq.~\eqref{eq:gen}. Here, angle brackets $\langle\cdot\rangle$ and $\E[\cdot]$ denote expectations over realizations of the stochastic process and do not require the distribution to be stationary. For any twice continuously differentiable observable $\psi$ satisfying standard integrability conditions, It\^o's formula establishes that the process
\begin{equation}
M_t^{\psi}=\psi(\bX_t)-\psi(\bX_0)-\int_0^t(\Lop\psi)(\bX_s)\,\dd s
\label{eq:app_martingale}
\end{equation}
is a martingale with respect to the natural filtration $\mathcal{F}_t$ of the process, whose expectation yields Dynkin's formula~\cite{dynkin1965markov,oksendal2003stochastic}. Choosing any two lags $0\le\tau_1<\tau_2$ and multiplying the martingale increment between $t+\tau_1$ and $t+\tau_2$ by an $\mathcal{F}_t$-measurable projection function $\varphi(\bX_t)$ yields zero conditional expectation given $\mathcal{F}_t$, and therefore zero unconditional expectation,
\begin{equation}
\E\bigl[\varphi(\bX_t)\bigl(M_{t+\tau_2}^{\psi}-M_{t+\tau_1}^{\psi}\bigr)\bigr]=0 .
\label{eq:app_orth}
\end{equation}
Substituting Eq.~\eqref{eq:app_martingale} into Eq.~\eqref{eq:app_orth} and exchanging expectation and time integration by Fubini's theorem yields the exact finite-lag generator identity of Eq.~\eqref{eq:identity}. Equivalently, in terms of the Markov transition semigroup $(P_s\psi)(\bx)=\E[\psi(\bX_{t+s})\mid\bX_t=\bx]$ satisfying $\partial_sP_s\psi=P_s\Lop\psi$, the two-time correlation $C_{\varphi\psi}(t;s)=\langle\varphi(\bX_t)\psi(\bX_{t+s})\rangle$ obeys $\partial_sC_{\varphi\psi}(t;s)=\langle\varphi(\bX_t)(\Lop\psi)(\bX_{t+s})\rangle$, whose integral from $\tau_1$ to $\tau_2$ recovers Eq.~\eqref{eq:identity}.

This identity holds exactly at every initial time $t$ and for every admissible lag pair without assuming stationarity or ergodicity. For stationary, ergodic processes, the expectations depend only on lag separation and can be estimated consistently via empirical time averages; for nonstationary ensembles, the same relation can be evaluated across independent realizations at fixed $t$ or averaged over a common distribution of time origins.

Setting $\tau_1=0$ and $\tau_2=\dt$ and expanding $P_s=e^{s\Lop}$ in powers of $s$ gives, for sufficiently smooth observables,
\begin{equation}
\begin{split}
&\frac{1}{\dt}\bigl\langle\varphi(\bX_t)\bigl[\psi(\bX_{t+\dt})-\psi(\bX_t)\bigr]\bigr\rangle
=\bigl\langle\varphi\,\Lop\psi\bigr\rangle\\
&\qquad+\frac{\dt}{2}\bigl\langle\varphi\,\Lop^{2}\psi\bigr\rangle
+\frac{\dt^{2}}{6}\bigl\langle\varphi\,\Lop^{3}\psi\bigr\rangle+\mathcal{O}(\dt^{3}) ,
\end{split}
\label{eq:app_expansion}
\end{equation}
where all quantities on the right-hand side are evaluated at $\bX_t$. Approximating the lag integral by its left endpoint retains only the leading term $\langle\varphi\,\Lop\psi\rangle$. Setting $\psi(\bx)=x_i$ and letting $\varphi$ run over $\bTheta(\bx)$ recovers Eq.~\eqref{eq:limit}.

\subsection{Drift reconstruction}

Expanding each drift component in the trial basis $\bTheta(\bx)$ as in Eq.~\eqref{eq:dict} and choosing a projection basis $\bvarphi=(\varphi_1,\dots,\varphi_{m'})^\T$ (spanning the same polynomial or trigonometric space as $\bTheta$) converts Eq.~\eqref{eq:identity} with $\psi(\bx)=x_i$ into Eq.~\eqref{eq:driftsys}. Across all state components $i$, the moment equations share the same lag-integrated design matrix
\begin{equation}
A_{\nu\mu}(\tau_k,\tau_{k'})=\int_{\tau_k}^{\tau_{k'}}\bigl\langle\varphi_\nu(\bX_t)\,\Theta_\mu(\bX_{t+s})\bigr\rangle\,\dd s
\end{equation}
and differ only in the target increment vector on the left-hand side. Whenever the stacked population design matrix has full column rank, the solution is unique; if the true drift lies outside the span of the candidate basis, the estimator minimizes the whitened moment-equation residual within the subspace.

Given an empirical recording of $P$ trajectories with $M_p>K$ samples each, let $N_k=\sum_p(M_p-k)$. We accumulate the empirical lagged cross-correlations and target differences in a single pass over the data as
\begin{align}
\widehat C_{\nu\mu}(k)&=\frac{1}{N_k}\sum_{p}\sum_{n=0}^{M_p-k-1}\widetilde\varphi_\nu(\bY^{(p)}_n)\,\widetilde\Theta_\mu(\bY^{(p)}_{n+k}),\label{eq:app_C}\\
\widehat B_{\nu i}(k,k')&=\frac{1}{N_K}\sum_{p}\sum_{n=0}^{M_p-K-1}\widetilde\varphi_\nu(\bY^{(p)}_n)\,\Delta^{(p)}_{i,n}(k,k'),\label{eq:app_B}
\end{align}
where $\Delta^{(p)}_{i,n}(k,k')=Y^{(p)}_{i,n+k'}-Y^{(p)}_{i,n+k}$ and tildes denote the analytically noise-corrected observables defined in Appendix~\ref{app:noise}. Evaluating the target differences over the common set of time origins $n\le M_p-K-1$ ensures that every increment between future lags $k$ and $k'$ is accumulated sample by sample without involving the observation or measurement noise at the projection origin $n$. The design block for each lag pair $(k,k')$ is obtained by numerical quadrature of $\widehat C_{\nu\mu}(k)$ between $\tau_k$ and $\tau_{k'}$, and stacking the Simpson panels with $k'=k+2$ for all $k=k_1,\dots,K-2$ at a fixed minimum time lag $k_1$ yields one linear least-squares system per state component.

\subsection{Diffusion reconstruction}

Setting $\psi(\bx)=x_ix_j$ in Eq.~\eqref{eq:identity} and using $\Lop(x_ix_j)=x_iF_j+x_jF_i+D_{ij}$ yields Eq.~\eqref{eq:diffsys}. Here, the target difference on the left-hand side uses the noise-corrected observable for $x_ix_j$ at each future lag, while the drift-coupling composite $x_i\widehat F_j+x_j\widehat F_i$ in the integrand is noise-corrected as a single combined observable prior to forming its lagged correlation with $\widetilde\varphi_\nu(\bY_n)$, because both factors share the same realization of measurement noise at time step $n+s/\dt$. Matrix symmetry $D_{ji}=D_{ij}$ is enforced by construction. However, the elementwise least-squares solution of Eq.~\eqref{eq:diffsys} is not guaranteed to be a valid diffusion matrix, and with a state-dependent basis it can become indefinite where the data are sparse. Because every entry $D_{ij}$ shares the same design matrix, with normal matrix $\mathbf{Q}$, the fit under the constraint that $\bD(\bx_n)$ is positive semidefinite at a set of observed states $\bx_n$ minimizes $\sum_{ij}(\mathbf{d}_{ij}-\mathbf{d}^{0}_{ij})^{\T}\mathbf{Q}(\mathbf{d}_{ij}-\mathbf{d}^{0}_{ij})$ over admissible coefficients, where $\mathbf{d}^{0}_{ij}$ is the unconstrained solution. We solve this convex problem via the alternating direction method of multipliers, alternating a linear solve with eigenvalue clipping of $\bD(\bx_n)$ onto the positive-semidefinite cone across up to 2000 evenly spaced observed states. For a constant diffusion matrix this reduces to a single projection, and whenever the unconstrained fit is admissible it is returned unchanged. Each jackknife replicate of the diffusion solve uses the drift reconstructed from that same replicate, preserving statistical covariance between the two stages.

For coupled phase oscillators on the torus with state-independent diffusion, we estimate the diffusion matrix directly from the drift-corrected increment covariance,
\begin{equation}
\begin{split}
\widehat{\bD}&=\frac{1}{N_1\dt}\sum_{p,n}\mathbf{r}^{(p)}_n\bigl(\mathbf{r}^{(p)}_n\bigr)^{\T}-\frac{2}{\dt}\widehat{\bR},\\
\mathbf{r}_n&=\Delta\bY_n-\widetilde{\bF}(\bY_n)\,\dt ,
\end{split}
\label{eq:app_qv}
\end{equation}
where $\Delta\bY_n=\bY_{n+1}-\bY_n$ and $\widetilde{\bF}$ denotes the SIGMA drift evaluated on the noise-corrected trigonometric basis (used in Fig.~\ref{fig:sks}).

\subsection{Quadrature, whitening, and sparse selection}

We evaluate the lag integrals in Eqs.~\eqref{eq:driftsys} and \eqref{eq:diffsys} using three-point Simpson panels over $(k,k+1,k+2)$ for $k=k_1,\dots,K-2$, so that all $K-k_1-1$ rows share a single fourth-order quadrature rule~\cite{virtanen2020scipy,harris2020array}. For a correlation mode varying as $e^{\gamma s}$, a trapezoidal interval has leading relative remainder $(\gamma\dt)^{2}/12$, whereas the Simpson panel has $(\gamma\dt)^{4}/180$. When specifying the lag window by a physical time horizon, the number of quadrature intervals is chosen as the even integer nearest to the horizon divided by $\dt$ (minimum four intervals), whereas for the network ensembles of Secs.~\ref{sec:networks} and \ref{sec:threebody} we use a single panel ($k_1=0, K=2$ without noise; $k_1=1, K=3$ with noise).

To make the least-squares objective invariant under invertible linear transformations of the projection basis, we whiten each lag block and its right-hand side by the inverse square root of the empirical Gram matrix of the corrected projection functions (eigenvalues floored at $10^{-10}$ of the maximum). Columns of the whitened design matrix are normalized to unit root-mean-square norm, solved via ordinary least squares without ridge shrinkage, and rescaled back to the original basis coordinates. For high-dimensional sparse libraries (such as the 40-site Lorenz-96 lattice), we apply sequential thresholded least squares~\cite{brunton2016discovering,boninsegna2018sparse} directly to the whitened system, iteratively pruning coefficients below a fixed threshold and refitting on the active support until convergence.

\subsection{Benchmark one-step estimator and error metrics}

The reference one-step estimator solves Eq.~\eqref{eq:onestep} for the drift and the corresponding one-step second-moment regression
\begin{equation}
\bigl\langle\bm{\eta}_n\bm{\eta}_n^\T\bigr\rangle\,\mathbf{d}_{ij}=\frac{1}{\dt}\bigl\langle\bm{\eta}_n\,\Delta Y_{i,n}\,\Delta Y_{j,n}\bigr\rangle
\end{equation}
for the diffusion, using identical column normalization without noise deconvolution, drift subtraction, or multi-lag extrapolation~\cite{friedrich2011approaching,rahimitabar2019analysis,tabar2024revealing}. Under independent measurement noise of variance $R_i$, the diagonal second increment moment acquires an additive bias of $2R_i/\dt$. For phase oscillators, the one-step diffusion estimate is $\langle\Delta\bY_n\Delta\bY_n^\T\rangle/\dt$. In Fig.~\ref{fig:genuine}f, we also evaluate an analytically noise-corrected one-step variant in which the leading Stein bias of Eq.~\eqref{eq:noiseterm} is subtracted using the true noise variance.

Reconstruction accuracy for the drift field is quantified on a common ensemble of reference states $\{\bx^{(q)}\}$ sampled along clean latent trajectories via the relative $L_2$ norm
\begin{equation}
\mathcal{E}_F=\Biggl[\frac{\sum_q\|\widehat{\bF}(\bx^{(q)})-\bF(\bx^{(q)})\|^{2}}{\sum_q\|\bF(\bx^{(q)})\|^{2}}\Biggr]^{1/2},
\end{equation}
with an analogous definition for the independent entries of the diffusion matrix.

\section{Measurement-noise correction and noise-variance estimation}
\label{app:noise}

\subsection{Analytically corrected observables}

For additive Gaussian measurement noise $\bxi\sim\mathcal{N}(\mathbf{0},\bR)$ and any polynomial or finite trigonometric observable $f(\bx)$, taking the expectation over the observational noise acts as the heat semigroup $\E[f(\bx+\bxi)]=[\exp(\tfrac12\bR:\nabla\nabla)f](\bx)$. Applying the inverse differential operator
\begin{equation}
(\Dcorr f)(\by)=\exp\bigl(-\tfrac12\bR:\nabla\nabla\bigr)f(\by)
\end{equation}
yields a corrected observable that is conditionally unbiased for the latent function, $\E[(\Dcorr f)(\bX+\bxi)\mid\bX]=f(\bX)$, corresponding to the classical corrected-score construction for errors-in-variables regression~\cite{stefanski1989unbiased,nakamura1990corrected,cheng1998polynomial,cheng2000small}. For a diagonal noise covariance $\bR$, multivariate monomials factorize across coordinates and are corrected factor by factor using scaled probabilists' Hermite polynomials,
\begin{equation}
\begin{split}
h_k(y;R_i)&=R_i^{k/2}\,\mathrm{He}_k\bigl(y/\sqrt{R_i}\bigr),\\
\E[h_k(X_i+\xi_i;R_i)\mid X_i]&=X_i^{k},
\end{split}
\end{equation}
giving $h_2(y;R_i)=y^{2}-R_i$, $h_3(y;R_i)=y^{3}-3R_iy$, and $h_4(y;R_i)=y^{4}-6R_iy^{2}+3R_i^{2}$. Similarly, for a Fourier mode on the $N$-torus,
\begin{equation}
\E\bigl[e^{\mathrm{i}\mathbf{u}^\T(\bm{\theta}+\bxi)}\mid\bm{\theta}\bigr]=e^{-\mathbf{u}^\T\bR\mathbf{u}/2}\,e^{\mathrm{i}\mathbf{u}^\T\bm{\theta}} ,
\end{equation}
so that sine and cosine basis functions are deconvolved analytically by multiplying by $e^{+\mathbf{u}^\T\bR\mathbf{u}/2}$. Because higher harmonic wavevectors $\mathbf{u}$ carry larger exponential amplification factors, extreme phase noise approaching $1$~rad eventually amplifies finite-sample variance in high-order trigonometric terms (Fig.~\ref{fig:sks}e).

Because observational noise realizations at distinct sampling steps are mutually independent, products of corrected observables evaluated at strictly different times ($s>0$) factorize in conditional expectation to yield Eq.~\eqref{eq:corrected}. Conversely, products evaluated at the same time step share the same noise realization and do not factorize, which is why SIGMA enforces $k_1\ge1$ and applies $\Dcorr$ jointly to composite products evaluated at the same future step in Eq.~\eqref{eq:diffsys}. Thus, under independent Gaussian measurement noise of variance $\bR$, corrected bases, and $k_1\ge1$, the population moment equations of SIGMA match those of the noise-free latent process exactly.

The Gaussian form of the noise is required for the amplitudes of the coefficients but not for the detection of terms. Let the noise be independent of the process with a state-independent distribution, and let noise samples at least $k_1$ steps apart be independent. For $k_1\ge1$, every moment in Eqs.~\eqref{eq:driftsys} and \eqref{eq:diffsys} is a product of functions evaluated at different times, so averaging over the noise replaces each basis function $f$ by its single-time expectation $\bar f(\bx)=\E[f(\bx+\bxi)]$ while leaving linear coordinate increments unaffected. For a Fourier mode, $\bar f=\phi(\mathbf{u})\,e^{\mathrm{i}\mathbf{u}^\T\bm{\theta}}$, where $\phi$ is the characteristic function of the noise (real for any symmetric distribution). The uncorrected trigonometric moment equations are therefore those of the latent process with each design column multiplied by $\phi(\mathbf{u})$, while common factors of the projection functions cancel under Gram whitening; hence the uncorrected coefficients converge to $f_{\mu i}/\phi(\mathbf{u}_\mu)$. Consequently, a coefficient that vanishes in the latent drift vanishes in the uncorrected fit, rescaling by any assumed variance scales a coefficient and its standard error identically, and the $t$-statistic of every harmonic is independent of both the assumed variance and the shape of any symmetric noise distribution. For a skewed distribution, complex $\phi$ mixes only the sine and cosine of the same harmonic, leaving the set of active harmonics unchanged. For a complete polynomial basis, $\bar f$ equals $f$ plus monomials of degree lower by at least two, so the map between uncorrected and corrected coefficients is triangular with unit diagonal and leaves the coefficients of the two highest total degrees invariant. A purely linear basis requires no noise model at all.

\subsection{Measurement-noise bias in one-step regression}

In Eq.~\eqref{eq:onestep}, the right-hand side contains the same-time correlation $-\langle\bTheta(\bY_n)\,\xi_{i,n}\rangle/\dt$. For Gaussian measurement noise, Stein's lemma~\cite{stein1981estimation} gives $\E[\bTheta(\bX+\bxi)\,\xi_i\mid\bX]=R_i\,\E[\partial_i\bTheta(\bX+\bxi)\mid\bX]$, shifting the right-hand side by $-(R_i/\dt)\langle\partial_i\bTheta(\bY)\rangle$ and producing the asymptotic coefficient bias of Eq.~\eqref{eq:noiseterm}, whereas the moment with the latent increment gives $\mathbf{c}_i^{(1)}(\bR)$. This shift scales as $1/\dt$ and is independent of $T$. For a linear drift basis $\bTheta(\by)=\by$, the noise bias adds $-\bR\,\langle\bY\bY^\T\rangle^{-1}/\dt$ directly to the inferred drift matrix, artificially inflating all relaxation rates in proportion to the noise variance.

\subsection{Estimating measurement-noise variance from the zero-lag identity}

To estimate the unknown measurement-noise covariance $\bR$ directly from the time series, we evaluate Eq.~\eqref{eq:identity} at zero minimum lag ($\tau_1=0$, $\tau_2=\tau>0$) using centered linear coordinates $\varphi(\bx)=x_i-c_i$ and $\psi(\bx)=x_j$. Because the noise at $t+\tau$ is independent of the state and noise at $t$, all cross-terms vanish except the same-time product $-\langle\xi_{i,t}\xi_{j,t}\rangle=-R_{ij}$, yielding
\begin{equation}
\begin{split}
R_{ij}={}&\int_0^{\tau}\bigl\langle(X_{i,t}-c_i)\,F_j(\bX_{t+s})\bigr\rangle\,\dd s\\
&-\bigl\langle(Y_{i,t}-c_i)\,(Y_{j,t+\tau}-Y_{j,t})\bigr\rangle .
\end{split}
\label{eq:app_R}
\end{equation}
We evaluate the integrand at $s>0$ using $(Y_{i,t}-c_i)(\Dcorr F_j)(\bY_{t+s})$ and at $s=0$ by correcting the composite product $(x_i-c_i)F_j(\bx)$ jointly, integrating over $[0,\tau]$ with Simpson's rule on a common set of time origins to obtain $R_i=R_{ii}$. For phase variables on the torus, trigonometric projection functions and Stein's lemma give $\E[\xi_i\sin(\mathbf{v}^\T(\bm{\theta}+\bxi))\mid\bm{\theta}]=v_iR_i\,e^{-\mathbf{v}^\T\bR\mathbf{v}/2}\cos(\mathbf{v}^\T\bm{\theta})$, yielding a linear least-squares equation for $R_i$ with the $s=0$ integrand extrapolated quadratically from the first three positive lags.

We evaluate Eq.~\eqref{eq:app_R} across $\tau=k\dt$ for $k\in\{1,2,3,4,6\}$, taking the median across these five lags (floored at zero) as $\widehat R_i$. To monitor estimation stability, we compute the interquartile range of the five lag-wise estimates divided by the magnitude of their median, flagging ratios above $0.5$. Starting from $\widehat{\bR}=\mathbf{0}$, we alternate the drift solve and Eq.~\eqref{eq:app_R} for up to three iterations (or until successive updates agree within $2\%$) before performing the final drift and diffusion solves. When measurement noise is negligible relative to dynamical increments over $\tau$ (as in the 40-site Lorenz-96 system), the floored median naturally defaults to zero.

\section{Uncertainty quantification and hypothesis testing}
\label{app:uq}

For an ensemble of $P$ trajectories (or $P$ contiguous time blocks longer than the correlation time), let $\widehat{\bm{\beta}}^{(-p)}$ denote the drift and diffusion coefficients obtained when block $p$ is omitted, with $\widehat{\bR}$ held at its full-record estimate. The delete-one-block jackknife covariance matrix is~\cite{efron1982jackknife}
\begin{equation}
\widehat{\bm{\Sigma}}_{\mathrm{JK}}=\frac{P-1}{P}\sum_{p=1}^{P}\bigl(\widehat{\bm{\beta}}^{(-p)}-\overline{\bm{\beta}}\bigr)\bigl(\widehat{\bm{\beta}}^{(-p)}-\overline{\bm{\beta}}\bigr)^{\T},
\end{equation}
where $\overline{\bm{\beta}}$ is the mean across the $P$ replicates. Because the empirical lagged moments in Eqs.~\eqref{eq:app_C} and \eqref{eq:app_B} are accumulated block by block during the initial pass over the data, evaluating all $P$ replicates requires no second pass. We use $P=50$ trajectories for the benchmark systems, $P=40$ trial groups for the oscillator network ensembles, and the $P=109$ subjects per state for the EEG recordings.

Statistical significance of each candidate interaction coefficient is assessed via the jackknife $t$-statistic $t=\widehat\beta/\mathrm{se}(\widehat\beta)$ against a Student $t$-distribution with $P-1$ degrees of freedom, controlling the false-discovery rate at $\alpha=0.05$ via the Benjamini--Hochberg procedure~\cite{benjamini1995controlling} across all candidate three-body terms in the network. Across the pairwise network scaling ensembles of Appendix~\ref{app:networks}, this procedure is well calibrated both at conventional thresholds (empirical false-positive rates between $0.97$ and $1.01$ of the nominal $\alpha=0.05$ level) and in the far tail ($p<10^{-4}$ occurring at $0.3$ to $1.6$ times the nominal rate, with only 1 false three-body discovery across 46 null network conditions totaling $277{,}590$ tested coefficients).

\section{Simulation protocol}
\label{app:protocol}

All synthetic trajectories were generated with the stochastic Runge--Kutta scheme SPaRK~\cite{foster2023convergence} in Diffrax~\cite{kidger2021neural}, using fixed integration steps and deterministic cryptographic seed trees for Brownian increments and space-time L\'evy areas. Because SPaRK integrates in the Stratonovich sense whereas our benchmark models are defined in the It\^o sense, additive-noise systems require no drift modification, while the state-dependent diffusion of the van der Pol oscillator (see Appendix~\ref{app:systems}) is integrated with the exact Stratonovich-corrected drift $F_v-\tfrac12\,g_v\,\partial_v g_v$.

For the low-dimensional polynomial benchmarks and the Kuramoto--Sakaguchi transition study (see Appendices~\ref{app:networks}--\ref{app:checks}), we generated 50 independent latent trajectories at integration steps $\delta t_{\mathrm{int}}$ of $0.002$ (FitzHugh--Nagumo), $0.001$ (Lorenz), $0.005$ (double well), $0.001$ (van der Pol), $0.002$ (Lorenz-96), and $0.005$ (Kuramoto--Sakaguchi) after initial transients of $40$, $10$, $10$, $20$, $20$, and $20$ time units, storing total durations of $1500$, $1000$, $1500$, $750$, $500$, and $5000$ time units, respectively. Coarse sampling intervals $\dt$ are exact integer strides of these stored trajectories, and shorter observation periods $T$ are contiguous slices thereof, ensuring that parameter sweeps across $\dt$, $T$, and $\bR$ operate on identical latent realizations. Independent Gaussian measurement noise is added after subsampling, and $\bR$ is estimated blindly from the noisy record. When simulating reconstructed models, we integrate the fitted equations with SPaRK at 16 to 40 substeps per $\dt$ from the reference initial states without trajectory clipping.

For the five-oscillator network ensembles of Secs.~\ref{sec:networks} and \ref{sec:threebody}, latent trajectories were integrated at $\delta t_{\mathrm{int}}=0.005$ and stored every $0.025$ time units in trials of duration $100$ time units initialized from uniform random phases (up to $6400$ trials per network). The six-oscillator Stuart--Landau network of Sec.~\ref{sec:threebody} was integrated at $\delta t_{\mathrm{int}}=0.01$ and stored every $0.1$ time units across 40 blocks of 320 trials of duration $500$ time units after a 20-unit transient. Throughout the manuscript, SIGMA and the benchmark one-step estimator receive identical observed time series, candidate bases, and evaluation metrics. Table~\ref{tab:systems} summarizes all model systems used in this work.

\begin{table*}[tb]
\caption{Model systems used in this work, the property examined with each, and the figures in which they appear. All records are simulated as described in this appendix.}
\label{tab:systems}
\begin{ruledtabular}
\begin{tabular}{llll}
System & Definition & Property examined & Figures\\
\hline
Pairwise phase-oscillator networks ($N=5$, 20 networks) & Eq.~\eqref{eq:kuramoto} & Spurious three-body terms, onset & \ref{fig:example}--\ref{fig:record}, \ref{fig:estimator}e, \ref{fig:sfamily}\\
Sparse pairwise networks ($N=10$ to $200$) & Appendix~\ref{app:networks} & Scaling with network size & \ref{fig:structure}, \ref{fig:snetworks}\\
Stuart--Landau network observed through its phases & Eq.~\eqref{eq:sl} & Emergent three-body terms & \ref{fig:genuine}\\
Networks with planted three-body terms & Sec.~\ref{sec:threebody} & Detection under measurement noise & \ref{fig:genuine}, \ref{fig:snoise}\\
Oscillators with pairwise and three-body coupling & Eq.~\eqref{eq:ks} & Synchronization transition & \ref{fig:estimator}g, \ref{fig:sks}\\
Stochastic Lorenz system & Eq.~\eqref{eq:lorenz} & Chaos, fixed-point stability & \ref{fig:dynamics}, \ref{fig:estimator}, \ref{fig:slorenz}\\
Lorenz-96 lattice (40 sites) & Eq.~\eqref{eq:l96} & Spatiotemporal chaos, sparse selection & \ref{fig:structure}, \ref{fig:dynamics}i, \ref{fig:sl96}\\
FitzHugh--Nagumo model & Eq.~\eqref{eq:fhn} & Excitability, operating range & \ref{fig:dynamics}h, \ref{fig:estimator}, \ref{fig:sfhn}, \ref{fig:sfhnrange}\\
Bistable double-well system & Appendix~\ref{app:systems} & Barrier crossing, eigenvalue map & \ref{fig:dynamics}h, \ref{fig:estimator}f, \ref{fig:sdw}\\
Van der Pol oscillator with state-dependent noise & Appendix~\ref{app:systems} & Limit cycle, eigenvalue map & \ref{fig:dynamics}h, \ref{fig:estimator}f, \ref{fig:svdp}\\
\end{tabular}
\end{ruledtabular}
\end{table*}

\section{Interaction order, network size, and noise model in pairwise networks}
\label{app:networks}

\subsection{Reported interaction order as a function of the observation period}

For the analysis of Fig.~\ref{fig:record}e, we extended the basis of each oscillator in the 20 networks by four-body candidates and fitted the networks at $\dt/\tau=0.22$, $0.45$, $0.9$, and $1.8$ for observation periods from $T/\tau=2.2\times10^{3}$ to $1.4\times10^{5}$. At the longest record, the mean number of spurious three-body terms reported by one-step regression is $8.8$, $18$, and $26$ per network at $\dt/\tau=0.45$, $0.9$, and $1.8$, whereas that of four-body terms is $0.65$, $5.2$, and $9.8$. Thus, the terms of the next order follow those of the preceding order at longer records and coarser sampling, as expected from $T^*_\mu\propto\dt^{-2\max(q,k-2)}$ (Fig.~\ref{fig:snetworks}a). At $\dt/\tau=0.9$, a spurious three-body term is reported in all 20 networks from $T/\tau=7.2\times10^{4}$ and a spurious four-body term in $65\%$ of them at $1.4\times10^{5}$. At $\dt/\tau=1.8$, the corresponding fractions are $100\%$ and $90\%$, in agreement with the fractions predicted from the terms of second order in $\dt$ (Fig.~\ref{fig:snetworks}b). In contrast, SIGMA reports at most $0.3$ terms of either order per network for $\dt/\tau\le0.9$, and only produces spurious terms at $\dt/\tau=1.8$, which lies outside its resolved range ($5.3$ three-body and $23$ four-body terms per network at $T/\tau=2.2\times10^{3}$). At this interval and at $\dt/\tau=3.6$, a single panel no longer resolves the couplings of the networks of Sec.~\ref{sec:networks}, with errors of $0.08$ and $0.26$ compared with $0.18$ and $0.27$ for one-step regression.

\subsection{Networks of up to 200 oscillators}

Because a complete three-body basis scales cubically as $N^{3}$, reconstructing large sparse networks requires a two-stage neighborhood screening procedure applied identically to both estimators. First, we fit a purely pairwise basis and apply Benjamini--Hochberg control at level $0.05$ across all $2N(N-1)$ directed links to identify the incoming neighborhood of each node. Second, candidate three-body interactions for each node $i$ are formed across all pairs within its inferred neighborhood and tested via the block jackknife of Appendix~\ref{app:uq}; to also detect three-body couplings whose sources lack direct pairwise links to $i$, this stage optionally scans the whitened moment scores of all excluded triplets and refits the leading candidates alongside the neighborhood set. We tested this procedure on sparse directed networks of $N=10$, $20$, $50$, $100$, and $200$ phase oscillators with three incoming links per unit and unknown topology (320 trials of 100 time units, sampled at median $\dt/\tau\approx0.08$, $0.33$, and $0.66$).

\begin{figure*}[tp]
\centering
\includegraphics[width=\textwidth]{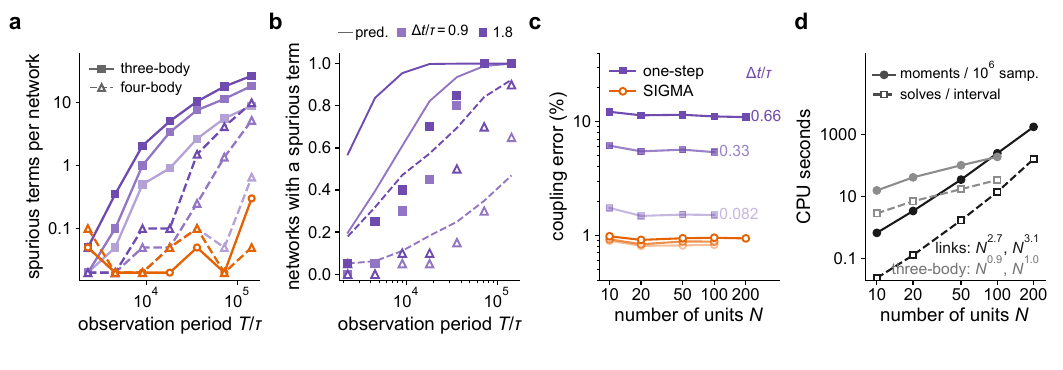}
\caption{\textbf{Reported interaction order as a function of the observation period, and accuracy and computational cost as functions of the network size.}
\textbf{(a)} Mean number of spurious three-body (squares, solid lines) and four-body (triangles, dashed lines) terms per network as a function of the observation period for one-step regression at $\dt/\tau=0.45$, $0.9$, and $1.8$ (light to dark) and for SIGMA at $\dt/\tau=0.9$, obtained on the 20 pairwise networks of Fig.~\ref{fig:example} fitted in a basis with four-body candidates.
\textbf{(b)} Fraction of networks in which one-step regression reports at least one spurious three-body (squares) or four-body (triangles) term at $\dt/\tau=0.9$ and $1.8$, compared with the fractions predicted from the terms of second order in the sampling interval (lines).
\textbf{(c)} Relative root-mean-square error of the true pairwise couplings as a function of the number of units for one-step regression and SIGMA at $\dt/\tau\approx0.08$, $0.33$, and $0.66$.
\textbf{(d)} CPU time for the accumulation of the moments (per $10^{6}$ samples) and for the solves (per sampling interval) as a function of the number of units for the pairwise stage (black) and the three-body stage (gray), with the fitted exponents.}
\label{fig:snetworks}
\end{figure*}

On strictly pairwise networks at $\dt/\tau\approx0.66$, one-step regression reports $80$, $257$, $677$, $1476$, and $2962$ spurious three-body terms across the five network sizes, matching the parameter-free predictions of $83$, $255$, $648$, $1379$, and $2760$, whereas SIGMA reports at most one (Fig.~\ref{fig:structure}e). The relative root-mean-square error of the true pairwise couplings is independent of $N$. It is $0.8$ to $1.0\%$ for SIGMA at all three intervals, compared with $1.5$ to $1.7\%$, $5.4$ to $6.1\%$, and $11$ to $12\%$ for one-step regression at the three intervals in increasing order (Fig.~\ref{fig:snetworks}c). When 40 genuine three-body interactions are planted on unlinked triplets at $N=100$, the score scan of SIGMA recovers all 40 with one false positive, whereas one-step regression reports hundreds of spurious terms. Computationally, the pairwise stage scales as $N^{2.7}$ for moment accumulation and $N^{3.1}$ for solves, while the three-body stage scales nearly linearly ($N^{0.9}$ and $N^{1.0}$; Fig.~\ref{fig:snetworks}d), with peak memory below $1.5$~GB up to $N=200$ independent of $T$.

\subsection{Oscillators with pairwise and three-body coupling and their synchronization transition}
\label{app:ks}

\begin{figure*}[tp]
\centering
\includegraphics[width=\textwidth]{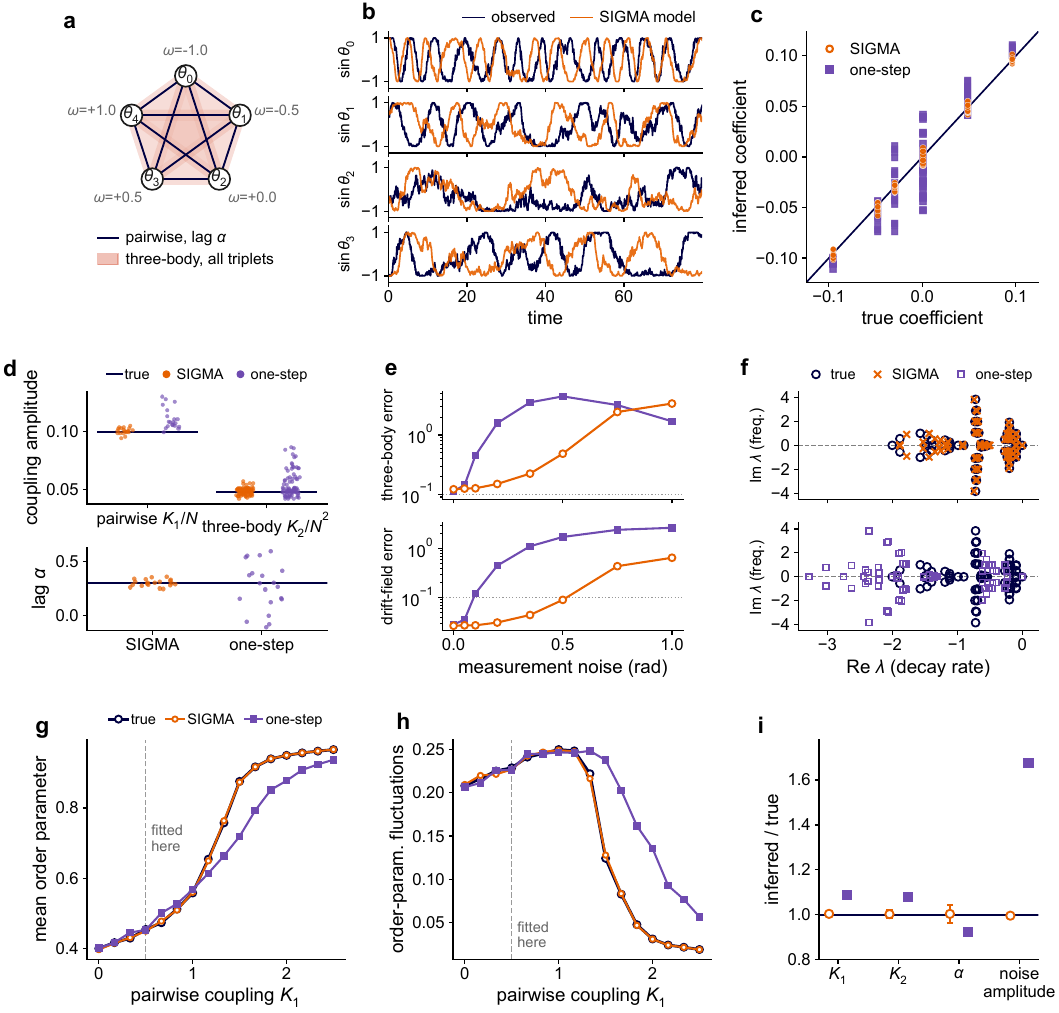}
\caption{\textbf{Simultaneous recovery of pairwise and three-body couplings and out-of-regime prediction of the synchronization transition.}
\textbf{(a)} Schematic of $N=5$ Kuramoto--Sakaguchi oscillators coupled via pairwise interactions with phase lag $\alpha$ and three-body interactions across all triplets, Eq.~\eqref{eq:ks}.
\textbf{(b)} Observed noisy phase trajectories alongside a simulated realization of the reconstructed SIGMA model.
\textbf{(c)} Reconstructed versus true coefficients for the pairwise and three-body interaction blocks.
\textbf{(d)} Link-wise estimates of the pairwise coupling amplitude $K_1/N$, the three-body amplitude $K_2/N^{2}$, and the phase lag $\alpha$.
\textbf{(e)} Relative error of the three-body coefficients (top) and of the drift field (bottom) as a function of the measurement-noise standard deviation.
\textbf{(f)} Leading eigenvalues of the generator projected onto the trigonometric basis.
\textbf{(g),(h)} Mean and standard deviation of the Kuramoto order parameter across $K_1\in[0,2.5]$ for the true system and the two reconstructed models, both fitted exclusively in the incoherent regime at $K_1=0.5$ (vertical dashed line).
\textbf{(i)} Ratio of the inferred to the true values of $K_1$, $K_2$, $\alpha$, and the noise amplitude $\sigma$.
Reconstructions used 50 trajectories of 1000 time units at $K_1=0.5$, $K_2=1.2$, $\alpha=0.3$, and $\sigma=0.4$, sampled at $\dt=0.08$ with $0.1$~rad Gaussian phase noise, and an 81-function trigonometric basis per oscillator.}
\label{fig:sks}
\end{figure*}

To test whether a model inferred purely in the incoherent regime can predict an out-of-regime collective synchronization transition, we simulated $N=5$ Kuramoto--Sakaguchi oscillators with all-to-all pairwise and three-body couplings~\cite{sakaguchi1986soluble,skardal2020higher,tabar2024revealing},
\begin{equation}
\begin{split}
\dd\theta_i={}&\Bigl[\omega_i+\frac{K_1}{N}\sum_{j}\sin(\theta_j-\theta_i-\alpha)\\
&+\frac{K_2}{N^{2}}\sum_{j,l}\sin(2\theta_j-\theta_l-\theta_i)\Bigr]\dd t+\sigma\,\dd W_i ,
\end{split}
\label{eq:ks}
\end{equation}
with $K_1=0.5$ (incoherent regime), $K_2=1.2$, $\alpha=0.3$, $\sigma=0.4$, and natural frequencies $\omega_i$ spaced uniformly from $-1$ to $1$ (Fig.~\ref{fig:sks}a). We recorded 50 trajectories of 1000 time units at $\dt=0.08$ with $0.1$~rad Gaussian phase noise and fitted both estimators in an 81-function trigonometric basis per oscillator (Fig.~\ref{fig:sks}b).

SIGMA separates and recovers both the pairwise and three-body blocks with relative errors of $6.7\%$ and $12.6\%$, compared with $27\%$ and $45\%$ for one-step regression (Fig.~\ref{fig:sks}c\&d). Restricting SIGMA to a purely pairwise basis increases the drift-field error from $2.7\%$ to $21\%$ and enlarges the moment-equation residual 28-fold. Across measurement-noise amplitudes, the three-body error of SIGMA stays within $12$ to $15\%$ up to $0.2$~rad and $22\%$ at $0.35$~rad, remaining below one-step regression up to nearly $1$~rad (Fig.~\ref{fig:sks}e). Projecting the fitted generators onto the trigonometric basis shows that SIGMA reproduces the relaxation spectrum (slowest rate $0.091$ versus true $0.091$; fastest $1.89$ versus $2.00$), whereas the one-step generator decays more than twice as fast ($0.232$ and $3.28$; Fig.~\ref{fig:sks}f).

Simulating the models fitted at $K_1=0.5$ across $K_1\in[0,2.5]$ tests out-of-regime prediction. At $K_1=1.67$, the true network reaches a mean Kuramoto order parameter of $0.916$ (standard deviation $0.083$), which SIGMA reproduces ($0.917$ and $0.083$; Fig.~\ref{fig:sks}g\&h). The one-step transition is markedly delayed and smeared (order parameter $0.793$ with standard deviation $0.203$ at $K_1=1.67$, reaching $0.9$ only at $K_1=2.17$, with fluctuations $4.4$ times larger than those of the true system at $K_1=2.0$). This distortion stems from global parameter biases (Fig.~\ref{fig:sks}i): SIGMA recovers $K_1=0.502\pm0.003$, $K_2=1.203\pm0.010$, $\alpha=0.301\pm0.006$, and $\hat\sigma=0.398$, whereas one-step regression returns $0.543$, $1.294$, $0.277$, and $\hat\sigma=0.670$. The inferred diffusion coefficient is thus $2.8$ times larger than the true value, which results from the uncorrected measurement-noise contribution $2R/\dt=0.25$ added to the true phase diffusion $\sigma^{2}=0.16$.

\subsection{Detection and the noise model}

\begin{figure*}[tp]
\centering
\includegraphics[width=0.63\textwidth]{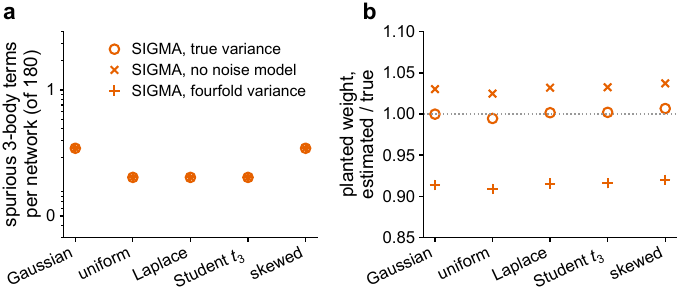}
\caption{\textbf{With a positive minimum time lag, the detection of an interaction is independent of the noise model.}
\textbf{(a)} Mean number of spurious three-body terms per network reported by SIGMA with $k_1=1$ at $\dt/\tau=0.056$ for phase noise of $0.1$~rad drawn from five distributions of equal variance and for three assumed noise variances (the true variance, no noise model, and four times the true variance); the three symbols coincide.
\textbf{(b)} Mean ratio of the estimated to the true weight of the 31 planted three-body terms for the same fits.}
\label{fig:snoise}
\end{figure*}

To verify the noise-model invariance of Sec.~\ref{sec:noisecorr}, we tested the eight networks with planted three-body terms from Sec.~\ref{sec:threebody} under $0.1$~rad phase noise drawn from the five distributions of Fig.~\ref{fig:genuine}g, correcting the basis with the true variance, four times the true variance, or no correction at all. With $k_1=1$, all three fits report identical terms under every distribution (at most $0.5$ spurious terms per network), as their $t$-statistics agree to within $2\times10^{-9}$ in relative terms (Fig.~\ref{fig:snoise}a). Only the estimated weights of the 31 planted terms vary with the assumed variance (Fig.~\ref{fig:snoise}b). The same invariance holds at $\dt/\tau=0.22$ and $0.45$, detecting all 31 planted terms for $\dt/\tau\le0.22$ and 27 or 28 at $0.45$, with weights within $2\%$ of the true values at $\dt/\tau=0.45$ when the true variance is used.

\section{Reconstructed dynamics of the model systems}
\label{app:systems}

\subsection{Stochastic Lorenz system}

\begin{figure*}[tp]
\centering
\includegraphics[width=\textwidth]{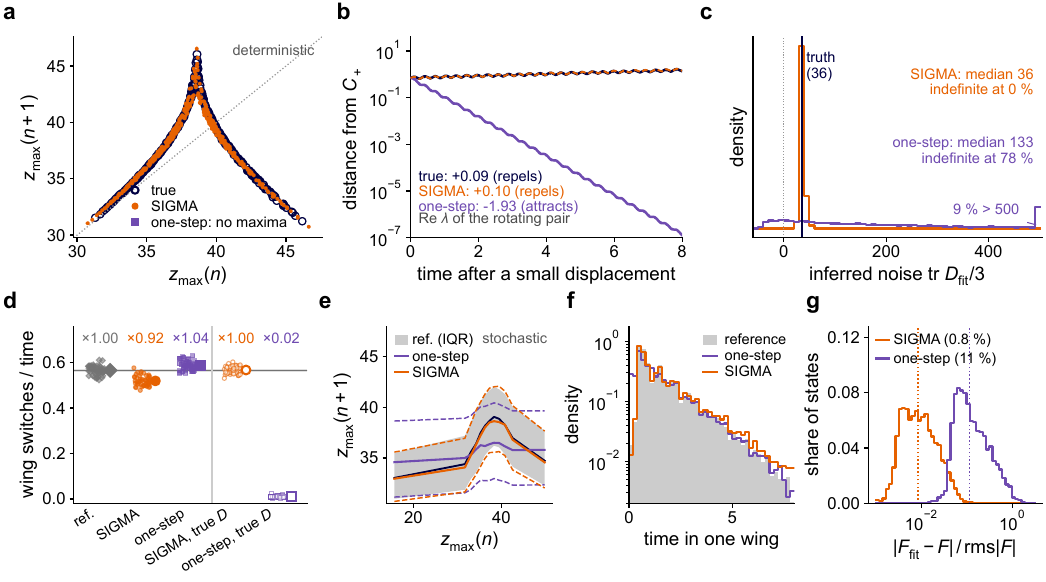}
\caption{\textbf{Stability of the wing equilibria and statistics of the fitted models for the stochastic Lorenz system.}
\textbf{(a)} Deterministic return map of successive maxima of $z$ for the true and SIGMA drifts; the one-step drift spirals into fixed points and produces no maxima.
\textbf{(b)} Trajectory distance from the wing fixed point $C_+$ following a small initial displacement, with the real part of the complex-conjugate eigenvalue pair of each drift.
\textbf{(c)} Distribution of the inferred noise intensity $\mathrm{tr}\,\widehat{\bD}/3$ evaluated along the attractor.
\textbf{(d)} Wing-switching rates across 50 simulated trajectories (small markers) with means and $95\%$ bootstrap confidence intervals for the reference system, the two fitted models, and the two fitted drifts driven by the true noise.
\textbf{(e)} Stochastic return map (median and quartiles) of the models simulated with their fitted noise compared with the reference system.
\textbf{(f)} Probability density of residence times within a single wing.
\textbf{(g)} Distribution of pointwise relative drift errors $|\widehat{\bF}-\bF|/\mathrm{rms}|\bF|$ along the attractor.
The record is that of Fig.~\ref{fig:dynamics}a.}
\label{fig:slorenz}
\end{figure*}

Figure~\ref{fig:slorenz} provides supporting diagnostics for the Lorenz reconstruction of Sec.~\ref{sec:dynamics}. In deterministic integration, successive local maxima of $z$ along the SIGMA orbit trace the cusp-shaped Lorenz return map, whereas the one-step drift spirals into $C_\pm$ and produces no maxima (Fig.~\ref{fig:slorenz}a). Following a small displacement from $C_+$, orbits spiral outward at the true rate under SIGMA ($\mathrm{Re}\,\lambda=+0.10$ versus $+0.09$) and collapse under one-step regression ($-1.93$; Fig.~\ref{fig:slorenz}b). Across all stored sampling intervals, the SIGMA drift fitted to the noisy records remains chaotic up to $\dt=0.077$, becoming unbounded at $\dt=0.106$ and $0.144$ and either unbounded or fixed-point-attracting at coarser intervals. The remaining panels show the inferred noise intensity along the attractor, wing-switching rates under fitted and true noise, the stochastic return map, wing residence-time densities, and pointwise relative drift errors (Fig.~\ref{fig:slorenz}c--g).

\subsection{Bistable double-well system}

\begin{figure*}[tp]
\centering
\includegraphics[width=\textwidth]{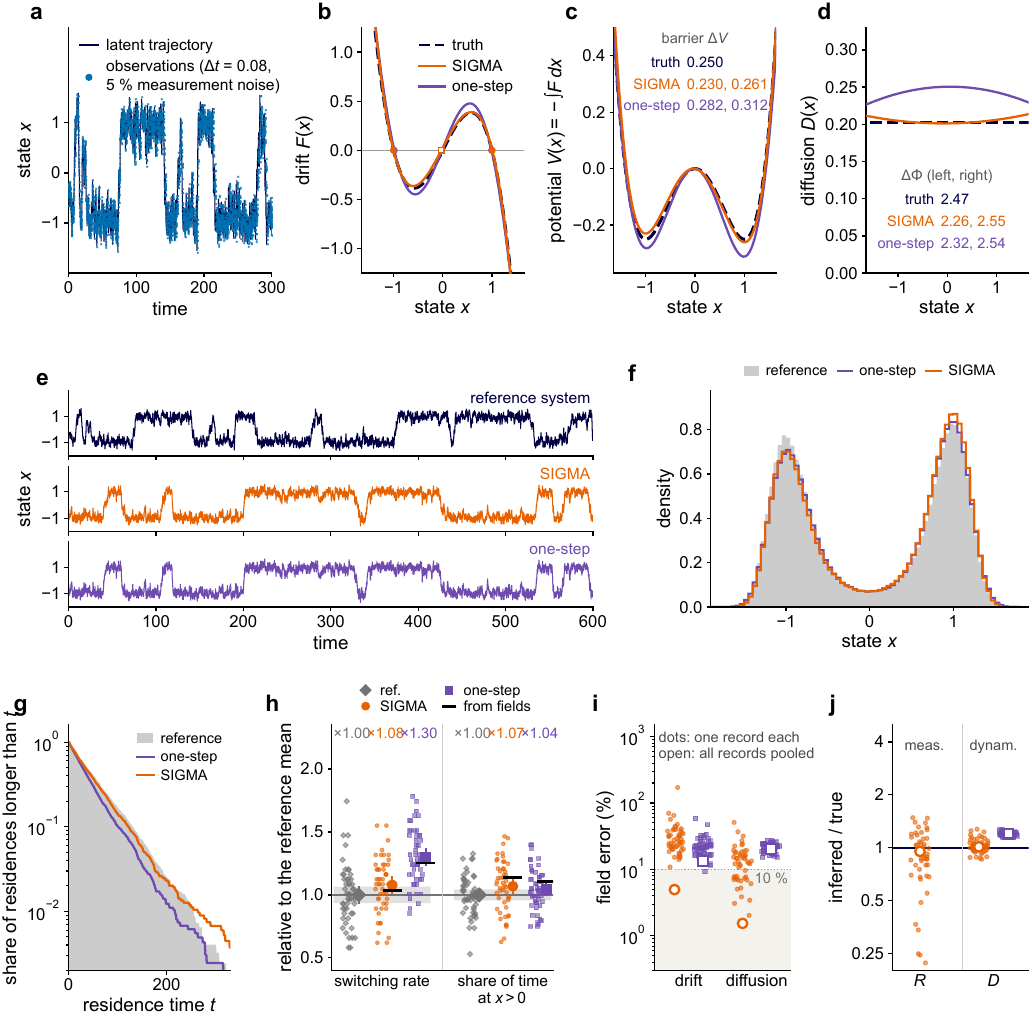}
\caption{\textbf{Reconstruction of barrier-crossing kinetics in a bistable double-well system.}
\textbf{(a)} Representative latent trajectory and noisy observations ($\dt=0.08$, $5\%$ measurement noise).
\textbf{(b)} Reconstructed drift fields $F(x)$ compared with the ground truth, marking the stable wells (circles) and the barrier top (square).
\textbf{(c)} Reconstructed potentials $V(x)=-\int F(x)\,\dd x$ and barrier heights $\Delta V$.
\textbf{(d)} Reconstructed diffusion profiles $D(x)$ and barrier heights relative to the noise intensity (listed as $\Delta\Phi$ in the panel).
\textbf{(e)} Simulated stochastic switching trajectories of the reference system and the two fitted models.
\textbf{(f)} Stationary probability densities.
\textbf{(g)} Complementary cumulative distribution of residence times $t$ within a single well.
\textbf{(h)} Switching rate and fraction of time spent at $x>0$ across 50 simulated trajectories (small markers) with means and $95\%$ bootstrap intervals relative to the reference system; horizontal bars indicate the values implied by the fitted fields.
\textbf{(i)} Relative $L_2$ errors of the drift and diffusion fields for single records of 300 time units (dots) and for the pooled record of 50 trajectories (open markers).
\textbf{(j)} Ratio of the inferred to the true measurement-noise variance $R$ and diffusion $D$.}
\label{fig:sdw}
\end{figure*}

We next consider the one-dimensional bistable diffusion $\dd x=(x-x^{3})\,\dd t+0.45\,\dd W$, observed across 50 trajectories of 300 time units at $\dt=0.08$ ($0.16$ local well relaxation times) with $5\%$ Gaussian measurement noise and fitted with a fifth-degree polynomial drift basis and quadratic diffusion basis (Fig.~\ref{fig:sdw}a). Both estimators preserve the wells at $x=\pm1$ and the barrier at $x=0$ (Fig.~\ref{fig:sdw}b). However, one-step regression overestimates the barrier height $\Delta V$ by $13$ to $25\%$ ($0.282$ and $0.312$ versus $0.250$, whereas SIGMA gives $0.230$ and $0.261$; Fig.~\ref{fig:sdw}c) and inflates the barrier-top diffusion ($0.251$ versus $0.2025$, matched by SIGMA; Fig.~\ref{fig:sdw}d). Because these two errors partially cancel in the ratio $\Delta V/D$ that controls the escape rate, both simulated models exhibit bimodal switching and reproduce the stationary density (Fig.~\ref{fig:sdw}e\&f). Nevertheless, the timescale of the one-step model is too short. Its residence-time tail shifts downward by $22\%$ (Fig.~\ref{fig:sdw}g) and its switching rate is $1.30$ times the reference ($p=2\times10^{-4}$), whereas that of the SIGMA model agrees with the reference within statistical uncertainty ($1.08$, $p=0.09$; Fig.~\ref{fig:sdw}h). Pooled across all 50 trajectories, SIGMA achieves drift and diffusion errors of $5.0\%$ and $1.5\%$ versus $13.4\%$ and $20.3\%$ for one-step regression, while recovering both $R$ and $D$ (Fig.~\ref{fig:sdw}i\&j).

\subsection{Limit-cycle oscillator with state-dependent noise}

\begin{figure*}[tp]
\centering
\includegraphics[width=\textwidth]{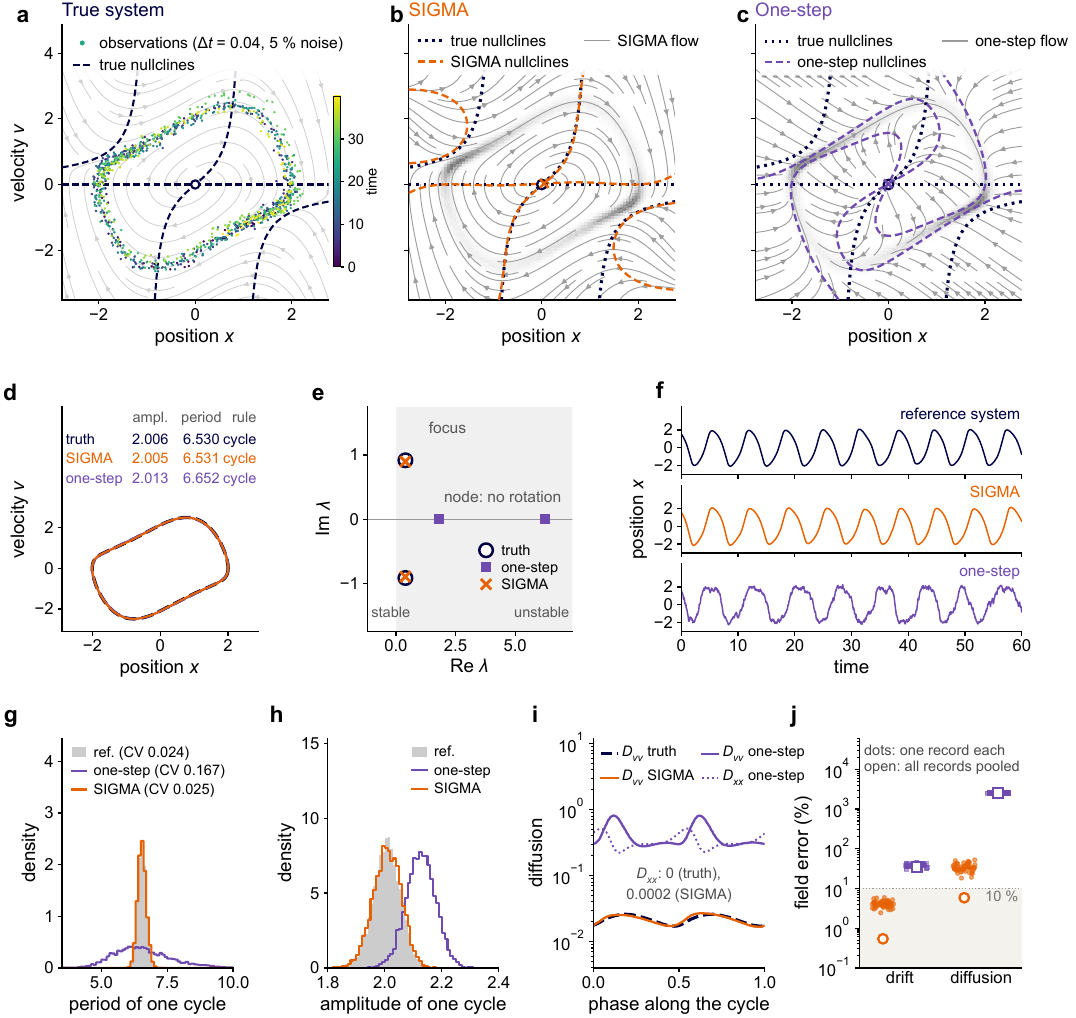}
\caption{\textbf{Preservation of limit-cycle coherence and state-dependent diffusion in the stochastic van der Pol oscillator.}
\textbf{(a)} Phase-plane observations colored by time and overlaid on the true flow and nullclines (dashed); the open circle marks the unstable fixed point at the origin.
\textbf{(b),(c)} Flow fields and nullclines (dashed) reconstructed by SIGMA and by one-step regression compared with the true nullclines (dotted).
\textbf{(d)} Deterministic limit-cycle orbits of the true, SIGMA, and one-step drifts, listing the cycle amplitudes and periods.
\textbf{(e)} Jacobian eigenvalues at the central fixed point for the three drifts.
\textbf{(f)} Representative stochastic trajectories of the reference system and the two reconstructed models.
\textbf{(g),(h)} Probability distributions of single-cycle periods and amplitudes across 50 simulated trajectories.
\textbf{(i)} Reconstructed diffusion components $D_{vv}$ and $D_{xx}$ as functions of the phase along the limit cycle.
\textbf{(j)} Relative $L_2$ errors of the drift and diffusion fields for single records of 150 time units (dots) and for the pooled record of 50 trajectories (open markers).}
\label{fig:svdp}
\end{figure*}

For a system with multiplicative noise, we analyzed the stochastic van der Pol oscillator $\dd x=v\,\dd t$, $\dd v=[\mu(1-x^{2})v-x]\,\dd t+\sigma(1+\alpha x^{2}+\beta v^{2})^{1/2}\,\dd W$ ($\mu=0.8$, $\sigma=0.12$, $\alpha=0.2$, $\beta=0.05$), observed across 50 trajectories of 150 time units at $\dt=0.04$ ($0.006$ cycle periods) with $5\%$ Gaussian measurement noise and fitted in a fifth-degree polynomial basis (Fig.~\ref{fig:svdp}a). SIGMA reconstructs the flow and nullclines across the visited region, whereas one-step nullclines distort inside the cycle and introduce spurious fixed points near its boundary (Fig.~\ref{fig:svdp}b\&c). Deterministically, all three drifts converge to a stable limit cycle (amplitude $2.005$ and period $6.531$ for SIGMA versus true $2.006$ and $6.530$, and $2.013$ and $6.652$ for one-step regression; Fig.~\ref{fig:svdp}d). At the unvisited origin ($1.2$ units inside the cycle), polynomial extrapolation of SIGMA preserves the unstable focus ($0.395\pm0.897\,\mathrm{i}$ versus $0.400\pm0.917\,\mathrm{i}$), whereas one-step regression turns it into an unstable node ($6.26$ and $1.80$; Fig.~\ref{fig:svdp}e).

Simulated with its fitted noise, the one-step model loses phase coherence (Fig.~\ref{fig:svdp}f). Its cycle-period coefficient of variation is $0.167$, nearly seven times that of the reference ($0.0243$) and of SIGMA ($0.0245$), which corresponds to a 47-fold inflation of the phase diffusion, and its amplitude fluctuations are broadened (Fig.~\ref{fig:svdp}g\&h). This arises from a 19-fold overestimate of $D_{vv}$ along the cycle ($0.413$ versus $0.0217$) and a spurious diffusion $D_{xx}=0.34$ of the noiseless position coordinate, whereas SIGMA tracks the state-dependent modulation of $D_{vv}$ ($r=0.93$) with $D_{xx}=0.0002$ (Fig.~\ref{fig:svdp}i). Pooled relative errors are $0.54\%$ (drift) and $5.8\%$ (diffusion) for SIGMA, versus $35\%$ and $2530\%$ for one-step regression (Fig.~\ref{fig:svdp}j).

\subsection{Lorenz-96 lattice}

\begin{figure*}[tp]
\centering
\includegraphics[width=\textwidth]{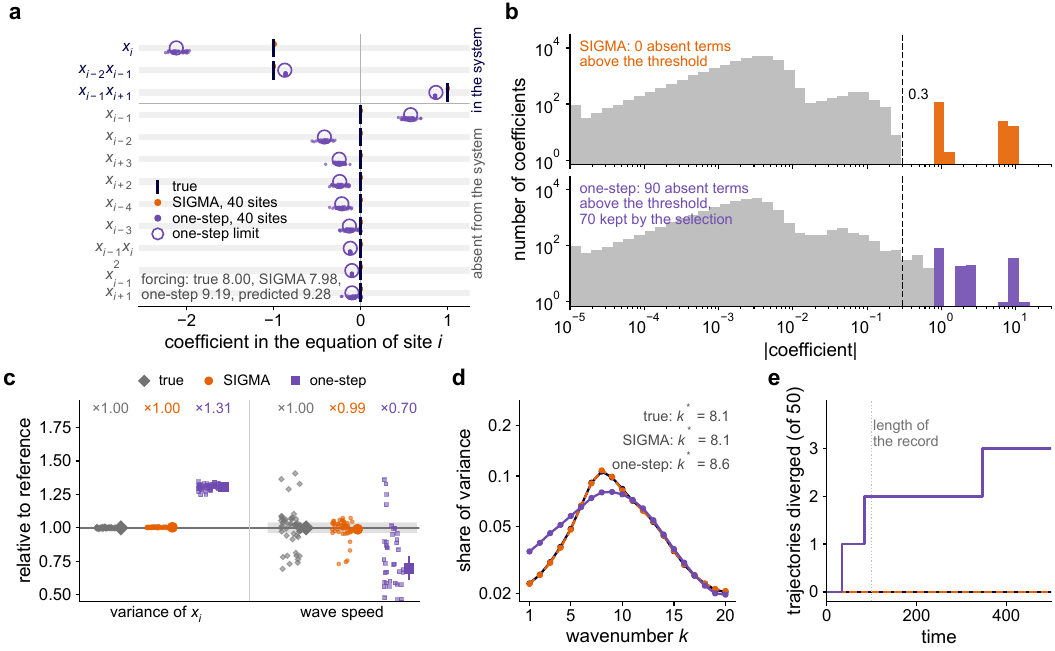}
\caption{\textbf{Fitted local equation, recovery of the nonzero terms, and statistics of the fitted models for the Lorenz-96 lattice.}
\textbf{(a)} Reconstructed coefficients in the equation of site $i$ for the three terms of the true system and for the largest terms absent from it across all 40 sites (dots), compared with the true values (bars) and the analytical one-step limit (open circles).
\textbf{(b)} Histogram of coefficient magnitudes in the dense solve for the terms of the true system (colored) and the absent terms (gray) relative to the sparsity threshold $0.3$ (dashed line) for SIGMA (top) and one-step regression (bottom).
\textbf{(c)} Site variance and wave phase speed across 50 simulated trajectories of each model relative to the mean of the true model (small markers), with means and $95\%$ bootstrap intervals.
\textbf{(d)} Time-averaged spatial power spectrum across wavenumbers $k$.
\textbf{(e)} Cumulative number of simulated trajectories (out of 50) that have diverged as a function of time.
The deterministic orbits and Lyapunov spectra are shown in Fig.~\ref{fig:dynamics}i.}
\label{fig:sl96}
\end{figure*}

To test sparse reconstruction in a high-dimensional chaotic system, we analyzed the 40-site stochastic Lorenz-96 model~\cite{lorenz2006predictability},
\begin{equation}
\dd x_i=\bigl[(x_{i+1}-x_{i-2})\,x_{i-1}-x_i+F_0\bigr]\dd t+\sigma\,\dd W_i ,
\label{eq:l96}
\end{equation}
with cyclic boundaries, $F_0=8$, and $\sigma=1$ (50 trajectories of 100 time units, $\dt=0.08$, $5\%$ Gaussian measurement noise). A complete quadratic basis gives $861$ candidates per site ($34{,}440$ coefficients total, $160$ nonzero). Without assuming translation invariance, SIGMA recovers the local equation at every site: mean linear damping $-0.993$ (true $-1$), quadratic advection $\pm0.999$ ($\pm1$), and forcing $7.98$ ($8$). One-step regression infers inflated damping ($-2.10$), attenuated advection ($\pm0.85$), forcing $9.19$, and spurious linear couplings up to six sites away ($+0.55$ on $x_{i-1}$ to $-0.41$ on $x_{i-2}$), in agreement with the one-step limit including the noise term ($-2.12$ and $+0.57$; Fig.~\ref{fig:sl96}a). In the dense whitened solve of SIGMA, all $160$ true coefficients exceed $0.83$ and all $34{,}280$ null coefficients lie below $0.26$, so sequential thresholding at $0.3$ recovers the exact support with $0.26\%$ drift error ($5.3\%$ dense); the one-step solve retains $70$ false terms after thresholding with $30\%$ drift error (Fig.~\ref{fig:sl96}b). Simulated with its fitted noise, the SIGMA model matches the site variance and wave phase speed of the true model within $1\%$, reproduces the spectral peak at $k^*=8.1$, and has no diverging trajectory over 500 time units, whereas the one-step model inflates variance by $31\%$, slows waves to $0.70$ of true speed, shifts the peak to $k^*=8.6$, and diverges in 3 of 50 trajectories (Fig.~\ref{fig:sl96}c--e).

\section{Excitable system, lag designs, and internal checks of a fit}
\label{app:checks}

\subsection{An excitable system from coarse, noisy data}
\label{app:fhn}

We reconstruct the stochastic FitzHugh--Nagumo model~\cite{fitzhugh1961impulses} in its excitable resting-focus regime,
\begin{equation}
\begin{aligned}
\dd v&=\Bigl(v-\frac{v^{3}}{3}-w+I\Bigr)\dd t+\sigma_v\,\dd W^{(v)},\\
\dd w&=\epsilon\,(v+a-bw)\,\dd t+\sigma_w\,\dd W^{(w)},
\end{aligned}
\label{eq:fhn}
\end{equation}
with $a=0.7$, $b=0.8$, $\epsilon=0.08$, $I=0.2$, $\sigma_v=0.08$, and $\sigma_w=0.02$. The record comprises 50 trajectories of 300 time units sampled at $\dt=0.04$ (four times coarser than the $0.01$ interval of Ref.~\cite{tabar2024revealing}) and contaminated by independent Gaussian measurement noise with a standard deviation equal to $5\%$ of that of each state variable. Both estimators were fitted in a complete fifth-degree polynomial basis (21 functions per component) without prior knowledge of $\bR$. The reconstructed phase planes are shown in Fig.~\ref{fig:estimator}a\&b.

\begin{figure*}[tp]
\centering
\includegraphics[width=\textwidth]{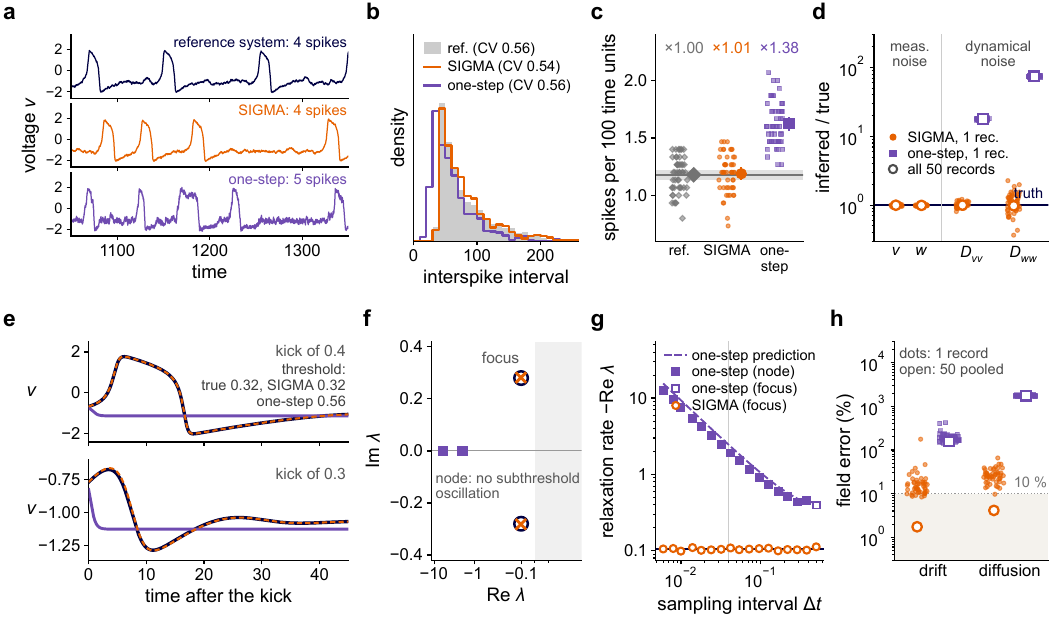}
\caption{\textbf{Firing statistics, response at rest, and inferred noise of the fitted models for the excitable system.}
\textbf{(a)} Representative simulated trajectories of the reference system and the two reconstructed models over a window of 300 time units.
\textbf{(b)} Interspike interval distributions and their coefficients of variation (CV).
\textbf{(c)} Mean firing rates across 50 simulated trajectories (small markers) with means and $95\%$ bootstrap confidence intervals.
\textbf{(d)} Ratio of inferred to true measurement-noise variances (SIGMA) and diffusion coefficients (both estimators) for single records (small markers) and the pooled 50-trajectory record (open markers).
\textbf{(e)} Time courses of the voltage response to kicks of $0.4$ and $0.3$ from rest for the true drift and the two fitted drifts.
\textbf{(f)} Jacobian eigenvalues at the resting fixed point for the true drift, SIGMA, and one-step regression.
\textbf{(g)} Slowest relaxation rate at the resting state as a function of the sampling interval, compared with the prediction of Eq.~\eqref{eq:noiseterm} for one-step regression (dashed).
\textbf{(h)} Relative $L_2$ errors of the reconstructed drift and diffusion fields for single records (dots) and the pooled record (open markers); the dotted line marks $10\%$ error.
The record is that of Fig.~\ref{fig:estimator}a.}
\label{fig:sfhn}
\end{figure*}

Simulating 50 trajectories of 1500 time units per fitted model (counting spikes at upward crossings of $v=1$ following $v<0$; Fig.~\ref{fig:sfhn}a) shows that SIGMA reproduces both the interspike interval distribution (mean $82.6$ versus $83.3$; Kolmogorov--Smirnov statistic $0.035$, $p=0.65$) and the firing rate ($1.19$ versus $1.18$ spikes per 100 time units; Fig.~\ref{fig:sfhn}b\&c). The one-step model fires $38\%$ too often ($1.62$ spikes per 100 time units, mean interval $61.1$, Kolmogorov--Smirnov statistic $0.29$) because it attributes measurement noise to intrinsic diffusion, overestimating diffusion by factors of $18$ in $v$ and $74$ in $w$ on single records, whereas SIGMA recovers both noise variances within $0.5\%$ (Fig.~\ref{fig:sfhn}d).

Deterministically, the minimum voltage kick from rest required to elicit a spike is $0.32$ in both the true system and SIGMA, versus $0.56$ in the one-step model; a subthreshold kick of $0.3$ relaxes via damped oscillations in the true and SIGMA models but decays monotonically in the one-step model (Fig.~\ref{fig:sfhn}e). All three drifts locate the resting fixed point near $(-1.069,-0.462)$, but whereas SIGMA recovers the resting focus ($-0.105\pm0.282\,\mathrm{i}$ versus $-0.104\pm0.280\,\mathrm{i}$), one-step regression converts it into an overdamped node ($-1.98$ and $-6.09$; Fig.~\ref{fig:sfhn}f). Across $\dt\le0.38$, the one-step resting state remains a node whose relaxation rate scales as $1/\dt$ in agreement with Eq.~\eqref{eq:noiseterm}, whereas SIGMA preserves the focus ($\mathrm{Re}\,\lambda\in[-0.112,-0.099]$) from $\dt=0.006$ to $0.5$ (Fig.~\ref{fig:sfhn}g). Pooled drift and diffusion errors are $1.7\pm0.3\%$ and $4.1\pm1.3\%$ for SIGMA (median $14\%$ drift error on single trajectories), versus $155\%$ and $1740\%$ for one-step regression (Fig.~\ref{fig:sfhn}h).

\subsection{Six lag designs on the network ensemble}

\begin{figure*}[tp]
\centering
\includegraphics[width=\textwidth]{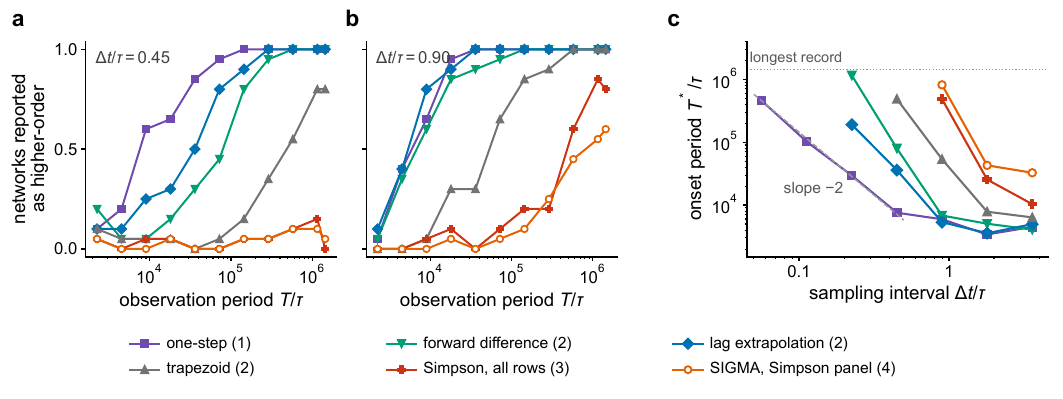}
\caption{\textbf{The false-discovery boundary is shared by a family of lag-moment estimators and shifts with their order.}
\textbf{(a),(b)} Fraction of the 20 pairwise networks of Fig.~\ref{fig:example} in which at least one three-body term is declared significant as a function of the observation period at $\dt/\tau=0.45$ and $0.9$ for the six lag designs of Fig.~\ref{fig:estimator}d; the order of each design is given in the legend.
\textbf{(c)} Observation period $T^*$ at which half of the networks are reported as higher-order as a function of the sampling interval; the dashed line has slope $-2$ and the dotted line marks the longest record.}
\label{fig:sfamily}
\end{figure*}

Figure~\ref{fig:sfamily} shows the observation-period dependence underlying Fig.~\ref{fig:estimator}e across all six lag designs (using identical lagged moments, the 45-function basis per oscillator, delete-one-group jackknife, and Benjamini--Hochberg level $0.05$). At $\dt/\tau=0.45$ and $T/\tau=1.4\times10^{6}$, three-body terms are reported in all 20 networks by one-step regression, forward difference, and lag extrapolation, and in 16 by the trapezoidal rule, whereas the two Simpson designs report none and one network, respectively (Fig.~\ref{fig:sfamily}a). At $\dt/\tau=0.9$, all first- and second-order rules misclassify all 20 networks, while the Simpson stack reports 16 and SIGMA reports 12 (Fig.~\ref{fig:sfamily}b). Figure~\ref{fig:sfamily}c shows the resulting $50\%$ onset $T^*$ versus $\dt/\tau$, where each curve begins at the finest interval at which the estimator reaches this level within the longest record.

\subsection{Self-check and constrained diffusion}

Figure~\ref{fig:sselfcheck} documents the self-check and the constrained diffusion fit of Sec.~\ref{sec:family} (see Appendix~\ref{app:tree} for details). Evaluated with $q=1$, the leading finite-sampling term predicted from the SIGMA fit closely matches the observed coefficient differences between one-step regression and SIGMA on noise-free records of three systems (Fig.~\ref{fig:sselfcheck}a). Evaluated with $q=4$ (Simpson panel), the largest ratio of this term to the standard error of a coefficient rises steeply with the sampling step computed from the fit and, for all four systems, crosses one where the step is of order one (Fig.~\ref{fig:sselfcheck}b). Because the self-check is computed from the fitted generator, it is not reliable far outside the operating range. For the double well at $\dt=0.59$, beyond the interval at which the check first fails, the ratio returns to $0.96$ although the drift error is $58\%$, so that the check should be evaluated along the sequence of sampling intervals rather than at a single interval. The relative error of the leading eigenvalue of the SIGMA fits is shown as a function of $\dt$ multiplied by the fastest local rate in Fig.~\ref{fig:sselfcheck}c, and Fig.~\ref{fig:sselfcheck}d compares the smallest eigenvalue of the unconstrained and constrained diffusion fits across the Lorenz attractor. The constraint acts at the observed states only, and on an independent set of attractor states the constrained fit retains negative eigenvalues down to $-28$ at $0.6\%$ of the states, compared with a median noise intensity of $36$.

\begin{figure*}[tp]
\centering
\includegraphics[width=\textwidth]{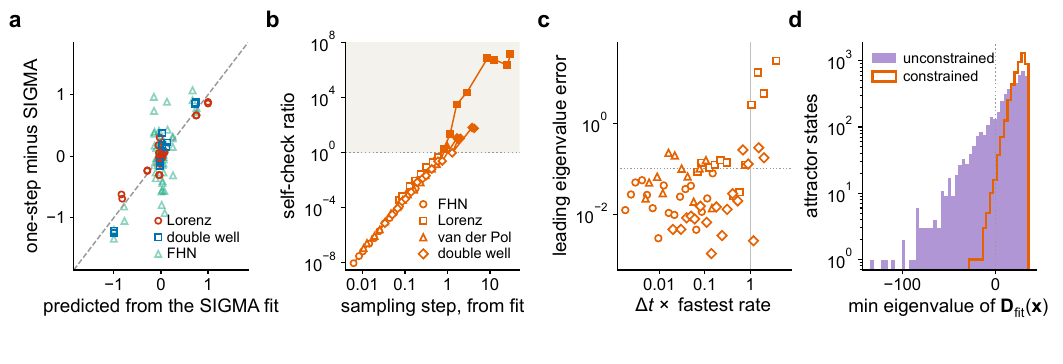}
\caption{\textbf{Finite-sampling terms predicted from the fit and the constrained diffusion fit.}
\textbf{(a)} Differences between the one-step and SIGMA coefficients plotted against their prediction from the SIGMA fit for noise-free records of three systems at their two finest sampling intervals, each scaled by its largest predicted term.
\textbf{(b)} Largest ratio of the leading finite-sampling term of SIGMA, evaluated with the fitted generator, to the standard error of the corresponding coefficient as a function of the sampling step computed from the fit for four systems with $5\%$ measurement noise; filled markers and the shaded region indicate fits in which the term exceeds the standard error.
\textbf{(c)} Relative error of the leading eigenvalue of the SIGMA fit as a function of $\dt$ multiplied by the fastest local rate at the fixed point; the dotted line marks $10\%$.
\textbf{(d)} Smallest eigenvalue of the fitted diffusion matrix across the states of the Lorenz attractor for the unconstrained least-squares fit and for the fit constrained to be positive semidefinite at the observed states.}
\label{fig:sselfcheck}
\end{figure*}

\subsection{Accuracy as a function of sampling interval, noise level, and observation period}

\begin{figure*}[tp]
\centering
\includegraphics[width=\textwidth]{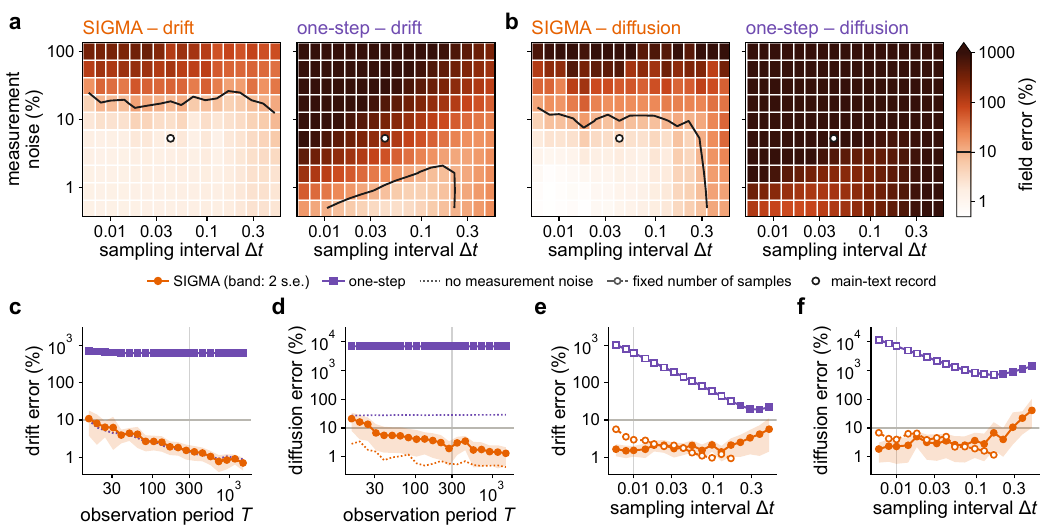}
\caption{\textbf{Accuracy of the FitzHugh--Nagumo reconstruction as a function of sampling interval, measurement noise, and observation period.}
\textbf{(a)} Relative error of the drift field for SIGMA and one-step regression across a grid of 17 sampling intervals and 10 measurement-noise levels (170 independent fits); the black contour marks $10\%$ error and the open circle marks the record of Fig.~\ref{fig:estimator}.
\textbf{(b)} Corresponding relative error of the diffusion field.
\textbf{(c),(d)} Drift and diffusion field errors as functions of the observation period.
\textbf{(e),(f)} Drift and diffusion field errors as functions of the sampling interval.
In (c)--(f), solid lines show fits to records with $5\%$ measurement noise and dotted lines show fits to noise-free records, open symbols in (e) and (f) hold the number of samples fixed rather than the duration, and shaded bands indicate two jackknife standard errors.}
\label{fig:sfhnrange}
\end{figure*}

Across 170 independent $(\dt,\text{noise})$ combinations on the FitzHugh--Nagumo model (17 sampling intervals, 10 noise levels, $\bR$ estimated blindly), SIGMA stays below $10\%$ drift error in 113 combinations and below $10\%$ diffusion error in 85, versus 23 and 0 for one-step regression (Fig.~\ref{fig:sfhnrange}a\&b). The $10\%$ drift contour of SIGMA runs nearly parallel to the $\dt$ axis up to $\dt\approx0.3$, so that over nearly two decades the accuracy is determined by the noise level rather than by the sampling interval. Sweeping $T$ at $5\%$ noise separates statistical error from asymptotic bias: SIGMA drift and diffusion errors decay as $T^{-0.57}$ and $T^{-0.53}$ to $0.7\%$ and $1.3\%$, whereas the one-step errors remain at $630\%$ and $6800\%$ (Fig.~\ref{fig:sfhnrange}c\&d). Without measurement noise at $\dt=0.01$, both estimators match at $1.4$ to $1.5\%$ drift error. Across $\dt$ at $5\%$ noise, one-step drift error falls from $1050\%$ ($\dt=0.006$) to a minimum of $19\%$ ($\dt=0.38$) with diffusion error never below $700\%$, whereas SIGMA maintains a drift error of $1.4$ to $5.7\%$ and a diffusion error below $10\%$ at 14 of 17 intervals (Fig.~\ref{fig:sfhnrange}e\&f).

\subsection{Lag-consistency test of the basis}

\begin{figure*}[tp]
\centering
\includegraphics[width=\textwidth]{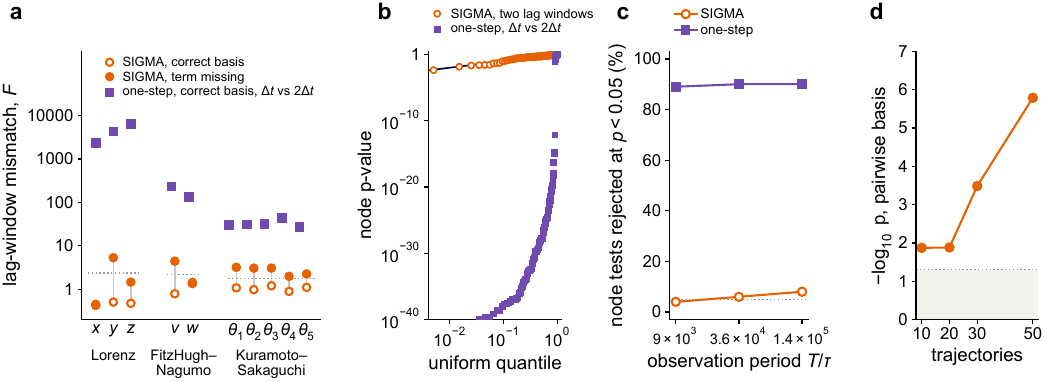}
\caption{\textbf{Calibration and power of the lag-consistency test of the basis.}
\textbf{(a)} Hotelling statistic $F$ of the difference between two fits for each equation of three systems, comparing SIGMA over two lag windows with the correct basis (open circles) and with a term removed (filled circles) and one-step regression at $\dt$ and $2\dt$ with the correct basis (squares); dotted lines mark the $5\%$ level with the Bonferroni rule.
\textbf{(b)} Quantile--quantile plot of the $p$-values of the 100 node tests on the 20 pairwise networks of Fig.~\ref{fig:example} against the uniform distribution.
\textbf{(c)} Percentage of these node tests rejected at $p<0.05$ as a function of the observation period.
\textbf{(d)} Statistical power ($-\log_{10}p$) to reject a purely pairwise basis for the oscillators with three-body coupling of Fig.~\ref{fig:sks} as a function of the number of trajectories.}
\label{fig:sbasis}
\end{figure*}

Figure~\ref{fig:sbasis} complements Fig.~\ref{fig:estimator}g. The statistic of one-step fits compared at $\dt$ and $2\dt$ with the correct bases exceeds the critical level in every equation of the three systems (Fig.~\ref{fig:sbasis}a). Across the 100 node tests on the 20 pairwise networks of Sec.~\ref{sec:networks}, the $p$-values of SIGMA follow a uniform distribution with rejection rates near $5\%$, whereas the one-step $p$-values extend below $10^{-40}$ with approximately $90\%$ rejection (Fig.~\ref{fig:sbasis}b\&c). For the three-body oscillator network of Appendix~\ref{app:ks} fitted with a purely pairwise basis, the test already rejects the incomplete basis with 10 of 50 trajectories ($p=0.013$; Fig.~\ref{fig:sbasis}d). However, the test detects a missing term only to the extent that the retained functions cannot absorb it. When $xy$ is removed from the $z$ equation of the Lorenz system, the statistic is $1.5$ compared with a critical level of $2.4$ and the basis is not rejected, because on the attractor $xy$ is nearly collinear with the retained functions $x^{2}$ and $y^{2}$. In addition, the test compares lag windows at a fixed sampling interval and does not probe the sampling interval itself.

\section{Details of the EEG analysis}
\label{app:eeg}

\begin{figure*}[tp]
\centering
\includegraphics[width=\textwidth]{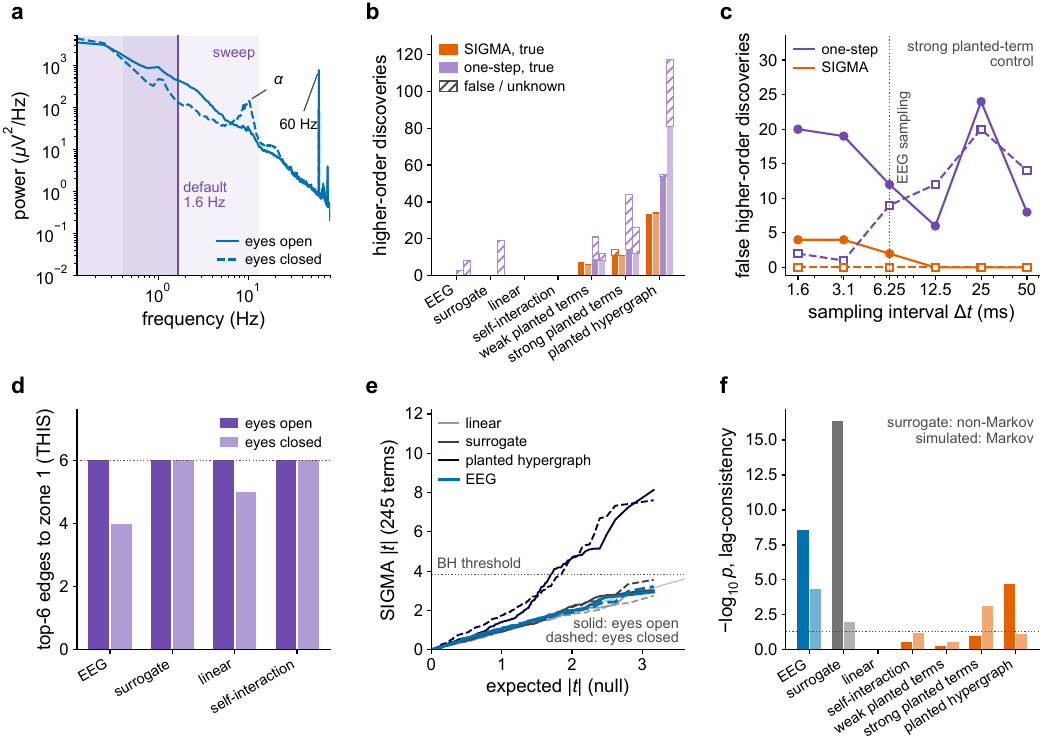}
\caption{\textbf{Supporting analyses of the EEG recordings and their controls.}
\textbf{(a)} Power spectrum of the zone signals averaged over zones and subjects, with the default cutoff of the low-pass filter of THIS (line) and the range of the cutoff sweep (shading).
\textbf{(b)} Higher-order terms declared significant by SIGMA and by one-step regression on the same basis for the recordings and every control; hatched segments are false terms for the simulated controls and terms of unknown status for the recordings and the surrogate.
\textbf{(c)} Number of spurious higher-order terms reported by one-step regression and by SIGMA on the strong planted-term control as a function of the sampling interval (solid, eyes open; dashed, eyes closed); the vertical line marks the sampling interval of the recordings.
\textbf{(d)} Number of the six strongest three-body edges inferred by THIS that point to the prefrontal zone, for the recordings and for the three null controls.
\textbf{(e)} Ordered absolute $t$-statistics of the 245 higher-order coefficients of SIGMA plotted against their expectation in the absence of higher-order terms.
\textbf{(f)} Lag-consistency test of the pairwise coefficients between lag windows of $0.1$ and $0.3$~s, shown as $-\log_{10}p$ for eyes open (dark bars) and eyes closed (light bars); the dotted line marks $p=0.05$.}
\label{fig:seeg}
\end{figure*}

\emph{Recordings and default analysis.} We used the eyes-open and eyes-closed baseline runs of the 109 subjects in the EEG Motor Movement/Imagery data set~\cite{schalk2004bci,goldberger2000physiobank} ($\approx61$~s each at $160$~Hz), reducing the 64 channels to the seven scalp-zone averages of Ref.~\cite{delabays2025hypergraph} using its published reader. THIS was run with the code and default parameters of Ref.~\cite{delabays2025hypergraph}: each record is low-pass filtered by retaining its 100 lowest Fourier modes (a cutoff of $1.6$~Hz), differentiated by a one-step finite difference, normalized, restricted to the $1000$ samples closest to the median state, and regressed onto all monomials up to fourth degree via sequentially thresholded ridge regression ($\approx2000$ nonzero coefficients per record). The higher-order share is the median across samples of the fraction of summed absolute derivative contributions carried by three- and four-zone terms. The cutoff sweep of Fig.~\ref{fig:eeg}b retains 25 to 800 Fourier modes (cutoffs from $0.4$ to $13$~Hz; Fig.~\ref{fig:seeg}a).

\emph{Controls.} The phase-randomized surrogate multiplies the Fourier transform of each record by random phases shared across the seven zones~\cite{prichard1994generating}. For the simulated controls, the recordings of each state were notch-filtered at $60$~Hz and standardized, a linear drift matrix $\mathbf{A}$ was fitted with SIGMA ($k_1=1$, $0.1$~s lag window), and the diffusion matrix was set to $\bD=-(\mathbf{A}\mathbf{C}+\mathbf{C}\mathbf{A}^{\T})$ with the empirical covariance $\mathbf{C}$ so that the linear model matches the data covariance. The linear control was sampled from this model's exact transition density. The self-interaction control adds $-c\,x_i^{3}$ ($c$ equal to twice the mean relaxation rate). The weak and strong planted-term controls add to the drift of the self-interaction control eight terms in the equations of fixed zones, six of the form $\pm b\,x_jx_l$ and two of the form $\pm b\,x_jx_lx_m$, with $b$ chosen such that the true higher-order share is $0.2$ and $0.4$, respectively. For the planted-hypergraph control, the median signed three- and four-zone coefficients inferred by THIS were converted to simulation coordinates and scaled by a common factor to match the reported EEG share. Nonlinear controls were integrated with Euler--Maruyama at 20 substeps per sample (one simulated record per subject of matching length). Because planted terms shift the signal means, each planted three-variable product generates three two-variable products upon centering, so the eight planted terms correspond to $14$ nonzero higher-order coefficients in the centered fit coordinates, and a reported coefficient is counted as true when it is one of them.

\emph{Tests.} SIGMA fits use all 120 monomials of the seven standardized zone signals up to third degree, $k_1=1$, a $0.1$~s lag window, blindly estimated $\widehat{\bR}$, and a delete-one-subject jackknife. The 245 higher-order coefficients (35 per zone) are tested individually via Benjamini--Hochberg ($\alpha=0.05$). The joint test evaluates the Hotelling statistic of each zone's 35-element higher-order vector against zero ($F_{35,74}$), combining the seven zones via Bonferroni. For held-out scoring, models are fitted to the first half of each record (with and without higher-order terms) and scored by the fraction of whitened lagged displacement moments of the second halves (lags up to $0.3$~s) accounted for via Eq.~\eqref{eq:identity}, with the two halves standardized separately to remove amplitude drift. The gain is the difference between the two scores, and its standard error is obtained from the jackknife over subjects. For THIS held-out error, the regression is fitted to the first half and evaluated on the $1000$ second-half samples closest to the first-half median.

\emph{Additional results.} With the basis and the jackknife of SIGMA, one-step regression reports $3$ and $8$ higher-order terms in the recordings, and $19$ in the surrogate with eyes closed, and on the planted-term and planted-hypergraph controls it reports $12$ to $117$ terms, of which $1$ to $36$ are false (Fig.~\ref{fig:seeg}b). To examine the role of the sampling interval, the self-interaction control and the strong planted-term control were regenerated at $640$~Hz and resampled at intervals from $1.6$ to $50$~ms (Fig.~\ref{fig:seeg}c). On the self-interaction control, neither estimator reports a higher-order term at any interval. On the strong planted-term control, one-step regression reports $1$ to $24$ spurious terms. With eyes closed their number increases from one or two at the finest intervals to $20$ at $25$~ms, as expected from Eq.~\eqref{eq:limit}, whereas with eyes open it varies irregularly between $6$ and $24$. SIGMA reports none with eyes closed and $4$, $4$, and $2$ at the three finest intervals with eyes open, and it loses the planted terms at intervals of $25$~ms and above, where the lag window no longer resolves the fitted relaxation times. The hub that THIS assigns to the prefrontal zone, to which its six strongest three-body edges point with eyes open, appears in the same form in the three null controls (Fig.~\ref{fig:seeg}d). The $t$-statistics of the 245 higher-order coefficients of SIGMA follow the distribution expected in the absence of such terms for the recordings, the surrogate, and the linear control, and depart from it for the planted-hypergraph control (Fig.~\ref{fig:seeg}e). Finally, the lag-consistency test of the pairwise coefficients, which compares lag windows of $0.1$ and $0.3$~s, rejects for the recordings in both states, with $p=2.8\times10^{-9}$ and $p=4.5\times10^{-5}$, and for the surrogate, which is not generated by a Markov process. However, it also rejects for the planted-hypergraph control with eyes open ($p=2\times10^{-5}$) and for the strong planted-term control with eyes closed ($p=7\times10^{-4}$), even though both controls are generated within the fitted cubic model class (Fig.~\ref{fig:seeg}f). Because the test does not maintain its nominal level across all controls in this setting, we do not use it to draw conclusions about the recordings.

\emph{Replication with independent realizations.} The surrogate and the simulated controls were generated a second time with independent random numbers and the same generators, and all analyses were repeated. The share reported by THIS changes by at most $0.013$. SIGMA again reports no higher-order term on the three null controls, $6$ to $11$ terms on the planted-term controls, all of which are true, and $33$ and $34$ terms on the planted-hypergraph control, of which one is false, so that the three false terms of the first realization do not recur. The joint test gives $p\leq3.0\times10^{-13}$ on the planted-term and planted-hypergraph controls and $p\geq0.69$ on the linear and self-interaction controls, and it again rejects on the surrogate with eyes open ($p=1.4\times10^{-4}$) and not with eyes closed. The held-out gain is $8.2$ to $11.3$ standard errors on the strong planted-term control and on the planted-hypergraph control, and it is not positive on the surrogate and the linear control. The area under the receiver operating characteristic curve for the three-body terms of the strong planted-term control at the default cutoff is $0.69$ and $0.45$, compared with $0.61$ and $0.58$ in the first realization, and for the planted-hypergraph control it is $0.52$ and $0.49$. The former rests on six planted terms and varies by approximately $0.1$ between realizations.

\pagebreak
\bibliography{references}

\end{document}